\documentclass[12pt,letterpaper]{article}
\usepackage[letterpaper,margin=1in]{geometry}
\usepackage{mathptmx}
\usepackage{fontspec}
\usepackage{amsmath,amssymb}
\usepackage[mathlines]{lineno}
\usepackage{graphicx}
\usepackage{microtype}
\usepackage{xcolor}

\usepackage{caption}
\usepackage{titlesec,needspace,placeins}
\usepackage[numbers,round,comma,sort&compress]{natbib}

\usepackage[unicode,hidelinks]{hyperref}
\hypersetup{pdftitle={End-to-end acoustic channel shaping with twin metasurfaces for stable long-range underwater communication},pdfauthor={Chen-Yang Li and coauthors}}
\graphicspath{{Fig/}{./}}
\DeclareGraphicsExtensions{.PNG,.png,.jpg,.jpeg,.pdf}
\titleformat{\section}{\normalsize\bfseries}{}{0pt}{}
\titleformat{\subsection}{\normalsize\bfseries}{}{0pt}{}
\titlespacing*{\section}{0pt}{1.1em}{0.5em}
\titlespacing*{\subsection}{0pt}{0.85em}{0.35em}
\renewenvironment{abstract}{\noindent\textbf{Abstract}\par\smallskip\noindent}{\par\medskip}

\newsavebox{\euwacnaturalbox}
\newlength{\euwacdisplaywidth}
\newcommand{\euwacsetwidth}[1]{%
  \sbox{\euwacnaturalbox}{\includegraphics{#1}}%
  \setlength{\euwacdisplaywidth}{\wd\euwacnaturalbox}%
  \ifdim\euwacdisplaywidth>0.98\linewidth
    \setlength{\euwacdisplaywidth}{0.98\linewidth}%
  \fi}
\newcommand{\euwacgraphic}[1]{%
  \begingroup
  \euwacsetwidth{#1}%
  \includegraphics[width=\euwacdisplaywidth,keepaspectratio]{#1}%
  \endgroup}
\newcommand{\euwacfigure}[1]{\euwacgraphic{Fig/FIG#1.jpg}}
\makeatletter
\renewcommand{\@maketitle}{\begin{center}
{\fontsize{14}{17}\selectfont\bfseries\@title\par}\vspace{1em}
{\normalsize\@author\par}
\end{center}\vspace{0.5em}}
\makeatother
\begin{document}
\title{End-to-end acoustic channel shaping with twin metasurfaces for stable long-range underwater communication}
\author{\parbox{0.95\textwidth}{\centering
	Chen-Yang Li$^{1,2}$,
	Hong-Tao Zhou$^{1,3,*}$,
	Yi-Yang Liu$^{1}$,
	Hou-Yi Jiang$^{1}$,
	Badreddine Assouar$^{4}$,
	Giovanni Finocchio$^{2,*}$,
	Yan-Feng Wang$^{1,5,*}$,
	and Yue-Sheng Wang$^{1,6}$
	\\[0.6em]
	\small
	$^{1}$Department of Mechanics, School of Mechanical Engineering,
	Tianjin University, Tianjin 300350, China
	\\
	$^{2}$Department of Mathematical and Computer Sciences, Physical Sciences and Earth Sciences,
	University of Messina, Messina I-98166, Italy
	\\
	$^{3}$Department of Electrical and Computer Engineering,
	National University of Singapore, Singapore 117583, Singapore
	\\
	$^{4}$Universite de Lorraine,
	CNRS, Institut Jean Lamour, Nancy 54000, France
	\\
	$^{5}$National Key Laboratory of Vehicle Power System,
	Tianjin 300350, China
	\\
	$^{6}$Institute of Engineering Mechanics,
	Beijing Jiaotong University, Beijing 100044, China
	\\[0.5em]
	\small
	$^{*}$Correspondence and requests for materials should be addressed to
	H.-T.Z. (zhouhongtao@tju.edu.cn),
	G.F. (gfinocchio@unime.it),
	or Y.-F.W. (wangyanfeng@tju.edu.cn).
}}

\date{}
\maketitle

\begin{abstract}

Long-range underwater acoustic communication is highly desirable for marine exploration and autonomous operations.
Sound waves, the primary medium for underwater communication, suffer from geometric spreading loss from a single cylindrical source,  limiting propagation distance and received signal strength.
Here, we propose the concept of shaping underwater acoustic channels by using end-to-end twin metasurfaces.
Source spreading loss is effectively suppressed through cylindrical-to-plane wave conversion, while its reciprocal twin counterpart refocuses the arriving signal at the receiver to enhance reception.
Underwater acoustic measurements in a shaped channel spanning 50 wavelengths demonstrate reception with a 30.6-fold enhancement in focal intensity over the unshaped reference.
Real-time communication is validated through remote vehicle control and error-free 4K video transmission, even under deliberately introduced bubble perturbations.
The directionality of the communication link can be further tuned using hybrid twin metasurfaces, enabling point-to-point information routing.
This work--among the first to translate passive metasurface wavefront control into an end-to-end underwater link--heralds the broader deployment of architected acoustic materials in marine communication and autonomous control.
\end{abstract}

\noindent\textbf{Teaser}\par
\noindent End-to-end underwater communication via twin metasurfaces enables vehicle control, routing, and bubble-resilient 4K video.

\section*{INTRODUCTION}
Underwater acoustic communication provides wireless links for ocean sensing and exploration \cite{Li2025UAC,Akyildiz2005UWSN,Kilfoyle2000Telemetry}, marine imaging \cite{Afzal2022UnderwaterImaging}, and autonomous operations \cite{Jaffe2017UnderwaterSwarm,Katzschmann2018SoftFish}. 
However, geometric spreading, absorption, multipath propagation, and environmental fluctuations can weaken or distort acoustic signals, limiting communication range and reliability \cite{StojanovicPreisig2009Channels,Preisig2007Propagation,Chitre2008Advances}. 
Conventional communication techniques, including channel estimation, modulation, equalization, coding, and Doppler compensation, mitigate these impairments to improve information recovery at the receiver \cite{Stojanovic1996HighSpeed,Li2008Multicarrier,Li2009MIMOOFDM}. 
Other approaches, such as correlation-based acoustic image reconstruction, exploit signal processing to recover information from complex wavefields \cite{Xi2025GhostImaging}. 
Yet, these techniques primarily operate on the transmitted or received signals rather than directly controlling the spatial distribution of acoustic energy along the propagation path. 
Although less explored in conventional links, such spatial regulation of acoustic energy can directly boost the received signal strength and ease the burden on information recovery at the receiver.

Existing approaches for enhancing acoustic reception include higher source power, directional transducer arrays, and time-reversal focusing \cite{Decarpigny1991Projectors,Lu2019SpiralWave,Li2024UnderwaterOAM,Edelmann2002TimeReversal,Derode2003TimeReversal}.
Higher source power increases energy consumption, while directional arrays require coordinated transducer excitation and multichannel electronics.
At low frequencies, transducer dimensions and aperture requirements further constrain system integration \cite{Woollett1980SizeConstraints,Smirnov2011LowFrequencyArray}.
Time-reversal methods focus acoustic energy using measured channel responses, requiring prior channel probing and updates as the propagation environment changes \cite{Edelmann2002TimeReversal,Derode2003TimeReversal}.
Passive structures offer a complementary route to enhancing reception by redirecting and concentrating sound through their geometry and material properties \cite{ChenHu2019CylPlane,Li2015PassivePhasedArray,Martin2015UnderwaterLens}.
Their acoustic responses provide spatial control of energy delivery without the need to electronically adjust the excitation phase of individual transducers.

Acoustic metasurfaces provide a compact platform for passive wavefront control through subwavelength elements with tailored acoustic responses \cite{Assouar2018AcousticMetasurfaces,Ma2014HybridResonances,Li2014FullControl,Xie2017Coding}.
Waterborne acoustic metasurfaces (WAMs) extend this control to underwater sound \cite{Dong2023UnderwaterMetamaterials,Zhou2021NonlocalWAM,Zhou2024FSI}, enabling focusing \cite{Chen2019UnderwaterFocusing}, steering and splitting \cite{Li2024JanusWAM}, and holographic field synthesis \cite{Wang2026UnderwaterHolography}.
Their applications include guided transmission \cite{Tong2020MetaSkin}, spatial multiplexing \cite{Sun2021PentamodeCommunication}, and communication through solid barriers \cite{Ma2026AchromaticCommunication}.
Theoretical foundations such as Generalized Snell's law, impedance theory, and grating diffraction provide effective design methods for realizing these field transformations \cite{Xie2014WavefrontModulation,DiazRubio2017ScatteringFree,Li2018Bianisotropic,Tian2024GeneralizedImpedance,Tian2024ArbitraryImpedance,Zhou2022ImpedanceWAM,Fan2020WaterborneMetagratings,Cao2024UnderwaterMetagratings}.
However, existing demonstrations primarily address isolated wave transformations at a single interface, whereas coordinated energy delivery from a divergent source to a distant receiving aperture remains largely unexplored. 
Since high transmission through an individual WAM does not guarantee efficient energy capture after long-distance propagation, a central physical challenge is to bridge passive wavefront control with end-to-end energy delivery across the complete underwater link.

Here, we present end-to-end twin metasurfaces that shape the underwater acoustic channel by coordinating source collimation at the transmitter with focusing at the receiver.
Specifically, a pair of identical WAMs arranged in a reciprocal configuration, hereafter termed twin WAMs, performs these complementary wavefront transformations at opposite ends of the link.
The transmitting WAM converts a divergent cylindrical field into a plane wave to suppress lateral spreading, while its receiver counterpart refocuses the arriving wave onto the receiving aperture.
We design these monolithic elastic structures through fluid-solid coupled topology optimization and validate their performance via full-wave simulations and underwater measurements.
Across a $5\,\mathrm{m}$ channel spanning $50\lambda$, measurements demonstrate a $30.6$-fold enhancement in focal intensity relative to the reference link.
The resulting improvement in acoustic reception supports wireless actuation of an underwater vehicle and reliable recovery of image data extracted from a 4K video at an uncoded data rate of $1\,\mathrm{kbit\,s^{-1}}$. 
Even under controlled bubble perturbations, localized acoustic reception and successful image reconstruction are maintained.
By cascading additional WAMs, we further extend the channel design from direct focusing to directional routing, experimentally demonstrating enhanced reception and image transmission along a prescribed oblique path. 
These results establish end-to-end twin metasurfaces as a compact passive platform for stable, long-range underwater acoustic communication and control, with potential extensions to reconfigurable links and multi-receiver systems.

\section*{RESULTS}

\subsection*{Principle of end-to-end acoustic channel shaping}

\begin{figure}[!htbp]
	\centering
	\euwacfigure{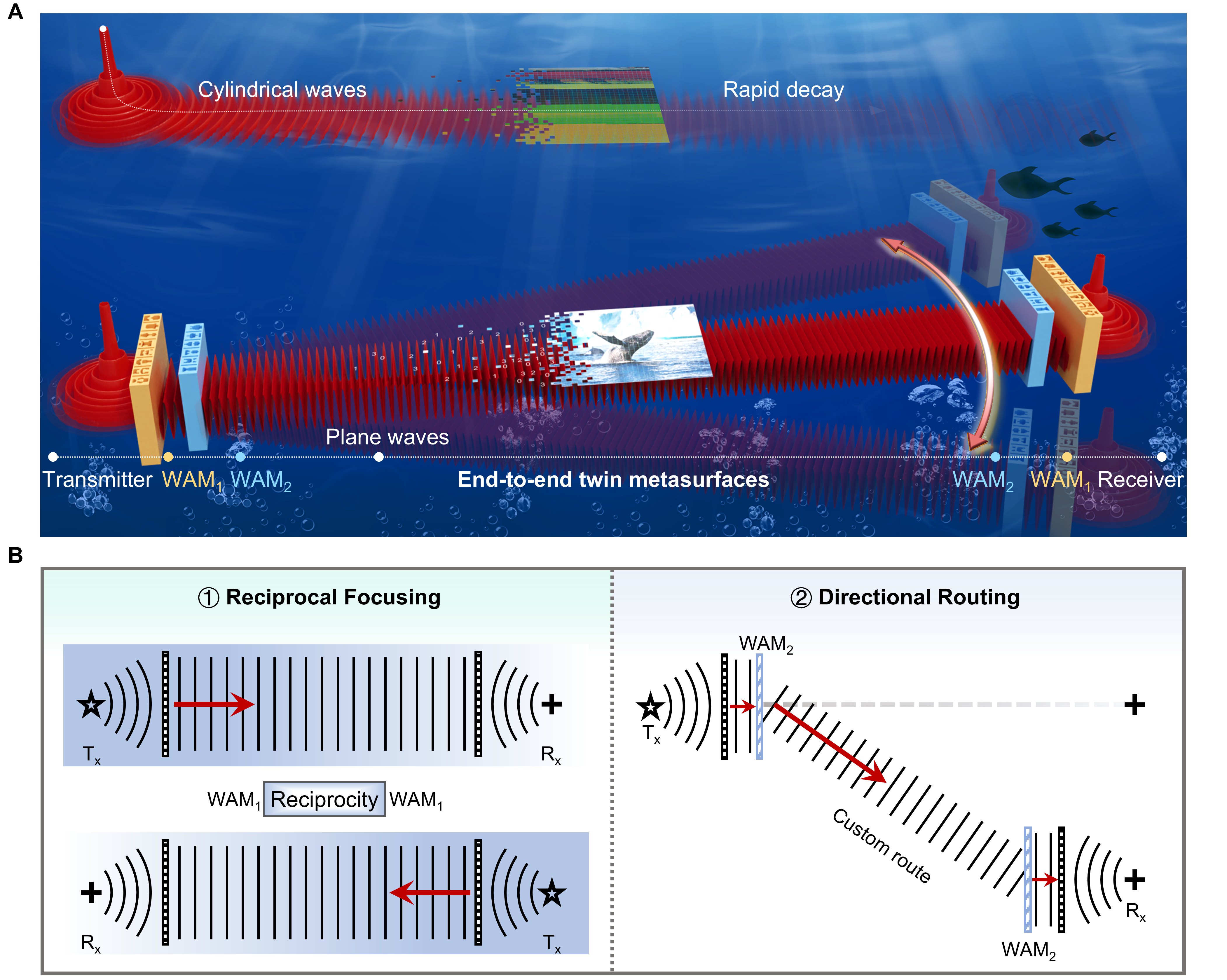}
	\caption{\textbf{End-to-end acoustic channel shaping with twin WAMs.}
		\textbf{(A)} Reference link without WAMs and the shaped link with twin WAMs at the endpoints and along a prescribed propagation path.
		\textbf{(B)} Schematic illustration of reciprocal focusing (Case~1) and directional routing (Case~2).
		\label{FIG1}}
\end{figure}

Figure~\ref{FIG1}A illustrates the principle of end-to-end acoustic channel shaping by comparing a twin-WAM link (bottom) with a reference link (top) comprising the same compact source ($\mathrm{T_x}$) and receiver ($\mathrm{R_x}$) but without WAMs.
In the reference link, the cylindrical source field spreads during propagation, reducing the acoustic energy intercepted by the receiving aperture.
In the shaped link, the transmitting WAM collimates the source field, while the receiving WAM focuses the arriving field onto the receiving aperture.
The underwater acoustic channel (UAC) denotes the water propagation region between the transmitting and receiving WAM assemblies.
The UAC length is measured between the assembly faces bordering this region.

At the transmitter ($\mathrm{T_x}$), an impedance-matched $\mathrm{WAM_1}$ converts the divergent source field into a plane wave to suppress lateral spreading.
At the receiver ($\mathrm{R_x}$), a reversed $\mathrm{WAM_1}$ performs the reciprocal transformation and concentrates the arriving field within the receiving aperture.
Additional WAM modules along the propagation path route the acoustic field toward a designated off-axis receiver.
Together, these transformations control source spreading, propagation direction and receiver focusing.
The increased acoustic energy collected at the intended receiver improves the acoustic margin for signal detection and information recovery.

Figure~\ref{FIG1}B illustrates two configurations of the shaped link.
Case~1 (Reciprocal Focusing) employs twin $\mathrm{WAM_1}$ modules for source collimation and receiver focusing.
The two WAMs interchange their collimating and focusing roles when the source and receiver positions are exchanged.
Case~2 (Directional Routing) adds a second set of twin $\mathrm{WAM_2}$ modules, each cascaded with $\mathrm{WAM_1}$, to steer acoustic energy along a customized directional path.
The receiving $\mathrm{WAM_1}$ then refocuses the arriving field onto an off-axis receiver.
Reciprocal focusing forms the direct link, and the hybrid arrangement extends it to directional routing.

\subsection*{Impedance design of twin metasurfaces}

\begin{figure}[!htbp]
	\centering
	\euwacfigure{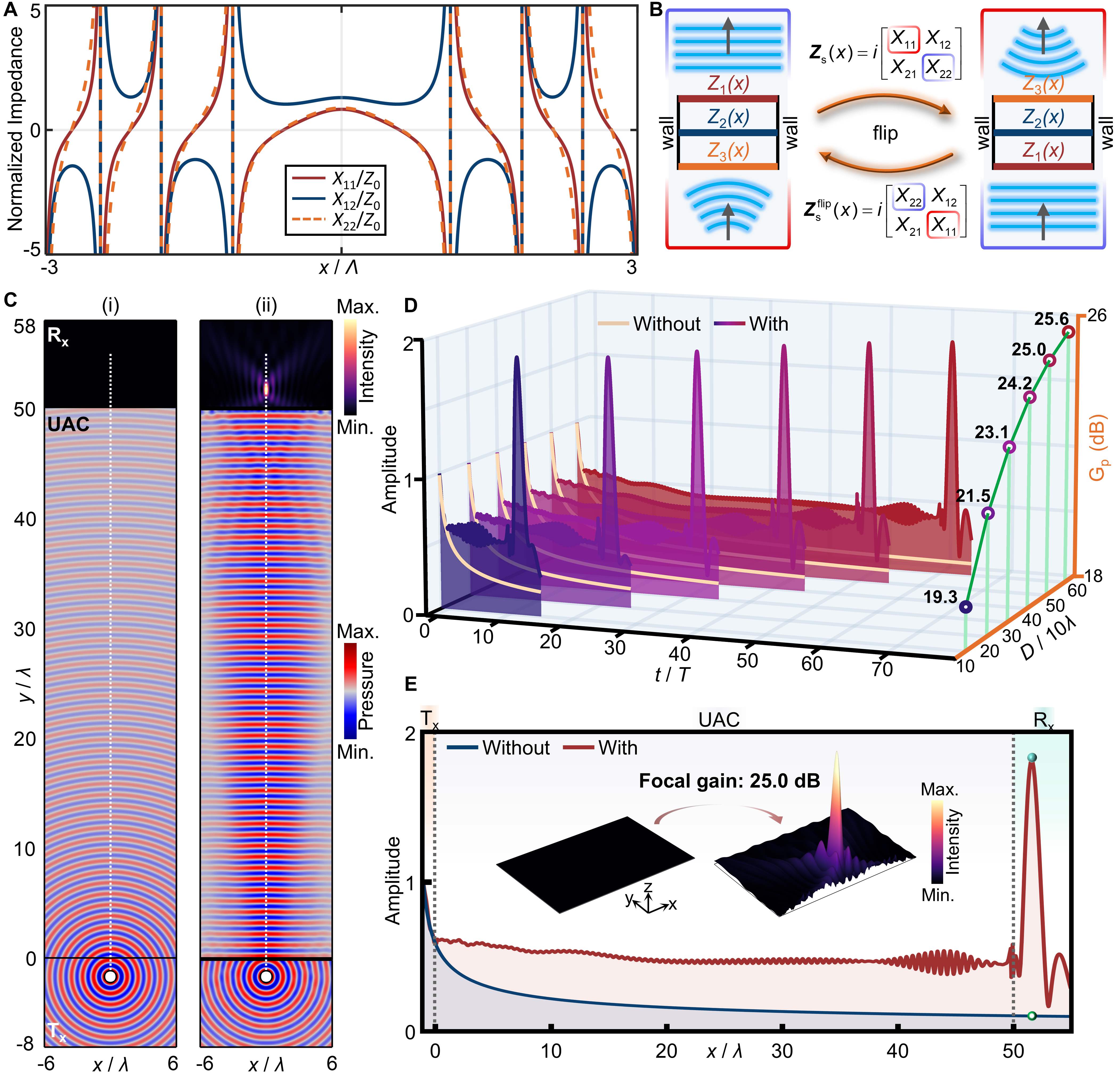}
	\caption{\textbf{Reciprocal collimation and focusing with twin WAMs.}
		\textbf{(A)} Normalized interface impedances $X_{11}/Z_0$, $X_{12}/Z_0$, and $X_{22}/Z_0$ for cylindrical-to-plane wave conversion. $Z_0$ is the characteristic impedance of water.
		\textbf{(B)} Three-membrane realization of the target impedance and its reversed configuration for reciprocal wavefront transformation.
		\textbf{(C)} Simulated acoustic fields of the reference link (i) and the shaped link (ii).
		\textbf{(D)} Receiving profiles and peak-pressure gains $G_{\mathrm{p}}$ for UAC propagation lengths from $10\lambda$ to $60\lambda$.
		\textbf{(E)} Centerline pressure amplitudes and 3D intensity distributions, showing a $25.0\,\mathrm{dB}$ enhancement at the receiving aperture.
		\label{FIG2}}
\end{figure}

To realize the prescribed wavefront transformations, we derive the required impedance profiles using a two-port interface model that relates the acoustic pressures and normal particle velocities on either side of each WAM:
\begin{equation}
	\begin{bmatrix}p_1\\p_2\end{bmatrix}
	=i\mathbf X
	\begin{bmatrix}q_1\\q_2\end{bmatrix},
	\qquad
	\mathbf X=\begin{bmatrix}X_{11}&X_{12}\\X_{12}&X_{22}\end{bmatrix},
	\label{eq:endpoint_boundary}
\end{equation}
where $p_1$ and $p_2$ are the complex pressure amplitudes at the two surface ports, and $q_1$ and $q_2$ are the corresponding normal particle velocities, defined as positive into the WAM. 
Both the fields and the impedance parameters vary along the surface coordinate $x$, and $i$ denotes the imaginary unit. 
The real symmetric matrix $\mathbf X$ describes a purely reactive and reciprocal interface. 
For prescribed boundary fields satisfying local normal-power balance, the required impedance matrix is
\begin{equation}
	\mathbf X=\frac{1}{\Delta}
	\begin{bmatrix}
		\operatorname{Re}(p_1^*q_2)&-\operatorname{Re}(p_1q_1^*)\\[3pt]
		-\operatorname{Re}(p_1q_1^*)&-\operatorname{Re}(q_1^*p_2)
	\end{bmatrix},
	\label{eq:endpoint_impedance}
\end{equation}
where $\Delta=\operatorname{Im}(q_1^*q_2)\neq0$.
The superscript $*$ denotes complex conjugation, while $\operatorname{Re}$ and $\operatorname{Im}$ denote the real and imaginary parts, respectively.

Applying this formulation to the prescribed cylindrical-to-planar field transformation yields the impedance profiles shown in Fig.~\ref{FIG2}A. 
The diagonal terms accommodate the different local normal impedances of the target fields, whereas the symmetric off-diagonal terms characterize reciprocal coupling between the two ports. 
A three-membrane configuration is designed to realize the resulting impedance response. 
The reversed membrane sequence exchanges the two ports, providing the complementary response required at the receiving end (Fig.~\ref{FIG2}B). 
Details of the field prescriptions and membrane-impedance derivation are provided in Supplementary Note~1.

We then numerically evaluate the resulting link over propagation distances from $10\lambda$ to $60\lambda$ at an operating frequency of $15\,\mathrm{kHz}$ in water. 
Figure~\ref{FIG2}C compares the acoustic fields of the reference (i) and shaped (ii) links, while Fig.~\ref{FIG2}D quantifies the peak-pressure gain as a function of propagation distance. 
The gain increases from $19.3\,\mathrm{dB}$ at $10\lambda$ to $25.6\,\mathrm{dB}$ at $60\lambda$, as geometric spreading increasingly reduces the pressure in the reference link. 
The greater relative gain at larger separations shows that source collimation and receiver focusing mitigate the effect of geometric spreading on reception over the simulated distances.
For the configuration shown in Fig.~\ref{FIG2}E, the received pressure amplitude is approximately 18 times that of the reference link, corresponding to a gain of $25.0\,\mathrm{dB}$. 
These results quantify the reception enhancement achieved by implementing the designed transformations at both ends of the link. 
We next experimentally evaluate the performance of fabricated twin WAMs.

\subsection*{Experimental demonstration of twin-WAM channel shaping}

\begin{figure}[!htbp]
	\centering
	\euwacfigure{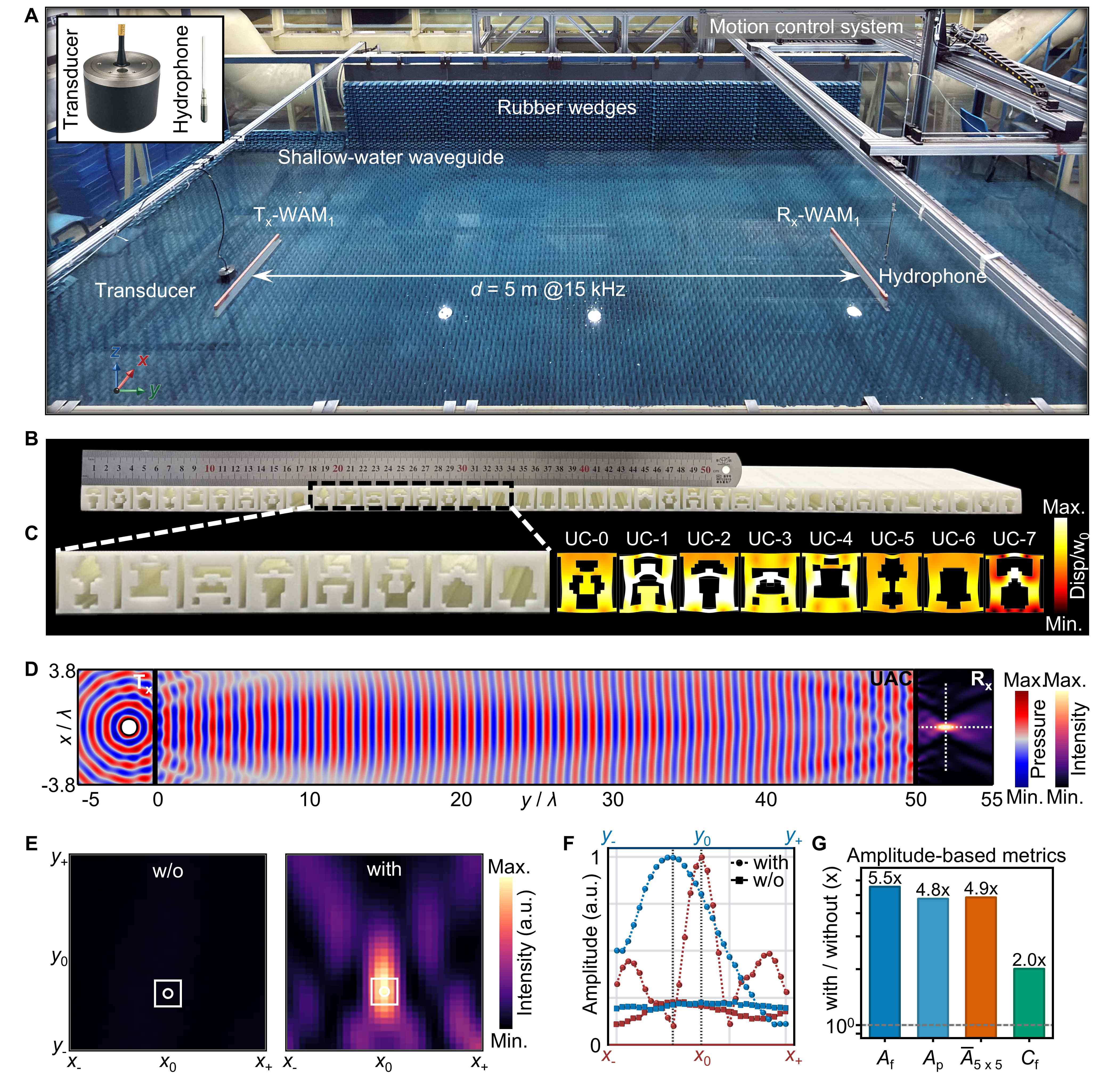}
	\caption{\textbf{Experimental validation of the reciprocal focusing link.}
		\textbf{(A)} Shallow-water waveguide with a $5\,\mathrm{m}$ UAC between the twin WAMs, operated at $15\,\mathrm{kHz}$. 
		The inset shows the cylindrical transducer and scanning hydrophone.
		\textbf{(B)} Fabricated $\mathrm{WAM}_{1}$ sample.
		\textbf{(C)} Enlarged sample view and the eight optimized UCs with their normalized displacement fields.
		\textbf{(D)} Full-wave simulation of the fabricated geometry, showing acoustic pressure in the $\mathrm{T_x}$ and UAC regions, and sound intensity in the $\mathrm{R_x}$ region.
		\textbf{(E)} Measured sound intensity distributions with and without WAMs, both normalized to the peak value with WAMs. 
		Sound intensity in \textbf{D, E} is represented by normalized squared pressure magnitude.
		The circle and square in \textbf{E} indicate the designed focus and the fixed $5\times5$ focal window, respectively.
		\textbf{(F)} Orthogonal profiles of pressure amplitude through the designed focus.
		\textbf{(G)} Measured amplitude ratios relative to the reference link: ratio at the designed focus ($A_{\mathrm{f}}=5.5$), global peak ratio ($A_{\mathrm{p}}=4.8$), and focal-window mean ratio ($\bar{A}_{5\times5}=4.9$).
		The factor $C_{\mathrm{f}}=2.0$ denotes the relative increase in amplitude contrast between the focus and the background.
		Coordinate labels in \textbf{E, F} denote $x_0=0$, $y_0=2\lambda$, $x_{\pm}=x_0\pm1.5\lambda$, and $y_{\pm}=y_0\pm1.5\lambda$.
		\label{FIG3}}
\end{figure}

To experimentally validate the twin-WAM design, we fabricated a pair of $\mathrm{WAM_1}$ modules and characterized their performance in a shallow-water waveguide. 
The two modules were separated by a $5\,\mathrm{m}$ underwater acoustic channel (UAC), corresponding to approximately $50\lambda$ at an operating frequency of $15\,\mathrm{kHz}$ (Fig.~\ref{FIG3}A). 
A cylindrical transducer served as the source, while a hydrophone mounted on a three-axis motion-control system mapped the acoustic field beyond the receiving WAM. 
Rubber wedges placed along the tank boundaries suppressed unwanted reflections.

The WAMs were realized using a phase-coding approach based on generalized Snell's law (GSL). 
Topology optimization was used to construct a reusable library of unit cells (UCs) with prescribed transmission phases and near-unity transmission amplitudes (Supplementary Note~2). 
Eight locally resonant UCs form the 3-bit phase library, providing the discrete phase states required to implement the target wavefront transformations (Fig.~\ref{FIG3}B, C). 
The fabricated geometries and their normalized displacement fields reveal the corresponding structural configurations and local elastic vibration modes (Fig.~\ref{FIG3}C). 
Mechanical coupling between adjacent UCs was constrained during optimization to preserve their designed responses upon assembly.
The optimization procedure, transmission characteristics and phase sequence used to construct $\mathrm{WAM_1}$ are provided in Fig.~S5.

Full-wave simulations of the fabricated geometry confirm the intended field evolution, from source collimation to receiver-side refocusing (Fig.~\ref{FIG3}D). 
The simulated pressure amplitude at the receiving focus is approximately $5.7$ times that of the reference link (Fig.~S7 and Supplementary Note~3). 
Independent measurements of individual WAMs further verify cylindrical-to-planar wave conversion and reciprocal focusing of an incident plane wave (Fig.~S8 and Supplementary Note~3).

We next measured the acoustic intensity distributions of the complete twin-WAM link. 
As shown in Fig.~\ref{FIG3}E, the shaped link produces a pronounced localized maximum near the designed receiving focus, whereas the reference link exhibits no comparable focal maximum across the measured region. 
The measured pressure amplitude at the designed focus is $5.5$ times that of the reference link, corresponding to a $30.6$-fold enhancement in focal intensity and a gain of $14.85\,\mathrm{dB}$. 
This result agrees closely with the simulated pressure-amplitude enhancement. 
Beyond the focal maximum, the global peak-amplitude ratio and the mean-amplitude ratio within a fixed $5\times5$ focal window are $4.8$ and $4.9$, respectively (Fig.~\ref{FIG3}G), indicating that the enhancement extends across the receiving region rather than being confined to a single spatial point.

To determine whether the increased received signal level translates into a practical communication advantage, we measured the source drive voltage required for successful decoding using four-level amplitude-shift keying (ASK). 
The shaped link achieved error-free decoding in the confirmation records at a drive voltage of $24\,\mathrm{mV}$, compared with $94\,\mathrm{mV}$ for the reference link.
Within the linear response regime, this reduction corresponds to a measured acoustic-margin advantage of $11.63\,\mathrm{dB}$ (Fig.~S11 and Supplementary Note~4). 
The decoding results thus connect the measured field enhancement to a lower source-excitation requirement for reliable information recovery. 
Together, these experiments establish the effectiveness of twin-WAM transmission over a $50\lambda$ underwater link and provide a physical basis for subsequent demonstrations of wireless acoustic control and image transmission.

\subsection*{Enhanced communication for wireless control and video transmission}

\begin{figure}[!htbp]
	\centering
	\euwacfigure{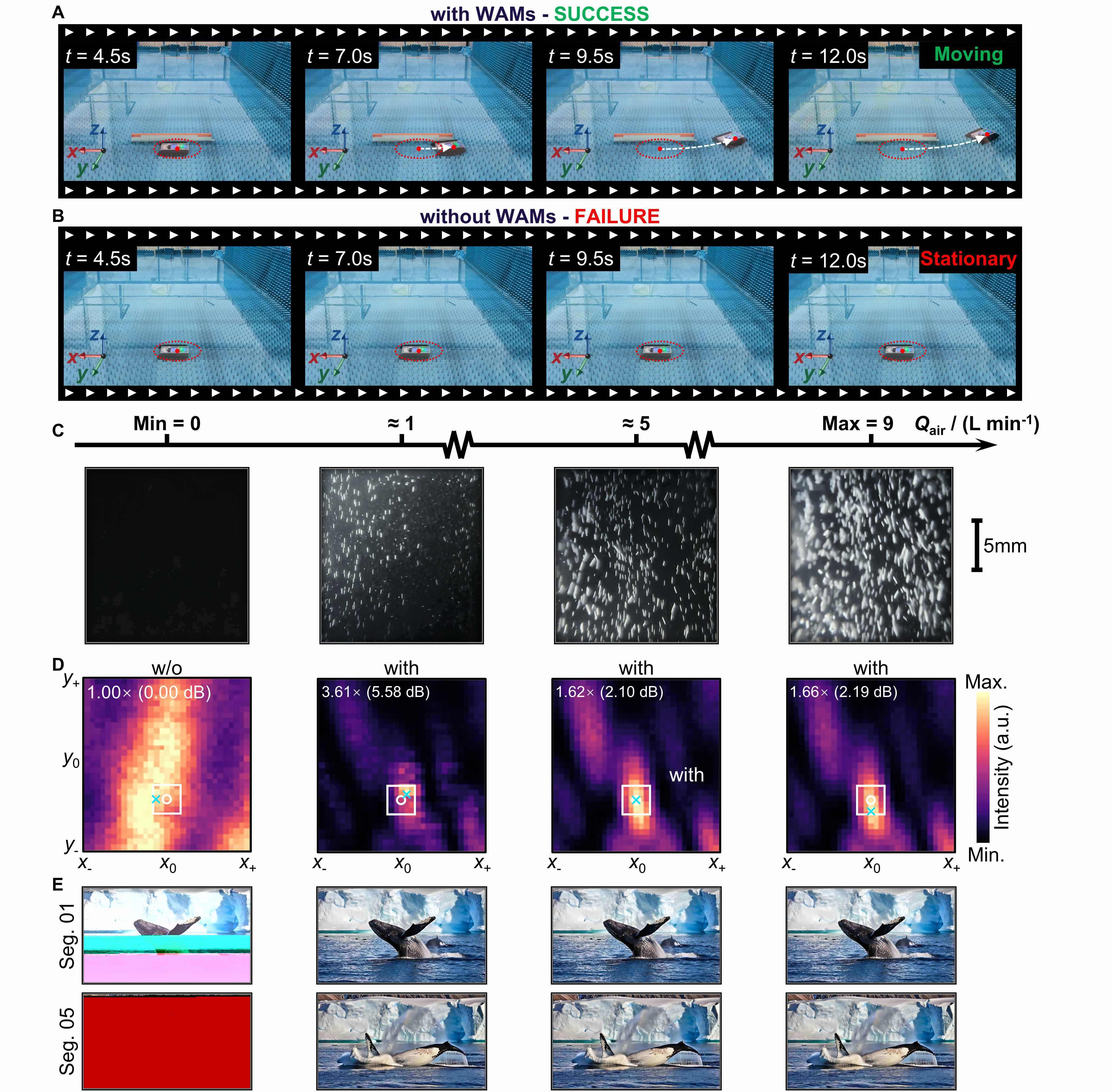}
	\caption{\textbf{Wireless acoustic control and bubble-perturbed 4K video transmission.}
		\textbf{(A and B)} Vehicle positions with (A) and without (B) twin WAMs at $t=4.5$, $7.0$, $9.5$, and $12.0\,\mathrm{s}$ under identical source excitation and onboard detection settings.
		Red dots mark vehicle positions, the red ellipse indicates the initial location, and the white dashed line traces the movement path.
		\textbf{(C)} The airflow rates and photographs for the reference link without WAMs or bubble injection and the shaped link at approximately $1$, $5$, and $9\,\mathrm{L\,min^{-1}}$ (scale bar, $5\,\mathrm{mm}$).
		Air is injected at the midpoint between the twin WAMs.
		\textbf{(D)} Normalized measured squared pressure distributions.
		The square, circle, and cross indicate the fixed $5\times5$ focal window, designed focus, and measured maximum within the window, respectively.
		Annotations give peak squared pressure ratios and gains relative to the reference link without bubble injection.
		\textbf{(E)} Representative frames reconstructed from files 01 and 05, with red and green symbols indicating unsuccessful and successful image recovery.
		Coordinate labels in \textbf{D} denote $x_0=0$, $y_0=2\lambda$, $x_{\pm}=x_0\pm1.5\lambda$, and $y_{\pm}=y_0\pm1.5\lambda$.
		The source video for the whale frames was acquired free of charge from Pixabay.
		\label{FIG4}}
\end{figure}

To examine the practical benefits of enhanced reception, we evaluated wireless control and information transmission through the twin-WAM link.
First, we used a continuous $15\,\mathrm{kHz}$ tone to trigger the forward motion of an underwater tracked vehicle. 
The vehicle was equipped with a hydrophone, a UNIHIKER M10 onboard computer and an STM32 controller for signal acquisition, tone detection and motor actuation (Supplementary Note~5). 
The onboard processor calculated the fast Fourier transform (FFT), extracted the peak spectral amplitude $A_{15}$ within $15\,\mathrm{kHz}\pm120\,\mathrm{Hz}$, and compared it with a fixed threshold $\tau=8$ on the unnormalized FFT scale. 
When $A_{15}\geq\tau$, the vehicle moved forward for $5\,\mathrm{s}$ before the motors stopped (Fig.~S13). 
The shaped and reference links were tested using identical source excitation, carrier frequency, initial vehicle position and onboard detection settings. 
In the shaped link, the received amplitude exceeded the detection threshold, triggering forward motion (Fig.~\ref{FIG4}A). 
In the reference link, the signal remained below the same threshold and failed to trigger the vehicle (Fig.~\ref{FIG4}B). 
Movies~S1 and~S2 show the corresponding responses. 
This comparison demonstrates how enhanced acoustic reception can translate into a control action under source excitation that is insufficient to activate the same controller through the reference link.

Digital information recovery was further examined by transmitting nine RGB888 frames extracted from a 4K source video through the same $5\,\mathrm{m}$ reciprocal-focusing link (Supplementary Note~6).
Each frame was encoded as a separate Motion-JPEG AVI file, yielding a total payload of $33{,}587{,}760$ bits. 
Four-level amplitude-shift keying (ASK) encoded two bits per $2\,\mathrm{ms}$ symbol, corresponding to an uncoded data rate of $1\,\mathrm{kbit\,s^{-1}}$ (Fig.~S14A). 
Under identical source excitation and receiver processing, the shaped link recovered all nine files byte for byte, whereas the reference link produced errors affecting a total of 2,274 bytes across the nine files. 
These errors severely degraded the reconstructed images (Fig.~S14B). 
Quantitatively, the mean peak signal-to-noise ratio (PSNR) and structural similarity index (SSIM), calculated relative to the original RGB888 frames, were $34.85\,\mathrm{dB}$ and $0.951$ for the shaped link, compared with $5.80\,\mathrm{dB}$ and $0.199$ for the reference link (Fig.~S14C). 
Movie~S3 compares the recovered frames. 
These results connect the acoustic reception enhancement to improved digital information recovery, demonstrating that the shaped link preserves the transmitted image data under conditions in which the reference link incurs substantial transmission errors.

Finally, we assessed communication performance under bubble perturbations introduced at the midpoint of the UAC between the twin WAMs. 
Airflow rates of approximately $1$, $5$ and $9\,\mathrm{L\,min^{-1}}$ were tested while maintaining the same source excitation and communication settings. 
The reference measurement was obtained without WAMs or bubble injection (Fig.~\ref{FIG4}C). 
Despite the introduced perturbations, the measured intensity distributions retained a localized maximum near the designed receiving focus at all three airflow rates (Fig.~\ref{FIG4}D). 
Using the peak sound intensity within the fixed $5\times5$ focal window as the reception metric, we obtained intensity ratios of $3.61$, $1.62$ and $1.66$ relative to the reference, corresponding to gains of $5.58$, $2.10$ and $2.19\,\mathrm{dB}$, respectively. 
Moreover, all nine transmitted video frames were successfully reconstructed at each tested airflow rate (Fig.~S15). 
The first and fifth frames shown in Fig.~\ref{FIG4}E illustrate the preserved visual content under bubble perturbations, in contrast to the substantial corruption observed in the reference link. 
Together, these experiments demonstrate that twin-WAM channel shaping supports threshold-based underwater control, improves digital image recovery and maintains communication functionality under the tested bubble-perturbation conditions.

\subsection*{Directional routing for underwater point-to-point communication}

\begin{figure}[!htbp]
	\centering
	\euwacfigure{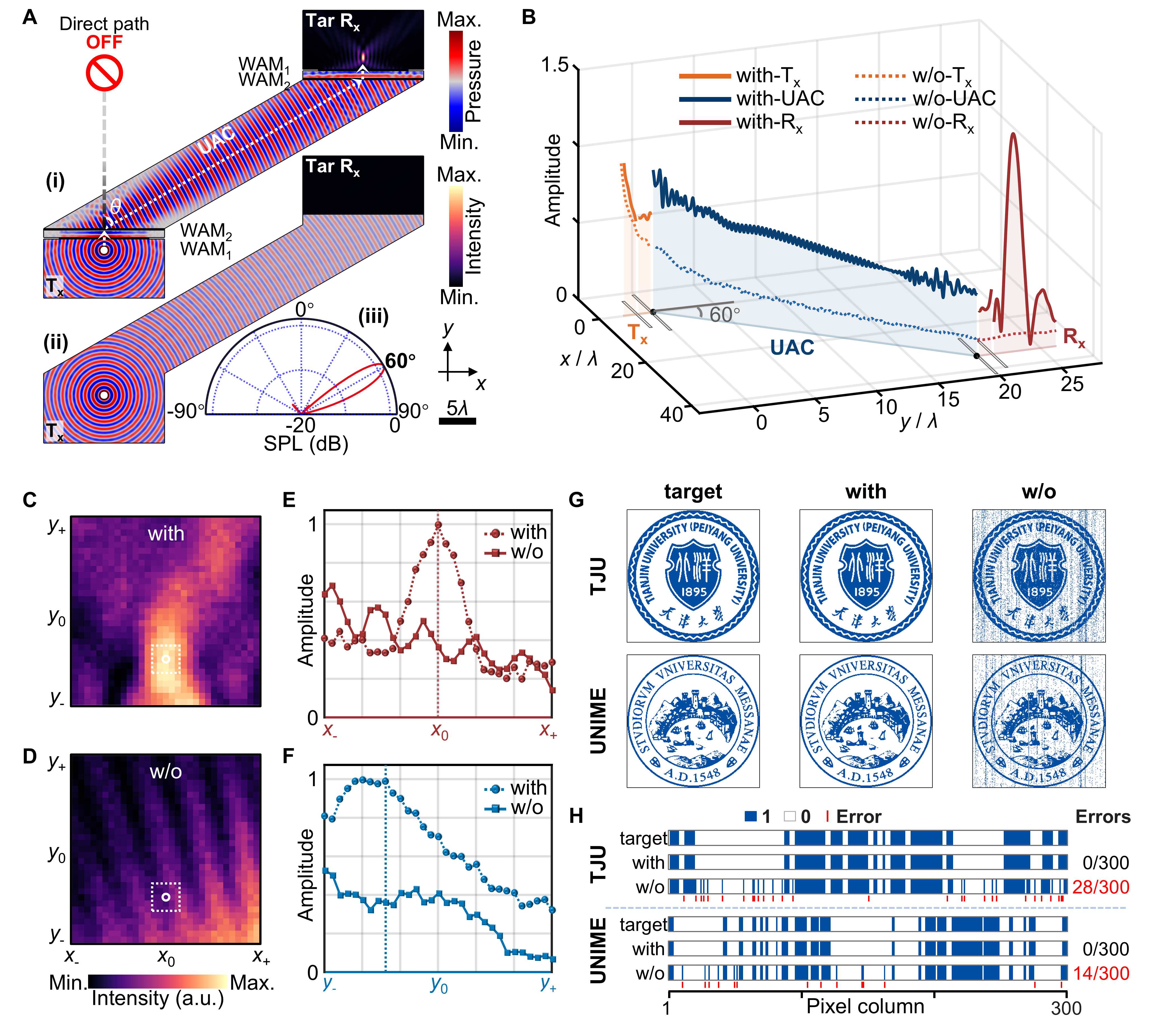}
	\caption{\textbf{Directional routing and image transmission with the twin cascaded WAMs.}
		\textbf{(A)} Simulated acoustic fields for the shaped link (i) and reference link (ii), with the angular SPL pattern for routing at $60^{\circ}$ (iii).
		\textbf{(B)} Pressure amplitude profiles in the transmitting, UAC and receiving regions; solid and dotted curves denote the links with and without WAMs, respectively.
		\textbf{(C and D)} Measured sound intensity distributions with WAMs (\textbf{C}) and without WAMs (\textbf{D}), represented by squared pressure and normalized to the peak value with WAMs.
		The circle and dashed square mark the designed receiving position and fixed $5\times5$ focal window, respectively.
		\textbf{(E and F)} Pressure amplitude profiles through the designed receiving position along $x$ at $y=y_0$ (\textbf{E}) and along $y$ at $x=x_0$ (\textbf{F}).
		\textbf{(G)} Target TJU and UNIME images and their reconstructions with and without WAMs.
		Each image contains $90{,}000$ payload bits.
		\textbf{(H)} Binary pixel values along the central row (row 150) of the target and reconstructed images.
		Blue and white denote display pixel values of 1 and 0, respectively.
		Red ticks mark mismatched pixels, and the counts on the right give the number of errors among the 300 pixels in each row.
		Coordinate labels in \textbf{C-F} denote $x_0=0$, $y_0=2\lambda$, $x_{\pm}=x_0\pm1.5\lambda$, and $y_{\pm}=y_0\pm1.5\lambda$.
		\label{FIG5}}
\end{figure}

Beyond direct focusing, the twin-WAM architecture can be extended to point-to-point communication along a prescribed oblique path.
In Case~2, the transmitting $\mathrm{WAM_1}$ collimates the cylindrical source field, while the cascaded $\mathrm{WAM_2}$ redirects the wave towards a receiver positioned at $60^{\circ}$. 
At the receiving end, the complementary WAM assembly redirects and refocuses the incoming field onto the target aperture. 
As shown in Fig.~\ref{FIG5}A, B, simulations reveal a dominant sound-pressure-level (SPL) lobe along the prescribed direction and a localized maximum at the receiver, in contrast to the spatially dispersed field in the reference link. 
The impedance design, inverse optimization of the routing WAMs, and full-wave simulations are detailed in Supplementary Notes~1-3.

To experimentally validate the routing configuration, we fabricated four WAM modules and measured the acoustic fields along the oblique link (Supplementary Fig.~S16). 
The measured intensity distributions in Fig.~\ref{FIG5}C, D show enhanced acoustic concentration near the intended receiving position. The pressure profiles in Fig.~\ref{FIG5}E, F further confirm the formation of a localized receiving maximum. At the designed focus, the measured pressure amplitude is $2.73$ times that of the reference link, corresponding to a pressure-level gain of $8.73\,\mathrm{dB}$. The fraction of measured intensity within a fixed $5\times5$ focal window also increases from $3.18\%$ to $8.64\%$. These results demonstrate that twin-WAM channel shaping supports enhanced reception even when the communication path is redirected away from the direct source-receiver axis.

To evaluate information transmission through the routed link, we transmitted two $300\times300$ binary logo images, each containing $90{,}000$ payload bits.
On-off keying encoded bit 1 as a $0.8\,\mathrm{ms}$ burst at $15\,\mathrm{kHz}$, with a bit interval of $4\,\mathrm{ms}$.
Under identical source excitation at $0.4\,\mathrm{V}$ and the same offline decoding procedure, both images were reconstructed without observed bit errors through the shaped link. 
By contrast, the reference link yielded bit-error rates (BERs) of $10.19\%$ for TJU and $6.65\%$ for UNIME (Fig.~\ref{FIG5}G). 
The pixel-level comparisons in Fig.~\ref{FIG5}H provide a visual illustration of the difference in reconstruction fidelity. 
Furthermore, the minimum tested source voltage yielding zero observed bit errors decreased from $0.75\,\mathrm{V}$ for the reference link to $0.25\,\mathrm{V}$ for the shaped link (Fig.~S17 and Supplementary Note~7). 
These results establish that directional acoustic routing can support reliable point-to-point image transmission while reducing the source drive required for successful decoding under the tested conditions.

Beyond the demonstrated point-to-point link, simulations of a splitting WAM further extend the design framework to multiple receiving terminals, enabling symmetric and asymmetric power division (Supplementary Note~8). 
This capability points towards configurable underwater acoustic networks in which propagation paths and energy delivery to different receivers can be jointly designed.

\section*{DISCUSSION}
In summary, this work demonstrates end-to-end twin metasurfaces for shaping underwater acoustic channels toward stable, long-range wireless communication and control.
Rather than relying solely on signal processing to recover information from a spreading acoustic field, twin WAMs jointly engineer wave propagation and reception across the complete link: one controls the spatial evolution of the transmitted field, while the other concentrates the arriving energy within the target receiving aperture.
Across a $50\lambda$ channel, this physical-layer strategy delivers a $30.6$-fold enhancement in focal intensity and an $11.63\,\mathrm{dB}$ acoustic-margin advantage, lowering the source drive required for reliable decoding.
The enhanced reception directly enables real-time wireless actuation of an underwater vehicle, byte-for-byte recovery of 4K video frames, and robust image reconstruction under controlled bubble perturbations.
In addition, this purely passive configuration requires no multichannel electronics and naturally integrates with standard single-transducer modems, which is particularly advantageous for applications such as ocean exploration and autonomous underwater operations.

This prototype uses 3D-printed resin with sealed air cavities for proof-of-concept validation in a shallow-water waveguide. 
Practical ocean deployment will require stronger pressure resistance and a wider operating bandwidth. 
Future designs can meet these demands by adopting high-strength metallic or composite structures along with multi-resonant unit cells. 
These improvements will help extend twin-WAM links to greater depths and higher data rates.
Field tests under dynamic ocean currents \cite{Ghannadrezaii2025ChannelStateInformation} and evolving multipath conditions \cite{Preisig2004SurfaceWaveFocusing} will also be essential for validating performance in realistic marine environments. 

Beyond single-link performance, the modular and reciprocal design of twin metasurfaces provides a clear path toward multi-node underwater networks. 
Passive modules can be combined to steer sound along off-axis paths or divide acoustic energy among multiple receivers. 
Future integration with mechanically or electrically reconfigurable WAMs could further enable beam tracking for moving underwater vehicles. 
These prospects position end-to-end twin metasurfaces as a promising foundation for next-generation underwater acoustic communication and control systems that combine stable reception, compact hardware, and scalable deployment.

\section*{MATERIALS AND METHODS}
\subsection*{Numerical simulation}

Finite element simulations were performed in COMSOL Multiphysics using the frequency-domain Pressure Acoustics interface.
The ideal models represented each WAM by interior impedance membranes, while the structural models resolved the epoxy geometry and enclosed air cavities.
For the structural models in Fig.~\ref{FIG3}D, the Pressure Acoustics Module including the water and air domains was coupled to the Solid Mechanics Module with the epoxy domain through the Acoustic-Structure Boundary condition.
This coupling applies acoustic pressure to the solid and transfers its normal acceleration to the adjacent fluid.
Perfectly matched layers absorbed outgoing waves in the shaped link models.
Periodic models were used to evaluate the transmission responses of individual UCs and supercells before assembling the WAMs.
Excitation fields, material properties, boundary dimensions, mesh settings, and optimization procedures are specified in Supplementary Notes~1-3.
The pressure gains in Figs.~\ref{FIG2}-\ref{FIG5} were calculated as $G_{\mathrm p}=20\log_{10}(|p_{\mathrm{Rx}}^{\mathrm{with}}|/(|p_{\mathrm{Rx}}^{\mathrm{without}}|))$, and the superscripts indicate the cases with or without the WAMs.
Spatial selectivity and the target and non-target observation lines are defined in Supplementary Note~3; the splitting extension is described in Supplementary Note~8.

\subsection*{Experimental measurements}

The samples were fabricated from Somos EvoLVe 128 resin using a stereolithography printer (Lite600, UnionTech) with a printing resolution of $0.05\,\mathrm{mm}$.
All testing samples were sealed with transparent polyethylene terephthalate (PET) double-sided adhesive tape of nominal thickness $0.1\,\mathrm{mm}$ to prevent water from entering the air cavities.
The waveguide facility comprised a $9 \,\mathrm{m}\times4 \,\mathrm{m}\times1.2 \,\mathrm{m}$ tank equipped with absorbing rubber wedges along the side walls and bottom \cite{Li2025ShallowWaterWaveguide}.
The water depth was set to $15\,\mathrm{cm}$, making the tops of the samples just submerged underwater.
The water-air interface provided a pressure-release upper boundary, while the absorbing bottom reduced reflections from below.
This combination of boundaries supports acoustic field measurements in a horizontal plane within the shallow water layer.
The rubber wedges around the water tank reduced reflections returning from the tank perimeter.
A cylindrical transducer (T313, Neptune Sonar; diameter $108\,\mathrm{mm}$, height $74\,\mathrm{mm}$) generated the acoustic field.
A hydrophone (Type 8103, Br\"uel \& Kj{\ae}r; diameter $9.5\,\mathrm{mm}$) mounted on a three-axis motion control system sampled the receiving field.
Reported drive voltages denote peak amplitude settings at the signal-generator output.
Field normalization and spatial averaging are defined in Supplementary Note~3, and the scan grid for the routed link is specified in Supplementary Note~7.
Payload processing, voltage sweeps, and onboard detection are detailed in the corresponding experimental notes.

\section*{Acknowledgments}
The authors would like to thank Ms. Mu Jiang and Ms. Zhi-Tong Zhang (Tianjin University, China) for their helpful participation.

\noindent\textbf{Funding:} This work was supported by the National Natural Science Foundation of China (Grant Nos.~12632005 and 12502111).
Additional support was provided by the Postdoctoral Fellowship Program of CPSF (Grant No.~GZB20240526), the China Postdoctoral Science Foundation (Grant Nos.~2025T180529 and 2025M771871), and the China Scholarship Council (Grant No. 202406250219).

\noindent\textbf{Author contributions:} C.-Y.L., H.-T.Z. and Y.-F.W. conceived and designed the research.
C.-Y.L., Y.-Y.L., and H.-Y.J. fabricated the samples and performed the experiments.
C.-Y.L. and H.-T.Z. analysed the data.
H.-T.Z., B.A., G.F., Y.-F.W., and Y.-S.W. supervised the research.
C.-Y.L. wrote the manuscript.
H.-T.Z., B.A., G.F., Y.-F.W., and Y.-S.W. revised the manuscript.
All authors discussed the results and reviewed the manuscript.

\noindent\textbf{Competing interests:} The authors declare no competing interests.

\section*{Supplementary Materials}
Supplementary Notes 1 to 8, Figs. S1 to S22, Table S1, and Movies S1 to S3.

% Append works that first appear in the Supplementary Materials, in citation order.
\nocite{Li2019CylindricalBianisotropic,Yu2011GeneralizedRefraction,Dong2022AchromaticMetasurfaces,Wang2004StructuralSimilarity}
\begingroup
\interlinepenalty=10000

\endgroup


\begin{thebibliography}{10}

\bibitem{Li2025UAC}
Z.~Li, M.~Chitre, M.~Stojanovic, Underwater acoustic communications.
\newblock {\it Nat. Rev. Electr. Eng.\/} {\bf 2}, 83--95 (2025).

\bibitem{Akyildiz2005UWSN}
I.~F. Akyildiz, D.~Pompili, T.~Melodia, Underwater acoustic sensor networks:
  research challenges.
\newblock {\it Ad Hoc Netw.\/} {\bf 3}, 257--279 (2005).

\bibitem{Kilfoyle2000Telemetry}
D.~B. Kilfoyle, A.~B. Baggeroer, The state of the art in underwater acoustic
  telemetry.
\newblock {\it IEEE J. Ocean. Eng.\/} {\bf 25}, 4--27 (2000).

\bibitem{Afzal2022UnderwaterImaging}
S.~S. Afzal, W.~Akbar, O.~Rodriguez, M.~Doumet, U.~Ha, R.~Ghaffarivardavagh,
  F.~Adib, Battery-free wireless imaging of underwater environments.
\newblock {\it Nat. Commun.\/} {\bf 13}, 5546 (2022).

\bibitem{Jaffe2017UnderwaterSwarm}
J.~S. Jaffe, P.~J.~S. Franks, P.~L.~D. Roberts, D.~Mirza, C.~Schurgers,
  R.~Kastner, A.~Boch, A swarm of autonomous miniature underwater robot
  drifters for exploring submesoscale ocean dynamics.
\newblock {\it Nat. Commun.\/} {\bf 8}, 14189 (2017).

\bibitem{Katzschmann2018SoftFish}
R.~K. Katzschmann, J.~DelPreto, R.~MacCurdy, D.~Rus, Exploration of underwater
  life with an acoustically controlled soft robotic fish.
\newblock {\it Sci. Robot.\/} {\bf 3}, eaar3449 (2018).

\bibitem{StojanovicPreisig2009Channels}
M.~Stojanovic, J.~Preisig, Underwater acoustic communication channels:
  Propagation models and statistical characterization.
\newblock {\it IEEE Commun. Mag.\/} {\bf 47}, 84--89 (2009).

\bibitem{Preisig2007Propagation}
J.~Preisig, Acoustic propagation considerations for underwater acoustic
  communications network development.
\newblock {\it SIGMOBILE Mob. Comput. Commun. Rev.\/} {\bf 11}, 2--10 (2007).

\bibitem{Chitre2008Advances}
M.~Chitre, S.~Shahabudeen, M.~Stojanovic, Underwater acoustic communications
  and networking: Recent advances and future challenges.
\newblock {\it Mar. Technol. Soc. J.\/} {\bf 42}, 103--116 (2008).

\bibitem{Stojanovic1996HighSpeed}
M.~Stojanovic, Recent advances in high-speed underwater acoustic
  communications.
\newblock {\it IEEE J. Ocean. Eng.\/} {\bf 21}, 125--136 (1996).

\bibitem{Li2008Multicarrier}
B.~Li, S.~Zhou, M.~Stojanovic, L.~Freitag, P.~Willett, Multicarrier
  communication over underwater acoustic channels with nonuniform {Doppler}
  shifts.
\newblock {\it IEEE J. Ocean. Eng.\/} {\bf 33}, 198--209 (2008).

\bibitem{Li2009MIMOOFDM}
B.~Li, J.~Huang, S.~Zhou, K.~Ball, M.~Stojanovic, L.~Freitag, P.~Willett,
  {MIMO-OFDM} for high-rate underwater acoustic communications.
\newblock {\it IEEE J. Ocean. Eng.\/} {\bf 34}, 634--644 (2009).

\bibitem{Xi2025GhostImaging}
Q.~Xi, B.-H. Ma, J.-Z. Liu, Z.-L. Li, Z.-C. Chang, Z.-Y. Tian, L.-S. Zeng,
  Y.-G. Peng, X.-F. Zhu, Z.-B. Ma, Implementation of anti-interference and
  high-speed underwater acoustic communication via chip-level parallel ghost
  imaging.
\newblock {\it Adv. Funct. Mater.\/} {\bf 35}, e07976 (2025).

\bibitem{Decarpigny1991Projectors}
J.-N. Decarpigny, B.~Hamonic, O.~B. Wilson, The design of low frequency
  underwater acoustic projectors: present status and future trends.
\newblock {\it IEEE J. Ocean. Eng.\/} {\bf 16}, 107--122 (1991).

\bibitem{Lu2019SpiralWave}
W.~Lu, R.~Guo, Y.~Lan, H.~Sun, S.~Li, T.~Zhou, Underwater spiral wave sound
  source based on phased array with three transducers.
\newblock {\it Sensors\/} {\bf 19}, 3192 (2019).

\bibitem{Li2024UnderwaterOAM}
Z.~Li, Q.~Zhang, F.~Qu, Y.~Wei, X.~Tu, J.~Xu, W.~Xu, L.~Yang, High-speed
  underwater acoustic orbital angular momentum communications.
\newblock {\it IEEE J. Ocean. Eng.\/} {\bf 49}, 1588--1604 (2024).

\bibitem{Edelmann2002TimeReversal}
G.~F. Edelmann, T.~Akal, W.~S. Hodgkiss, S.~Kim, W.~A. Kuperman, H.~C. Song, An
  initial demonstration of underwater acoustic communication using time
  reversal.
\newblock {\it IEEE J. Ocean. Eng.\/} {\bf 27}, 602--609 (2002).

\bibitem{Derode2003TimeReversal}
A.~Derode, A.~Tourin, J.~de~Rosny, M.~Tanter, S.~Yon, M.~Fink, Taking advantage
  of multiple scattering to communicate with time-reversal antennas.
\newblock {\it Phys. Rev. Lett.\/} {\bf 90}, 014301 (2003).

\bibitem{Woollett1980SizeConstraints}
R.~S. Woollett, Basic problems caused by depth and size constraints in
  low-frequency underwater transducers.
\newblock {\it J. Acoust. Soc. Am.\/} {\bf 68}, 1031--1037 (1980).

\bibitem{Smirnov2011LowFrequencyArray}
I.~P. Smirnov, V.~G. Burdukovskaya, A.~G. Koshkin, A.~I. Khil'ko, Excitation of
  low-frequency acoustical signals by a vertical array of interacting emitters
  in oceanic waveguides.
\newblock {\it Acoust. Phys.\/} {\bf 57}, 83--93 (2011).

\bibitem{ChenHu2019CylPlane}
Y.~Chen, G.~Hu, Broadband and high-transmission metasurface for converting
  underwater cylindrical waves to plane waves.
\newblock {\it Phys. Rev. Appl.\/} {\bf 12}, 044046 (2019).

\bibitem{Li2015PassivePhasedArray}
Y.~Li, X.~Jiang, B.~Liang, J.-C. Cheng, L.~Zhang, Metascreen-based acoustic
  passive phased array.
\newblock {\it Phys. Rev. Appl.\/} {\bf 4}, 024003 (2015).

\bibitem{Martin2015UnderwaterLens}
T.~P. Martin, C.~J. Naify, E.~A. Skerritt, C.~N. Layman, M.~Nicholas, D.~C.
  Calvo, G.~J. Orris, D.~Torrent, J.~S\'anchez-Dehesa, Transparent
  gradient-index lens for underwater sound based on phase advance.
\newblock {\it Phys. Rev. Appl.\/} {\bf 4}, 034003 (2015).

\bibitem{Assouar2018AcousticMetasurfaces}
B.~Assouar, B.~Liang, Y.~Wu, Y.~Li, J.-C. Cheng, Y.~Jing, Acoustic
  metasurfaces.
\newblock {\it Nat. Rev. Mater.\/} {\bf 3}, 460--472 (2018).

\bibitem{Ma2014HybridResonances}
G.~Ma, M.~Yang, S.~Xiao, Z.~Yang, P.~Sheng, Acoustic metasurface with hybrid
  resonances.
\newblock {\it Nat. Mater.\/} {\bf 13}, 873--878 (2014).

\bibitem{Li2014FullControl}
Y.~Li, X.~Jiang, R.-q. Li, B.~Liang, X.-y. Zou, L.-l. Yin, J.-C. Cheng,
  Experimental realization of full control of reflected waves with
  subwavelength acoustic metasurfaces.
\newblock {\it Phys. Rev. Appl.\/} {\bf 2}, 064002 (2014).

\bibitem{Xie2017Coding}
B.~Xie, K.~Tang, H.~Cheng, Z.~Liu, S.~Chen, J.~Tian, Coding acoustic
  metasurfaces.
\newblock {\it Adv. Mater.\/} {\bf 29}, 1603507 (2017).

\bibitem{Dong2023UnderwaterMetamaterials}
E.~Dong, P.~Cao, J.~Zhang, S.~Zhang, N.~X. Fang, Y.~Zhang, Underwater acoustic
  metamaterials.
\newblock {\it Natl. Sci. Rev.\/} {\bf 10}, nwac246 (2023).

\bibitem{Zhou2021NonlocalWAM}
H.-T. Zhou, W.-X. Fu, Y.-F. Wang, Y.-S. Wang, High-efficiency ultrathin
  nonlocal waterborne acoustic metasurface.
\newblock {\it Phys. Rev. Appl.\/} {\bf 15}, 044046 (2021).

\bibitem{Zhou2024FSI}
H.-T. Zhou, M.~Jiang, J.-H. Zhu, Y.~Li, Q.~Li, Y.-F. Wang, C.-W. Qiu, Y.-S.
  Wang, Underwater scattering exceptional point by metasurface with fluid-solid
  interaction.
\newblock {\it Adv. Funct. Mater.\/} {\bf 34}, 2404282 (2024).

\bibitem{Chen2019UnderwaterFocusing}
J.~Chen, J.~Rao, D.~Lisevych, Z.~Fan, Broadband ultrasonic focusing in water
  with an ultra-compact metasurface lens.
\newblock {\it Appl. Phys. Lett.\/} {\bf 114}, 104101 (2019).

\bibitem{Li2024JanusWAM}
C.-Y. Li, H.-T. Zhou, X.-S. Li, Y.-F. Wang, Y.-S. Wang, Janus metasurface for
  underwater sound manipulation.
\newblock {\it Adv. Funct. Mater.\/} {\bf 34}, 2408572 (2024).

\bibitem{Wang2026UnderwaterHolography}
S.-H. Wang, Z.-B. Lin, L.-S. Zeng, Y.-G. Peng, X.-F. Zhu, Three-dimensional
  underwater acoustic holography based on a genetic algorithm--optimized binary
  metasurface.
\newblock {\it Phys. Rev. Appl.\/} {\bf 25}, 034082 (2026).

\bibitem{Tong2020MetaSkin}
L.~Tong, Z.~Xiong, Y.-X. Shen, Y.-G. Peng, X.-Y. Huang, L.~Ye, M.~Tang, F.-Y.
  Cai, H.-R. Zheng, J.-B. Xu, G.~J. Cheng, X.-F. Zhu, An acoustic meta-skin
  insulator.
\newblock {\it Adv. Mater.\/} {\bf 32}, 2002251 (2020).

\bibitem{Sun2021PentamodeCommunication}
Z.~Sun, Y.~Shi, X.~Sun, H.~Jia, Z.~Jin, K.~Deng, J.~Yang, Underwater acoustic
  multiplexing communication by pentamode metasurface.
\newblock {\it J. Phys. D: Appl. Phys.\/} {\bf 54}, 205303 (2021).

\bibitem{Ma2026AchromaticCommunication}
M.~Ma, H.~Gao, W.~Zhang, Q.~Wang, D.~Wang, J.~Zhu, Z.~Su, Achromatic ultrasound
  metalens for enhanced multiplexing underwater communications.
\newblock {\it Phys. Rev. Appl.\/} {\bf 25}, 014060 (2026).

\bibitem{Xie2014WavefrontModulation}
Y.~Xie, W.~Wang, H.~Chen, A.~Konneker, B.-I. Popa, S.~A. Cummer, Wavefront
  modulation and subwavelength diffractive acoustics with an acoustic
  metasurface.
\newblock {\it Nat. Commun.\/} {\bf 5}, 5553 (2014).

\bibitem{DiazRubio2017ScatteringFree}
A.~D\'{\i}az-Rubio, S.~A. Tretyakov, Acoustic metasurfaces for scattering-free
  anomalous reflection and refraction.
\newblock {\it Phys. Rev. B\/} {\bf 96}, 125409 (2017).

\bibitem{Li2018Bianisotropic}
J.~Li, C.~Shen, A.~Díaz-Rubio, S.~A. Tretyakov, S.~A. Cummer, Systematic
  design and experimental demonstration of bianisotropic metasurfaces for
  scattering-free manipulation of acoustic wavefronts.
\newblock {\it Nat. Commun.\/} {\bf 9}, 1342 (2018).

\bibitem{Tian2024GeneralizedImpedance}
Y.-Z. Tian, Y.-F. Wang, V.~Laude, Y.-S. Wang, Generalized acoustic impedance
  metasurface.
\newblock {\it Commun. Phys.\/} {\bf 7}, 34 (2024).

\bibitem{Tian2024ArbitraryImpedance}
Y.-Z. Tian, Z.-R. Wei, Y.-F. Wang, V.~Laude, Y.-S. Wang, Adjustable
  phase-amplitude-phase acoustic metasurface for the implementation of
  arbitrary impedance matrices.
\newblock {\it Research\/} {\bf 7}, 0502 (2024).

\bibitem{Zhou2022ImpedanceWAM}
H.-T. Zhou, W.-X. Fu, X.-S. Li, Y.-F. Wang, Y.-S. Wang, Loosely coupled
  reflective impedance metasurfaces: Precise manipulation of waterborne sound
  by topology optimization.
\newblock {\it Mech. Syst. Signal Process.\/} {\bf 177}, 109228 (2022).

\bibitem{Fan2020WaterborneMetagratings}
L.~Fan, J.~Mei, Metagratings for waterborne sound: Various functionalities
  enabled by an efficient inverse-design approach.
\newblock {\it Phys. Rev. Appl.\/} {\bf 14}, 044003 (2020).

\bibitem{Cao2024UnderwaterMetagratings}
J.~Cao, H.~Ma, S.~Xie, J.~Li, Y.~Li, Q.~Cheng, Highly efficient abnormal
  reflection via underwater acoustic metagratings.
\newblock {\it Phys. Rev. Appl.\/} {\bf 21}, 034015 (2024).

\bibitem{Ghannadrezaii2025ChannelStateInformation}
H.~Ghannadrezaii, J.-F. Bousquet, Demonstration of underwater channel state
  information acquisition in {Grand Passage, Nova Scotia}.
\newblock {\it IEEE J. Ocean. Eng.\/} {\bf 50}, 462--476 (2025).

\bibitem{Preisig2004SurfaceWaveFocusing}
J.~C. Preisig, G.~B. Deane, Surface wave focusing and acoustic communications
  in the surf zone.
\newblock {\it J. Acoust. Soc. Am.\/} {\bf 116}, 2067--2080 (2004).

\bibitem{Li2025ShallowWaterWaveguide}
C.-Y. Li, H.-T. Zhou, Y.-F. Wang, Y.-S. Wang, Shallow-water waveguide with
  hybrid boundaries for underwater acoustic metamaterial measurements.
\newblock {\it Phys. Rev. Appl.\/} {\bf 24}, 054074 (2025).

\bibitem{Li2019CylindricalBianisotropic}
J.~Li, A.~D\'{i}az-Rubio, C.~Shen, Z.~Jia, S.~Tretyakov, S.~Cummer, Highly
  efficient generation of angular momentum with cylindrical bianisotropic
  metasurfaces.
\newblock {\it Phys. Rev. Appl.\/} {\bf 11}, 024016 (2019).

\bibitem{Yu2011GeneralizedRefraction}
N.~Yu, P.~Genevet, M.~A. Kats, F.~Aieta, J.-P. Tetienne, F.~Capasso,
  Z.~Gaburro, Light propagation with phase discontinuities: Generalized laws of
  reflection and refraction.
\newblock {\it Science\/} {\bf 334}, 333--337 (2011).

\bibitem{Dong2022AchromaticMetasurfaces}
H.-W. Dong, C.~Shen, S.-D. Zhao, W.~Qiu, H.~Zheng, C.~Zhang, S.~A. Cummer,
  Y.-S. Wang, D.~Fang, L.~Cheng, Achromatic metasurfaces by dispersion
  customization for ultra-broadband acoustic beam engineering.
\newblock {\it Natl. Sci. Rev.\/} {\bf 9}, nwac030 (2022).

\bibitem{Wang2004StructuralSimilarity}
Z.~Wang, A.~C. Bovik, H.~R. Sheikh, E.~P. Simoncelli, Image quality assessment:
  from error visibility to structural similarity.
\newblock {\it IEEE Trans. Image Process.\/} {\bf 13}, 600--612 (2004).

\end{thebibliography}
\end{document}

\begingroup\linespread{1}\selectfont
\begin{center}
{\fontsize{16}{20}\selectfont Supplementary Materials for\par}
\vspace{8pt}
{\fontsize{14}{18}\selectfont\bfseries End-to-end acoustic channel shaping with twin metasurfaces for stable long-range underwater communication\par}
\vspace{8pt}
{\fontsize{10.5}{14}\selectfont
Chen-Yang Li$^{1,2}$, Hong-Tao Zhou$^{1,3,*}$, Yi-Yang Liu$^1$, Hou-Yi Jiang$^1$,\\
Badreddine Assouar$^{4}$, Giovanni Finocchio$^{2,*}$, Yan-Feng Wang$^{1,5,*}$, Yue-Sheng Wang$^{1,6}$\par}
\vspace{7pt}
{\fontsize{9}{11}\selectfont
$^1$Department of Mechanics, School of Mechanical Engineering, Tianjin University, Tianjin 300350, China\par
$^2$Department of Mathematical and Computer Sciences, Physical Sciences and Earth Sciences,\\University of Messina, Messina I-98166, Italy\par
$^3$Department of Electrical and Computer Engineering, National University of Singapore, Singapore 117583, Singapore\par
$^4$Universite de Lorraine, CNRS, Institut Jean Lamour, Nancy 54000, France\par
$^5$National Key Laboratory of Vehicle Power System, Tianjin 300350, China\par
$^6$Institute of Engineering Mechanics, Beijing Jiaotong University, Beijing 100044, China\par}
\end{center}
\vspace{8pt}
{\fontsize{12}{15}\selectfont\noindent\textbf{This PDF file includes:}\par}
\vspace{6pt}
\begingroup\fontsize{10}{14}\selectfont
\inventorylink{Note S1.}{Impedance design of twin WAMs.}{note:s1}
\inventorylink{Note S2.}{Phase-coding design and topology optimization of WAMs.}{note:s2}
\inventorylink{Note S3.}{Field validation and reception metrics.}{note:s3}
\inventorylink{Note S4.}{Decoding thresholds and acoustic margin of the reciprocal focusing link.}{note:s4}
\inventorylink{Note S5.}{Wireless acoustic control of an underwater vehicle.}{note:s5}
\inventorylink{Note S6.}{4K video transmission and robustness under bubble perturbations.}{note:s6}
\inventorylink{Note S7.}{Directional routing for point-to-point image transmission.}{note:s7}
\inventorylink{Note S8.}{Extension of channel shaping to split reception.}{note:s8}
\endgroup
\vspace{10pt}
\noindent\textbf{Other Supplementary Material for this manuscript includes the following:}\par\vspace{6pt}
\inventory{Movie S1 (.mp4 format).}{Wireless acoustic control of an underwater vehicle through the shaped link.}
\inventory{Movie S2 (.mp4 format).}{Wireless acoustic control of an underwater vehicle through the reference link.}
\inventory{Movie S3 (.mp4 format).}{4K video transmission through the shaped and reference links.}
\vfill
\noindent\rule{0.32\textwidth}{0.4pt}\par
{\fontsize{9}{12}\selectfont\noindent$^*$Corresponding authors\par
\noindent\textit{Email addresses:} zhouhongtao@tju.edu.cn (H.-T. Zhou); gfinocchio@unime.it (G. Finocchio); wangyanfeng@tju.edu.cn (Y.-F. Wang).\par}
\endgroup

\clearpage
\begingroup\linespread{1.1}\selectfont
\noindent{\fontsize{12}{15}\selectfont\textbf{Supplementary figures and table}}\par\vspace{10pt}
\inventorylink{Fig. S1.}{Reciprocal collimation and focusing in the interface impedance model.}{fig:s1}
\inventorylink{Fig. S2.}{Reciprocal refraction for directional routing.}{fig:s2}
\inventorylink{Fig. S3.}{Phase-coding design for reciprocal collimation and focusing.}{fig:s3}
\inventorylink{Fig. S4.}{Axial field comparison of phase-coding and interface impedance designs.}{fig:s4}
\inventorylink{Fig. S5.}{Optimized 3-bit phase library for reciprocal collimation and focusing.}{fig:s5}
\inventorylink{Fig. S6.}{Optimized WAM for directional routing.}{fig:s6}
\inventorylink{Fig. S7.}{Reciprocal focusing with the optimized twin WAMs.}{fig:s7}
\inventorylink{Fig. S8.}{Experimental collimation and focusing with individual WAMs.}{fig:s8}
\inventorylink{Fig. S9.}{Effect of layer spacing on directional routing and reception.}{fig:s9}
\inventorylink{Fig. S10.}{Spatial selectivity of the ideal routed link.}{fig:s10}
\inventorylink{Fig. S11.}{Decoding thresholds of the reciprocal focusing link.}{fig:s11}
\inventorylink{Fig. S12.}{Experimental arrangement and hardware for wireless acoustic control.}{fig:s12}
\inventorylink{Fig. S13.}{Onboard detection for wireless acoustic control.}{fig:s13}
\inventorylink{Fig. S14.}{4K video transmission and recovery through the reciprocal focusing link.}{fig:s14}
\inventorylink{Fig. S15.}{4K image recovery under controlled bubble perturbations.}{fig:s15}
\inventorylink{Fig. S16.}{Experimental arrangement and WAMs for directional point-to-point communication.}{fig:s16}
\inventorylink{Fig. S17.}{Decoding thresholds of the routed link.}{fig:s17}
\inventorylink{Fig. S18.}{End-to-end channel shaping for split reception.}{fig:s18}
\inventorylink{Fig. S19.}{Symmetric splitting and interface impedances.}{fig:s19}
\inventorylink{Fig. S20.}{Optimized structure for symmetric splitting.}{fig:s20}
\inventorylink{Fig. S21.}{Optimized structure for asymmetric splitting.}{fig:s21}
\inventorylink{Fig. S22.}{Split reception with the optimized symmetric and asymmetric WAMs.}{fig:s22}
\vspace{8pt}
\inventorylink{Table S1.}{Material properties used in the structural simulations.}{tab:parameters}
\endgroup

\clearpage
\pdfbookmark[1]{Note S1. Impedance design of twin WAMs}{bookmark:note:s1}
\section*{Supplementary Note 1. Impedance design of twin WAMs}
\phantomsection
\label{note:s1}

The interface impedance model describes the complementary field transformations used by the twin WAMs for reciprocal collimation, focusing and directional routing in Figs.~2 and~5.
We derive the interface response from the prescribed pressure and velocity fields, then construct a three-membrane representation for numerical implementation.

\subsection*{Reciprocal interface impedance}
\label{sec:methods_boundary}

The equivalent interface lies at $y=0$, with regions I and II occupying $y>0$ and $y<0$, respectively.
The unit normal is $\hat{\mathbf n}=\hat{\mathbf y}$, and the harmonic convention is $\exp(+i\omega t)$.
The angular frequency $\omega$, water density $\rho_{\mathrm w}$, and sound speed $c_{\mathrm w}$ define the wavenumber $k=\omega/c_{\mathrm w}$ and characteristic impedance $Z_0=\rho_{\mathrm w}c_{\mathrm w}$.
The wavelength is $\lambda=2\pi/k$.
At position $x$ along the interface, the port pressures and inward normal velocities form the vectors
\begin{equation}
\mathbf p=
\begin{bmatrix}p_1\\p_2\end{bmatrix},
\qquad
\mathbf q=
\begin{bmatrix}q_1\\q_2\end{bmatrix}
=
\begin{bmatrix}
-\hat{\mathbf n}\cdot\mathbf v_1\\
\hat{\mathbf n}\cdot\mathbf v_2
\end{bmatrix}.
\label{eq:methods_ports}
\end{equation}
The vectors $\mathbf v_1$ and $\mathbf v_2$ denote the particle velocities on the two sides.
A reciprocal reactive boundary satisfies
\begin{equation}
\mathbf p(x)=\mathbf Z_s(x)\mathbf q(x)
=i\mathbf X(x)\mathbf q(x),
\qquad
\mathbf X=
\begin{bmatrix}
X_{11}&X_{12}\\
X_{12}&X_{22}
\end{bmatrix}
\in\mathbb R^{2\times2}.
\label{eq:methods_reactive_boundary}
\end{equation}
The real symmetric reactance matrix $\mathbf X$ determines the purely reactive, reciprocal interface impedance $\mathbf Z_s$ \cite{Li2019CylindricalBianisotropic}.
Its diagonal entries $X_{11}$ and $X_{22}$ accommodate the different normal wave impedances at the two ports, while the off-diagonal entries $X_{12}=X_{21}$ describe their reciprocal coupling.

\label{sec:methods_general_inversion}

The prescribed boundary fields determine the interface impedance through Eq.~\eqref{eq:methods_reactive_boundary}.
The reconstruction uses the denominator
\begin{equation}
\Delta(x)=\operatorname{Im}\!\left[q_1^*(x)q_2(x)\right].
\label{eq:methods_Delta}
\end{equation}
We multiply the first port equation by $q_2^*$ and the second by $q_1^*$, then take the real parts to eliminate the coupling term.
This gives $\operatorname{Re}(p_1^*q_2)=X_{11}\Delta$ and $\operatorname{Re}(q_1^*p_2)=-X_{22}\Delta$.
The pressure-velocity product at port 1 supplies the remaining identity, $\operatorname{Re}(p_1q_1^*)=-X_{12}\Delta$.
For $\Delta\ne0$, the reactance entries are
\begin{subequations}
\label{eq:methods_general_X}
\begin{align}
X_{11}(x)
&=\frac{\operatorname{Re}\!\left[p_1^*(x)q_2(x)\right]}{\Delta(x)},
\label{eq:methods_general_X11}\\
X_{12}(x)=X_{21}(x)
&=-\frac{\operatorname{Re}\!\left[p_1(x)q_1^*(x)\right]}{\Delta(x)}
=\frac{\operatorname{Re}\!\left[p_2^*(x)q_2(x)\right]}{\Delta(x)},
\label{eq:methods_general_X12}\\
X_{22}(x)
&=-\frac{\operatorname{Re}\!\left[q_1^*(x)p_2(x)\right]}{\Delta(x)}.
\label{eq:methods_general_X22}
\end{align}
\end{subequations}
The two expressions for $X_{12}$ agree under local normal power balance,
\begin{equation}
\operatorname{Re}(p_1q_1^*)+\operatorname{Re}(p_2q_2^*)=0.
\label{eq:methods_power_balance}
\end{equation}
Equations~\eqref{eq:methods_general_X} therefore determine the reactive components of the interface impedance from the prescribed fields.
Local normal power balance ensures that both port equations yield the same transfer reactance and hence a consistent reactive, reciprocal response.
A zero of $\Delta$ corresponds to a pole or a degenerate field configuration.

\subsection*{Reciprocal collimation and focusing}
\label{sec:methods_cp}

\begin{figure}[!htbp]
\centering
\begin{adjustbox}{max width=\linewidth,max height=.70\textheight}
\includegraphics{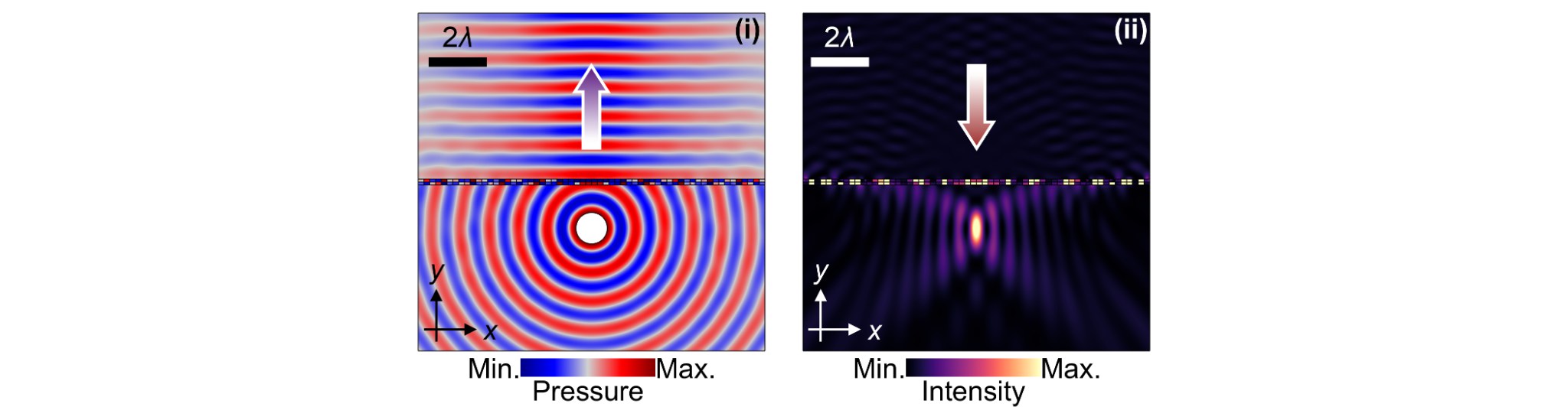}
\end{adjustbox}
\caption{\textbf{Reciprocal collimation and focusing in the interface impedance model.}
\textbf{(i)} Simulated pressure field for cylindrical-to-plane conversion under excitation from a pressure boundary.
\textbf{(ii)} Sound intensity under uniform plane-wave incidence from the opposite side, represented by normalized squared pressure $|p_{\mathrm s}|^2/|P_0|^2$.
Here, $p_{\mathrm s}$ is the complex scattered pressure and $P_0=1\,\mathrm{Pa}$ is the reference excitation amplitude.
The arrows indicate the propagation directions.
Water layers separate the three impedance membranes, and the internal walls are sound-hard.
Perfectly matched layers (PMLs) are omitted from the view.
Scale bars, $2\lambda$.}
\label{fig:s1}
\end{figure}

For the collimation and focusing pair, port 1 lies on the plane-wave side and port 2 on the focal side.
The focus is at $(x_{\mathrm f},y_{\mathrm f})$ relative to the design plane, with $y_{\mathrm f}<0$.
The distance, normal projections, and incident phase are
\begin{equation}
 r(x)=\sqrt{(x-x_{\mathrm f})^2+y_{\mathrm f}^2},\qquad
 \mu(x)=\frac{-y_{\mathrm f}}{r(x)},\qquad
 \nu_i=\cos\theta_i,\qquad
 \phi_i(x)=-kx\sin\theta_i.
\label{eq:t1_focus_geometry}
\end{equation}
The angle $\theta_i$ is measured from the surface normal.
The factors $\mu$ and $\nu_i$ are the normal projections for the focal geometry and incident plane wave, respectively, and $\phi_i$ is the incident phase at the design plane.
With $J_n$ and $Y_n$ denoting Bessel functions of the first and second kinds of order $n$, we define
\begin{equation}
 A(x)=J_0(kr)-J_2(kr),\qquad
 B(x)=Y_0(kr)-Y_2(kr),\qquad
 D_{\mathrm f}(x)=A(x)\cos\phi_i+B(x)\sin\phi_i.
\label{eq:t1_code_bessel}
\end{equation}
All Bessel functions are evaluated at $kr(x)$.
The focusing model uses the following reactance entries:
\begin{subequations}
\label{eq:t1_code_focus}
\begin{align}
X_{11}^{(\mathrm f)}(x)&=\frac{Z_0[A\sin\phi_i-B\cos\phi_i]}{\nu_iD_{\mathrm f}},\\
X_{12}^{(\mathrm f)}(x)=X_{21}^{(\mathrm f)}(x)
&=-\frac{Z_0}{D_{\mathrm f}}\sqrt{\frac{2[J_1(kr)B-Y_1(kr)A]}{\mu\nu_i}},\\
X_{22}^{(\mathrm f)}(x)&=-\frac{2Z_0[J_1(kr)\cos\phi_i+Y_1(kr)\sin\phi_i]}{\mu D_{\mathrm f}}.
\end{align}
\end{subequations}
The superscript $\mathrm f$ denotes focusing, and the entries define the reactive reciprocal impedance $\mathbf Z_s^{(\mathrm f)}=i\mathbf X^{(\mathrm f)}$ implemented by the three-membrane model.
Poles may occur where $D_{\mathrm f}(x)=0$.
Figure~\ref{fig:s1} shows the complementary transformations produced by this model.
A pressure boundary generates a cylindrical field that emerges as a plane wave; a plane-wave background field incident from the opposite side forms a localized focus.
Both excitations use a reference pressure amplitude of $P_0=1\,\mathrm{Pa}$.

\subsection*{Reciprocal refraction for directional routing}
\label{sec:methods_ar}

The two-port formulation also specifies the anomalous refraction required for directional routing.
The transmitted angle $\theta_t$ is measured from the surface normal and has the normal projection $\nu_t=\cos\theta_t$.
For an incident pressure amplitude $P_0$, the boundary fields are
\begin{subequations}
\label{eq:methods_ar_traces}
\begin{align}
p_1(x)&=P_0e^{-ikx\sin\theta_i},
&q_1(x)&=\frac{p_1(x)\nu_i}{Z_0},
\label{eq:methods_ar_port1}\\
p_2(x)&=t_{it}P_0e^{-ikx\sin\theta_t+i\Phi_0},
&q_2(x)&=-\frac{p_2(x)\nu_t}{Z_0}.
\label{eq:methods_ar_port2}
\end{align}
\end{subequations}
The cosine factors project the particle velocities onto the boundary normal.
Conservation of normal acoustic power requires
\begin{equation}
t_{it}=\sqrt{\frac{\nu_i}{\nu_t}}.
\label{eq:methods_ar_tit}
\end{equation}
The coefficient $t_{it}$ is the ratio of transmitted to incident pressure amplitude.
The relative phase $\Phi(x)$ depends on the constant offset $\Phi_0$ and tangential wavenumber difference $k_{\parallel}$, with spatial period $\Lambda$:
\begin{equation}
\Phi(x)=k_{\parallel}x+\Phi_0,
\qquad
k_{\parallel}=k(\sin\theta_i-\sin\theta_t),
\qquad
\Lambda=\frac{2\pi}{|k_{\parallel}|}.
\label{eq:methods_ar_phase}
\end{equation}
The resulting reactance matrix is
\begin{equation}
\mathbf X^{(\mathrm{ar})}(x)=Z_0
\begin{bmatrix}
\dfrac{\cot\Phi(x)}{\nu_i}&
\dfrac{\csc\Phi(x)}{\sqrt{\nu_i\nu_t}}\\[9pt]
\dfrac{\csc\Phi(x)}{\sqrt{\nu_i\nu_t}}&
\dfrac{\cot\Phi(x)}{\nu_t}
\end{bmatrix}.
\label{eq:methods_ar_X}
\end{equation}
Equation~\eqref{eq:methods_ar_X} follows from Eq.~\eqref{eq:methods_general_X}.
The superscript $\mathrm{ar}$ denotes anomalous refraction.
The ideal continuous profile has poles at $\sin\Phi(x)=0$.

\begin{figure}[!htbp]
\centering
\begin{adjustbox}{max width=\linewidth,max height=.70\textheight}
\includegraphics{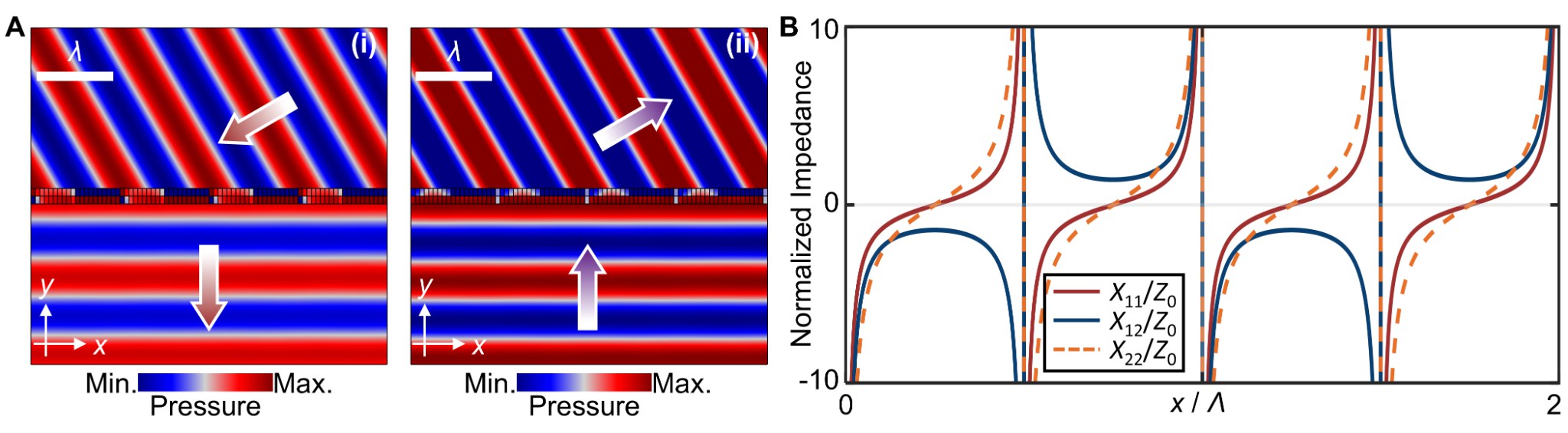}
\end{adjustbox}
\caption{\textbf{Reciprocal refraction for directional routing.}
\textbf{(A)} Simulated pressure fields for oblique-to-normal (i) and normal-to-oblique (ii) conversion.
The arrows indicate the propagation directions.
Scale bar, $\lambda$.
\textbf{(B)} Normalized reactive components of the interface impedance, $X_{11}/Z_0$, $X_{12}/Z_0$, and $X_{22}/Z_0$, over two spatial periods.
These entries describe the response of the complete three-membrane stack.}
\label{fig:s2}
\end{figure}

Figure~\ref{fig:s2} shows the reciprocal conversion between oblique and normal plane waves that provides directional routing.
The unequal diagonal reactances accommodate their different normal wave impedances, and the symmetric transfer terms preserve reciprocity.

\subsection*{Membrane representation and numerical implementation}

The required two-port response is represented by three interior impedance membranes separated by two water layers of thickness $l$ \cite{DiazRubio2017ScatteringFree}.
The acoustic state $[p,v]^T$ contains the pressure and the particle velocity along the direction from port 1 to port 2.
The inward velocities therefore satisfy $q_1=v_1$ and $q_2=-v_2$.
The membrane and water-layer transfer matrices are
\begin{equation}
\mathbf S(Z)=\begin{bmatrix}1&Z\\0&1\end{bmatrix},\qquad
\mathbf L(l)=\begin{bmatrix}\cos kl&iZ_0\sin kl\\i\sin kl/Z_0&\cos kl\end{bmatrix}.
\end{equation}
The membrane impedance is denoted by $Z$.
For the three membrane impedances $Z_1$, $Z_2$, and $Z_3$, the stack matrix is
\[
\mathbf T=\mathbf S(Z_1)\mathbf L(l)\mathbf S(Z_2)\mathbf L(l)\mathbf S(Z_3).
\]
The entry in row $m$ and column $n$ of $\mathbf T$ is denoted by $T_{mn}$.
The equivalent interface impedance is
\begin{equation}
\mathbf Z_s=\frac{1}{T_{21}}\begin{bmatrix}T_{11}&1\\1&T_{22}\end{bmatrix},
\qquad \det\mathbf T=1.
\end{equation}
The middle-membrane impedance is determined by
\begin{equation}
T_{21}=\frac{2i\sin kl\cos kl}{Z_0}-\frac{Z_2\sin^2kl}{Z_0^2}
=\frac{1}{iX_{12}}.
\end{equation}
The remaining impedances follow from the two diagonal entries:
\begin{subequations}
\label{eq:methods_membrane_X}
\begin{align}
Z_1&=i\bigl(X_{11}+X_{12}+Z_0\cot kl\bigr),\\
Z_2&=i\left(2Z_0\cot kl+\frac{Z_0^2}{X_{12}\sin^2kl}\right),\\
Z_3&=i\bigl(X_{22}+X_{12}+Z_0\cot kl\bigr).
\end{align}
\end{subequations}
The reversed membrane sequence exchanges the ports and gives
\begin{equation}
\mathbf X_{\mathrm{flip}}=\mathbf P\mathbf X\mathbf P,
\qquad\mathbf P=\begin{bmatrix}0&1\\1&0\end{bmatrix}.
\end{equation}
The matrix $\mathbf P$ exchanges the port indices: the outer membrane impedances $Z_1$ and $Z_3$ exchange positions, while $X_{12}$ and $Z_2$ remain unchanged.
The reversed stack thus supplies the complementary field transformation at the receiving endpoint.

The profiles were sampled at the UC centres for operation at $15\,\mathrm{kHz}$, with $\lambda=0.10\,\mathrm m$ and $Z_0=1.5\times10^6\,\mathrm{Pa\,s\,m^{-1}}$.
The focusing aperture was $1.20\,\mathrm m$ wide and contained 60 UCs of width $0.020\,\mathrm m$.
The focal coordinates were $(x_{\mathrm f},y_{\mathrm f})=(0.600,-0.150)\,\mathrm m$, and the membrane spacing was $l=0.010\,\mathrm m$.
For normal incidence, $\phi_i=0$ at the design plane.
The refraction aperture contained 14 periods with 20 UCs per period, and its membrane spacing was $0.010\,\mathrm m$.
The refraction phase offset was $\Phi_0=0$.

The refraction sampling positions were chosen to avoid the poles at $\sin\Phi=0$.
In the ideal model containing four WAM layers, the PML thickness was $2\lambda$ and the typical wavelength for coordinate stretching was $5\lambda$.
These membrane models provide the collimation, focusing and refraction responses used in the shaped links for direct reception and directional routing.

\clearpage
\pdfbookmark[1]{Note S2. Phase-coding design and topology optimization of WAMs}{bookmark:note:s2}
\section*{Supplementary Note 2. Phase-coding design and topology optimization of WAMs}
\phantomsection
\label{note:s2}

The structural designs implement the field transformations in Supplementary Note~1 through the reciprocal focusing and routing WAMs used in Figs.~3 and~5.
For reciprocal collimation and focusing, a phase-coding approach based on GSL provides the targets for a reusable 3-bit phase library.
For directional routing, the complete supercell is optimized to transfer power into the prescribed diffraction order.

\subsection*{Phase-coding targets for reciprocal collimation and focusing}

The impedance matching (IM) formulation specifies a local interface matrix that accounts for both the prescribed pressure and normal velocity fields.
The phase-coding design uses the GSL transmission phase profile \cite{Yu2011GeneralizedRefraction}, with a target transmission amplitude of unity.
The profile was discretized into eight states at $\pi/4$ intervals to form the 3-bit phase library.
Each state was assigned an independently optimized UC, and the resulting eight structures were reused across the aperture.

\begin{figure}[htbp]
\centering
\begin{adjustbox}{max width=\linewidth,max height=.70\textheight}
\includegraphics{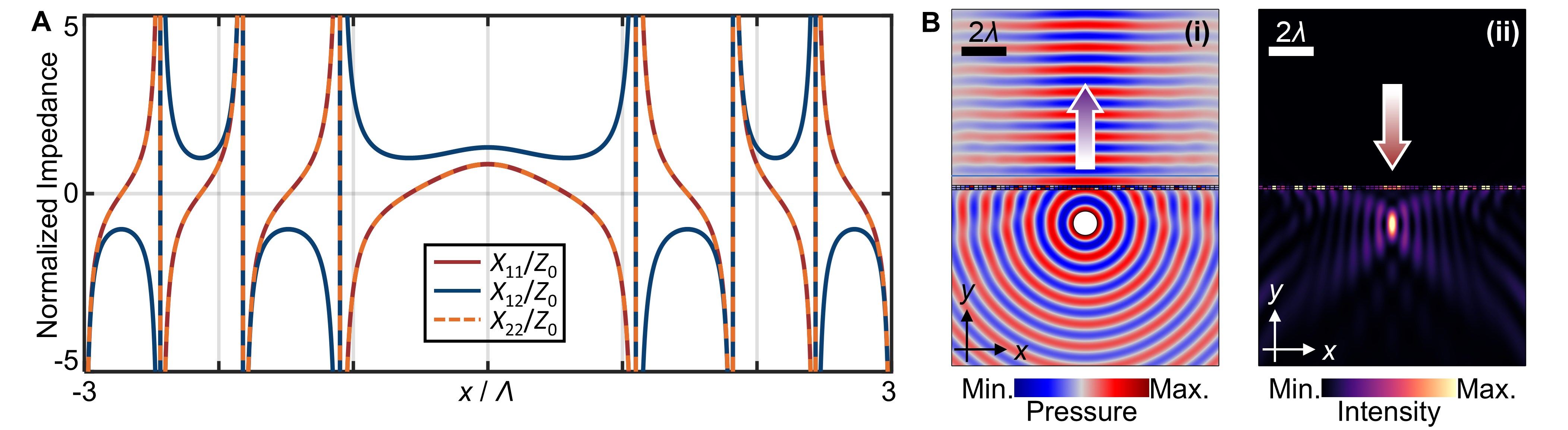}
\end{adjustbox}
\caption{\textbf{Phase-coding design for reciprocal collimation and focusing.}
\textbf{(A)} Normalized reactive components of the interface impedance, $X_{11}/Z_0$, $X_{12}/Z_0$, and $X_{22}/Z_0$, for the GSL transmission phase prescription.
The symmetric model gives $X_{11}=X_{22}$, and reciprocity requires $X_{12}=X_{21}$.
\textbf{(B)} Three-membrane simulations of cylindrical-to-plane conversion (i) and focusing under plane-wave incidence from the opposite side (ii).
The maps show pressure in (i) and sound intensity, represented by normalized squared pressure, in (ii).
The arrows indicate the incident propagation directions.
Scale bars, $2\lambda$.}
\label{fig:s3}
\end{figure}

Figure~\ref{fig:s3}A shows the reactive interface response associated with the GSL phase prescription.
The symmetric representation uses the same reference impedance on both sides, giving $X_{11}=X_{22}=Z_0\cot\phi_{\mathrm t}$ and $X_{12}=X_{21}=Z_0\csc\phi_{\mathrm t}$, where $\phi_{\mathrm t}$ is the target transmission phase \cite{DiazRubio2017ScatteringFree}.
In the IM formulation, unequal diagonal terms accommodate the different local normal impedances of the plane and cylindrical fields.
The three-membrane simulations in Fig.~\ref{fig:s3}B evaluate the field transformations obtained from the GSL prescription.
The cylindrical wave emerges as a plane wave in panel (i), and plane-wave incidence from the opposite side produces a localized focus in panel (ii).
These results recover the collimation and focusing patterns of the IM design in Fig.~\ref{fig:s1}; their axial profiles are compared below.

\begin{figure}[htbp]
\centering
\begin{adjustbox}{max width=\linewidth,max height=.70\textheight}
\includegraphics{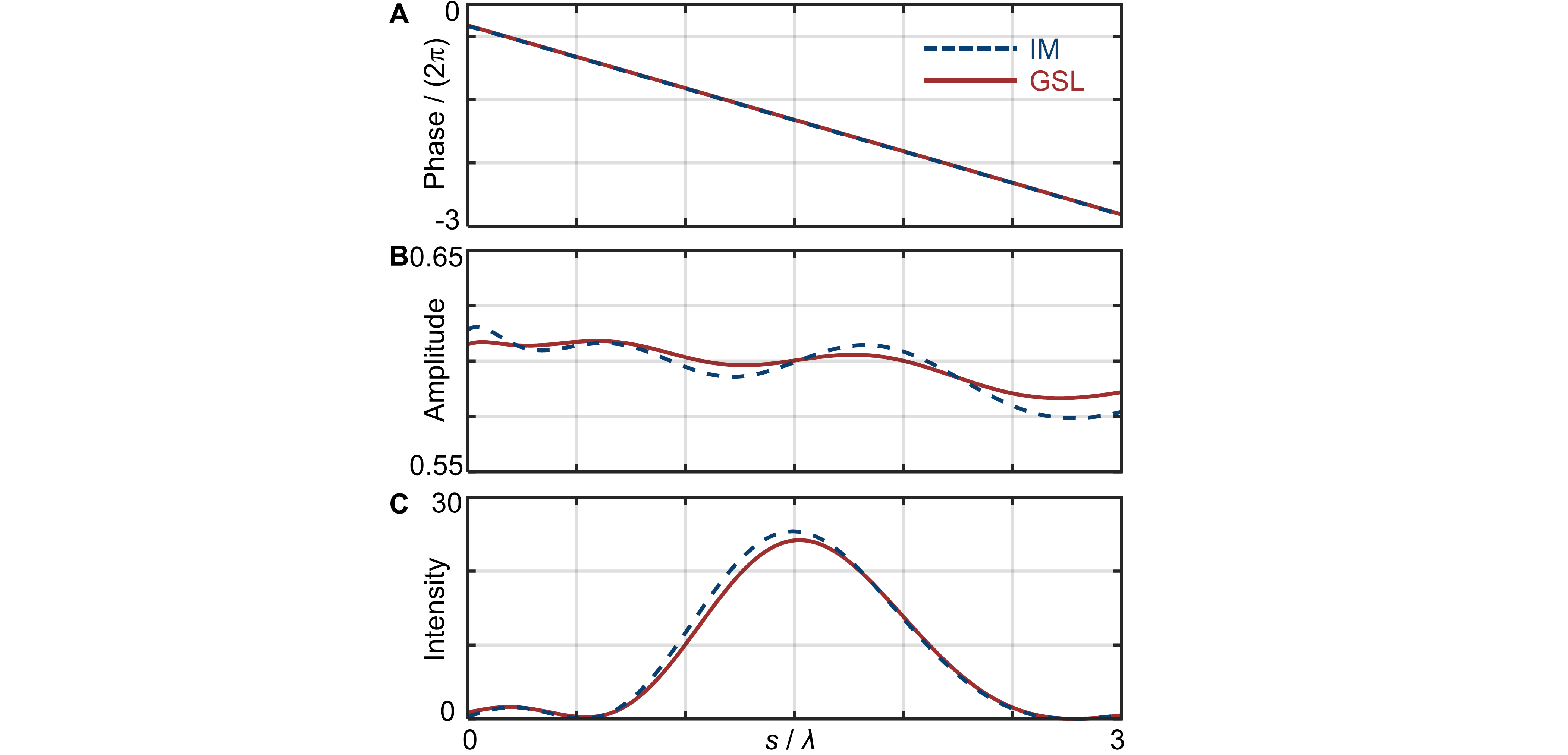}
\end{adjustbox}
\caption{\textbf{Axial field comparison of phase-coding and interface impedance designs.}
\textbf{(A and B)} Unwrapped phase divided by $2\pi$ and pressure amplitude for cylindrical-to-plane conversion.
\textbf{(C)} Sound intensity, represented by normalized squared pressure, for focusing under plane-wave incidence.
Red solid and blue dashed curves denote the membrane models of the GSL and IM designs, respectively.
The coordinate $s$ is the distance from the first sampling point along each $3\lambda$ line.
Both designs use the same amplitude scale, and their phase offsets are retained.}
\label{fig:s4}
\end{figure}

Figure~\ref{fig:s4} compares the two membrane models along central axial lines of length $3\lambda$.
The transmitted phase curves nearly overlap (Fig.~\ref{fig:s4}A), and the mean pressure amplitudes along the sampled line differ by $0.30\%$ (Fig.~\ref{fig:s4}B).
The focusing profiles also have similar shapes and maxima near the same position (Fig.~\ref{fig:s4}C).
The peak squared pressure of the GSL design is $4.69\%$ lower than the IM result, a difference of $0.21\,\mathrm{dB}$.
For this geometry, the comparison supports the GSL phase prescription as a basis for the structural design of WAMs that provide reciprocal collimation and focusing.

\FloatBarrier

\clearpage
\subsection*{Optimization and assembly of the 3-bit phase library}

Binary topology optimization with a genetic algorithm was used to obtain the target acoustic responses \cite{Dong2022AchromaticMetasurfaces}.
The reciprocal focusing and routing WAMs were designed at $15\,\mathrm{kHz}$ in two-dimensional finite element models that coupled pressure acoustics to linear elasticity.
A $16\times16$ binary matrix $\boldsymbol{\Omega}=\{\rho_{ij}\}$ encoded each UC.
The entry $\rho_{ij}$ specifies the material at pixel $(i,j)$: 0 denotes epoxy and 1 denotes air.
The models used the material properties in Table~\ref{tab:parameters} and neglected material damping and thermoviscous losses.

\begin{table}[!htbp]
\centering\small
\caption{\textbf{Material properties used in the structural simulations.}}
\label{tab:parameters}
\begin{tabular}{lcccc}\toprule
Material & Density & Sound speed & Young's modulus & Poisson ratio\\
 & ($\mathrm{kg\,m^{-3}}$) & ($\mathrm{m\,s^{-1}}$) & ($\mathrm{GPa}$) & \\\midrule
Water & 1000 & 1500 & - & -\\
Air & 1.225 & 340 & - & -\\
Epoxy & 1180 & - & 2.8 & 0.30\\\bottomrule
\end{tabular}
\end{table}

The eight UCs for reciprocal focusing were assigned target phases $\phi_n^{\mathrm{tar}}=n\pi/4$ for $n=0,\ldots,7$.
Their phases normalized by $2\pi$ are $n/8$.
Each UC contained a $25\times25\,\mathrm{mm}^2$ pixelated core and two $1.5\,\mathrm{mm}$ face layers, giving a total thickness of $28\,\mathrm{mm}$ along propagation.
The model used normal plane-wave incidence with pressure amplitude $P_0=1\,\mathrm{Pa}$, lateral Floquet periodic conditions and plane-wave radiation conditions at the outer water boundaries.
The observation line $\Gamma_{\mathrm t}$ spanned the UC width one wavelength beyond the transmitted face.
The transmitted pressure $p_{\mathrm t}$ on this line defined the amplitude $\tau_n$ and phase $\phi_n$ in the objective:
\begin{equation}
 \tau_n=\left\langle |p_{\mathrm t}/P_0|\right\rangle_{\Gamma_{\mathrm t}},
 \qquad
 \phi_n=2\pi\left\langle\operatorname{mod}\!\left(\frac{\arg p_{\mathrm t}}{2\pi},1\right)\right\rangle_{\Gamma_{\mathrm t}},
 \label{eq:uc_response_extraction}
\end{equation}
The operator $\langle f\rangle_\Gamma=L_\Gamma^{-1}\int_\Gamma f\,\mathrm d\ell$ denotes an average over a line $\Gamma$ of length $L_\Gamma$.
The operator $\arg$ gives the pressure phase, and $\operatorname{mod}$ wraps the normalized phase into the interval $[0,1)$.
For a target phase $\phi_n^{\mathrm{tar}}$, the optimization objective is
\begin{equation}
 \begin{aligned}
 \underset{\boldsymbol{\Omega}_n}{\operatorname{minimize}}\quad
 \mathcal O_n={}&\left|e^{i\phi_n}-e^{i\phi_n^{\mathrm{tar}}}\right|
 +\left|\tau_n-1\right|,\\
 &\rho_{ij}\in\{0,1\},\qquad T_{c,1}<0,\quad T_{c,2}<0.
 \end{aligned}
 \label{eq:uc_topology_objective}
\end{equation}
The objective $\mathcal O_n$ weights the phase error and the deviation of transmission amplitude from unity equally.
The constraints $T_{c,1}<0$ and $T_{c,2}<0$ limit mechanical coupling between adjacent UCs and were evaluated in a separate model containing two copies of each candidate.
The displacement obtained from direct excitation of the UC was applied to the first copy, and the normal displacement magnitudes were averaged over corresponding surfaces of both copies.
The averages $\overline d_{1,j}$ and $\overline d_{2,j}$ for excitation direction $j=1,2$ define the coupling measure $T_{c,j}=20\log_{10}(\overline d_{2,j}/\overline d_{1,j})$.

The genetic algorithm used a population of 20, two elite individuals, and binary tournament selection.
The crossover and mutation probabilities were 0.9 and 0.8, respectively.
The layouts were constrained by mirror symmetry, solid boundaries and local pixel filters.
Selected corners of the reciprocal focusing UCs were rounded with a radius equal to one third of a pixel.
The final structures met the response targets, with negligible further reductions in the objective.
The optimization meshes used a maximum element size of one third of the smaller pixel dimension within the structures and $\lambda/10$ in the surrounding water and PMLs.

\begin{figure}[!htbp]
\centering
\begin{adjustbox}{max width=.87\linewidth,max height=.70\textheight}
\includegraphics{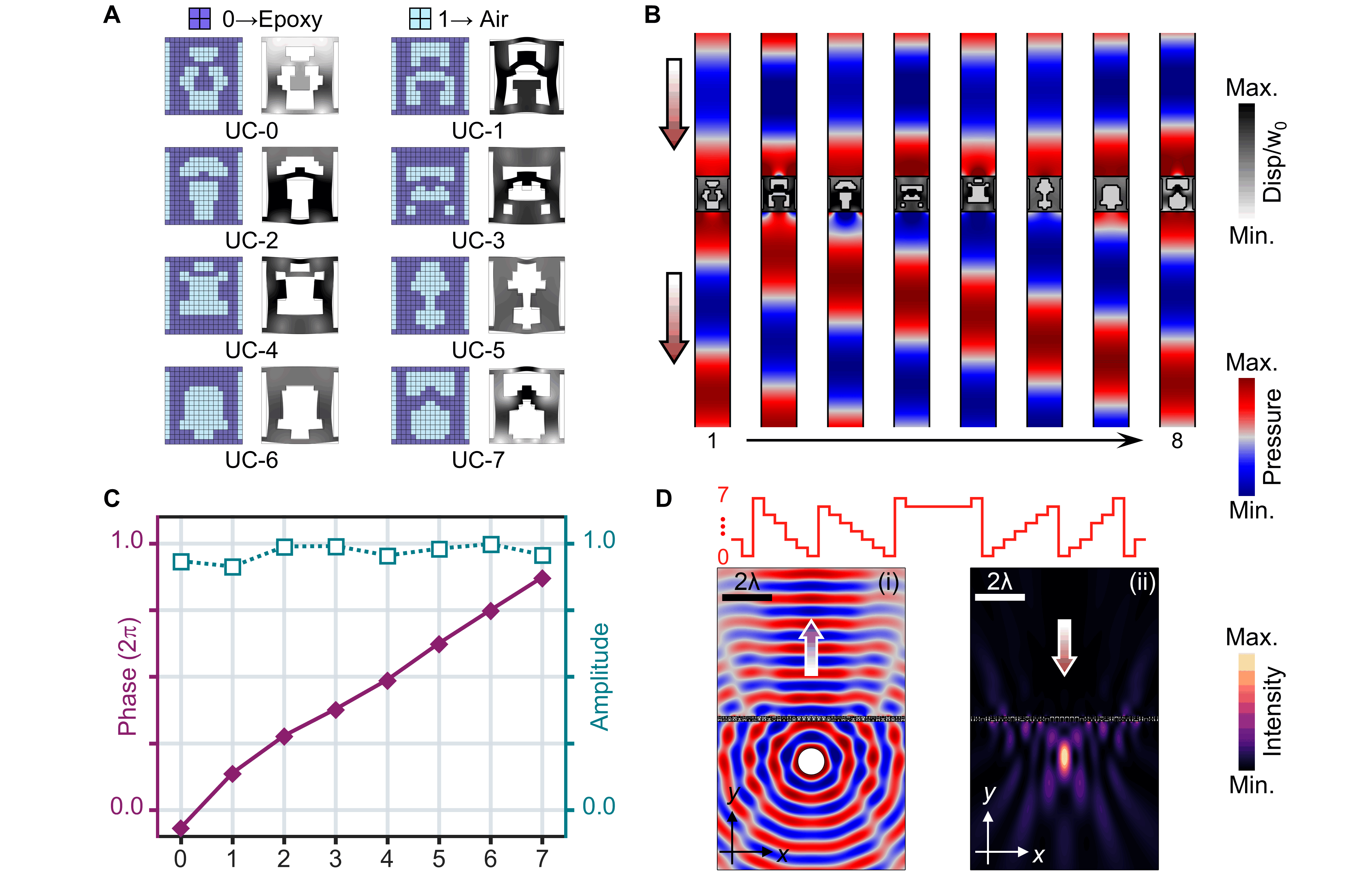}
\end{adjustbox}
\caption{\textbf{Optimized 3-bit phase library for reciprocal collimation and focusing.}
\textbf{(A)} Binary material layouts and normalized displacement fields for UC-0 to UC-7; 0 and 1 denote epoxy and air, respectively.
\textbf{(B)} Simulated pressure fields under normal incidence.
\textbf{(C)} Transmission phase and amplitude of the eight UCs.
The phase of UC-0 is plotted near zero using its $2\pi$ periodicity.
\textbf{(D)} Discrete phase sequence and simulations of the assembled WAM for collimation (i) and reciprocal focusing (ii).
The maps show pressure in (i) and sound intensity, represented by normalized squared pressure, in (ii).
Scale bars, $2\lambda$.}
\label{fig:s5}
\end{figure}

Figure~\ref{fig:s5}A, B shows the optimized UC geometries and their displacement and pressure fields.
The eight UCs cover the prescribed phase states with transmission amplitudes from 0.91 to 1.00 (Fig.~\ref{fig:s5}C).
The phase of UC-0 is plotted near zero using its $2\pi$ periodicity.
The discrete phase sequence in Fig.~\ref{fig:s5}D sets the UC arrangement across the reciprocal focusing WAM.
Full-wave simulations of the assembled structure show source collimation and focusing under reciprocal incidence, confirming that the phase library provides the complementary transformations needed by the twin WAMs.
\enlargethispage{.5\baselineskip}

\FloatBarrier
\subsection*{Routing supercell and diffraction efficiency}

The routing WAM was optimized at the supercell level to direct transmitted power into the prescribed diffraction order.
The operating frequency $f=15\,\mathrm{kHz}$ gives $\lambda=c_{\mathrm w}/f=100\,\mathrm{mm}$ and $\Lambda=\lambda/\sin60^\circ=115.47\,\mathrm{mm}$.
The routing supercell contained six independently encoded UCs over a span $D_1=\Lambda$.
The structure was $20\,\mathrm{mm}$ thick along propagation, and the transverse UC width was $\Lambda/6=19.25\,\mathrm{mm}$.
The supercell model used lateral periodic boundaries, with water regions extending $3\lambda$ from each face and terminating in PMLs of thickness $\lambda$.

\begin{figure}[!htbp]
\centering
\begin{adjustbox}{max width=.90\linewidth}
\includegraphics{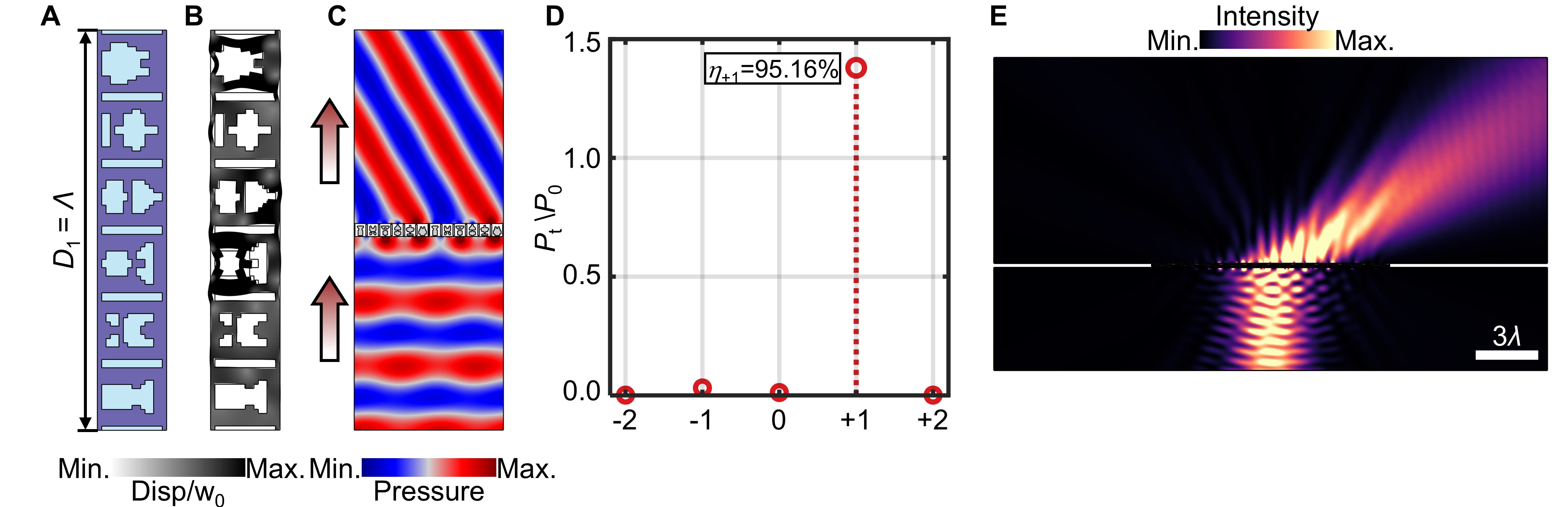}
\end{adjustbox}
\caption{\textbf{Optimized WAM for directional routing.}
\textbf{(A)} Material layout of the supercell over $D_1=\Lambda$.
\textbf{(B)} Normalized displacement field.
\textbf{(C)} Pressure field under normal incidence.
\textbf{(D)} Transmitted pressure amplitude spectrum against $\xi=k_x/(k\sin60^\circ)$.
The efficiency of the target diffraction order is $\eta_{+1}=95.16\%$.
\textbf{(E)} Sound intensity of the assembled WAM, represented by normalized squared pressure.
Scale bar, $3\lambda$.}
\label{fig:s6}
\end{figure}

The diffraction objectives use a modal decomposition along the transverse coordinate $x$ over a supercell of span $D$.
The complex transmitted pressure was sampled at 8192 equally spaced points on a line $1.5\lambda$ beyond the transmitted face.
Each diffraction order $q$ has tangential wavenumber $k_{x,q}$ and propagation angle $\theta_q$.
For the expansion $p_{\mathrm t}(x)=\sum_q P_qe^{-ik_{x,q}x}$, the modal pressure amplitude $P_q$ and normal power efficiency $\eta_q$ are
\begin{equation}
 \begin{aligned}
 P_q&=\frac{1}{D}\int_0^D p_{\mathrm t}(x)e^{ik_{x,q}x}\,\mathrm dx,
 &k_{x,q}&=\frac{2\pi q}{D},\\
 \eta_q&=\left|\frac{P_q}{P_0}\right|^2\frac{\cos\theta_q}{\cos\theta_i},
 &\sin\theta_q&=\frac{k_{x,q}}{k},\qquad \theta_i=0.
 \end{aligned}
 \label{eq:diffraction_power}
\end{equation}
Only the orders with $|k_{x,q}|<k$ carry outward normal power.
The efficiency follows from the normal flux $\tfrac12\operatorname{Re}(p\mathbf v^*)\cdot\mathbf n$ integrated over the transverse span.
Here, $\mathbf n$ is the outward unit normal to the observation line.
The incident power per unit out-of-plane depth is $D|P_0|^2\cos\theta_i/(2\rho_{\mathrm w}c_{\mathrm w})$.
The discrete Fourier coefficients were normalized by the number of samples.
The positive diffraction orders follow the directions shown in Fig.~\ref{fig:s6}.

The set $\mathcal P_D$ contains the propagating orders for span $D$, giving the routing objective
\begin{equation}
 \mathcal O_{\mathrm r}
 =100|1-\eta_{+1}|+50\sum_{q\in\mathcal P_{D_1}\setminus\{+1\}}\eta_q.
 \label{eq:refraction_objective}
\end{equation}
The first term targets unit efficiency in the desired order, and the second penalizes power in the other transmitted propagating orders.
Figure~\ref{fig:s6}A-C shows the optimized geometry and its displacement and pressure fields.
The spectrum in Fig.~\ref{fig:s6}D uses the normalized transverse wavenumber $\xi=k_x/(k\sin60^\circ)$, with $\xi=q$ for this routing design.
The vertical axis gives the pressure amplitude ratio $|P_q|/|P_0|$.
The ideal pressure amplitude ratio for a refracted beam at $60^\circ$ is $\sqrt2\approx1.41$; the optimized structure achieves a diffraction efficiency of $95.16\%$.
Figure~\ref{fig:s6}E shows that the assembled WAM directs the transmitted field along the prescribed oblique path.
This response provides the steering operation in the routed link.
Supplementary Note~3 evaluates reception after the WAMs are assembled into the complete link.

\enlargethispage{\baselineskip}

\clearpage
\pdfbookmark[1]{Note S3. Field validation and reception metrics}{bookmark:note:s3}
\section*{Supplementary Note 3. Field validation and reception metrics}
\phantomsection
\label{note:s3}

\subsection*{Reception metrics}

The field maps use squared pressure as a proxy for sound intensity to describe acoustic concentration.
The simulated maps show the normalized squared pressure $|p_{\mathrm s}|^2/|P_0|^2$, and the measured maps use the common normalization specified in each figure caption.
The diffraction efficiencies in Supplementary Note~2 are calculated from normal acoustic power.

The pressure gain defined in Materials and Methods compares the receiving peaks in Fig.~2 and the amplitudes at a common receiving position in Fig.~3.
The amplitude ratios in Fig.~3G quantify reception at the focal sampling point, $A_{\mathrm f}$; the global maximum over the measured region, $A_{\mathrm p}$; and the mean within the fixed $5\times5$ focal window, $\bar{A}_{5\times5}$.
The focal sampling point was located at the pressure amplitude maximum of the shaped link, and the same coordinates were used in both maps.
The fixed $5\times5$ window was centred on this point.
The amplitude contrast is the pressure amplitude at this point divided by the median pressure amplitude over all scan points outside the window.
The factor $C_{\mathrm f}$ is the ratio of this contrast in the shaped link to that in the reference link.
Each of the other amplitude ratios likewise divides the shaped link response by the corresponding reference link response.
Squared pressure ratios are converted to decibels using $10\log_{10}$.

The spatial selectivity metric is the mean squared pressure over each aperture, $M_j=L^{-1}\int_{\Gamma_j}|p_{\mathrm s}|^2\,\mathrm d\ell$.
The observation line $\Gamma_j$ has length $L$, and $\ell$ measures distance along it.
Crosstalk is defined as $\mathrm{XT}=10\log_{10}(M_{\mathrm{NT}}/(M_{\mathrm{Tar}}))$, where NT and Tar denote the non-target and target apertures, respectively.
The crosstalk ratio uses the target response of the corresponding link condition.
For the plotted aperture responses, both conditions share the shaped link target response as the normalization reference.

\subsection*{Reciprocal focusing with the optimized twin WAMs}

\begin{figure}[!htbp]
\centering
\begin{adjustbox}{max width=\linewidth,max height=.70\textheight}
\includegraphics{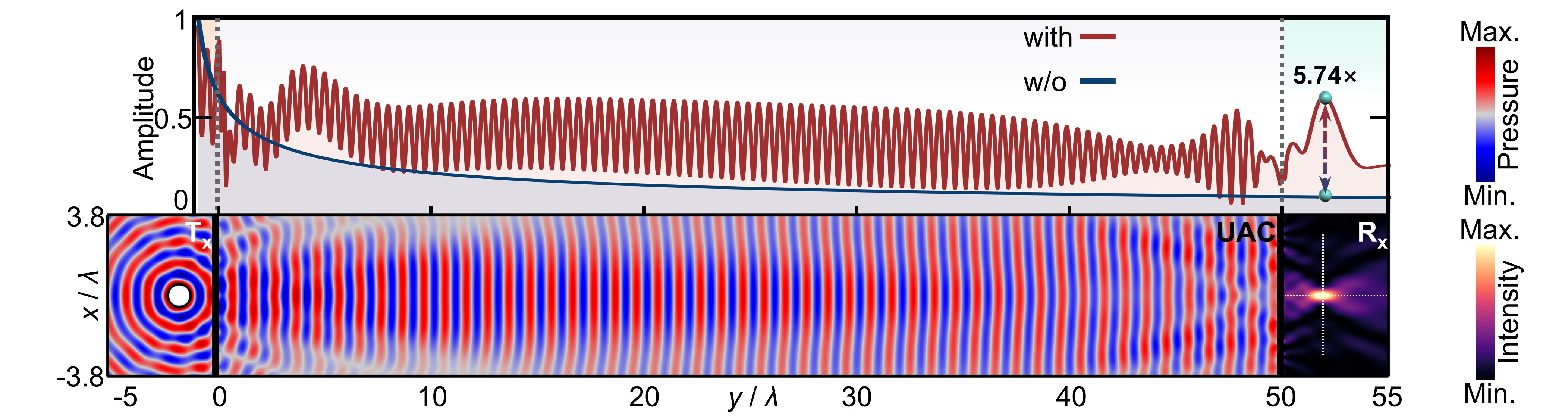}
\end{adjustbox}
\caption{\textbf{Reciprocal focusing with the optimized twin WAMs.}
Upper panel, axial pressure amplitude profiles of the shaped and reference links.
Lower panel, pressure fields in the source and UAC regions and sound intensity in the receiving region, represented by normalized squared pressure.
The receiving amplitude is approximately 5.7 times that of the reference link.
Pressure and sound intensity use separate colour scales.}
\label{fig:s7}
\end{figure}

Figure~\ref{fig:s7} shows full-wave simulations of the reciprocal focusing link assembled from the optimized twin WAMs.
The transmitting WAM collimates the source field, and its receiving counterpart forms a localized focus.
The axial pressure profiles give a receiving amplitude approximately 5.7 times that of the reference link.
These simulations verify source collimation and receiver focusing in the structural model and quantify the resulting enhancement in reception.

\clearpage
\subsection*{Experimental collimation and focusing with individual WAMs}

\begin{figure}[!htbp]
\centering
\begin{adjustbox}{max width=\linewidth,max height=.68\textheight}
\includegraphics[trim=155bp 0bp 167bp 16bp,clip,height=.52\textheight,keepaspectratio]{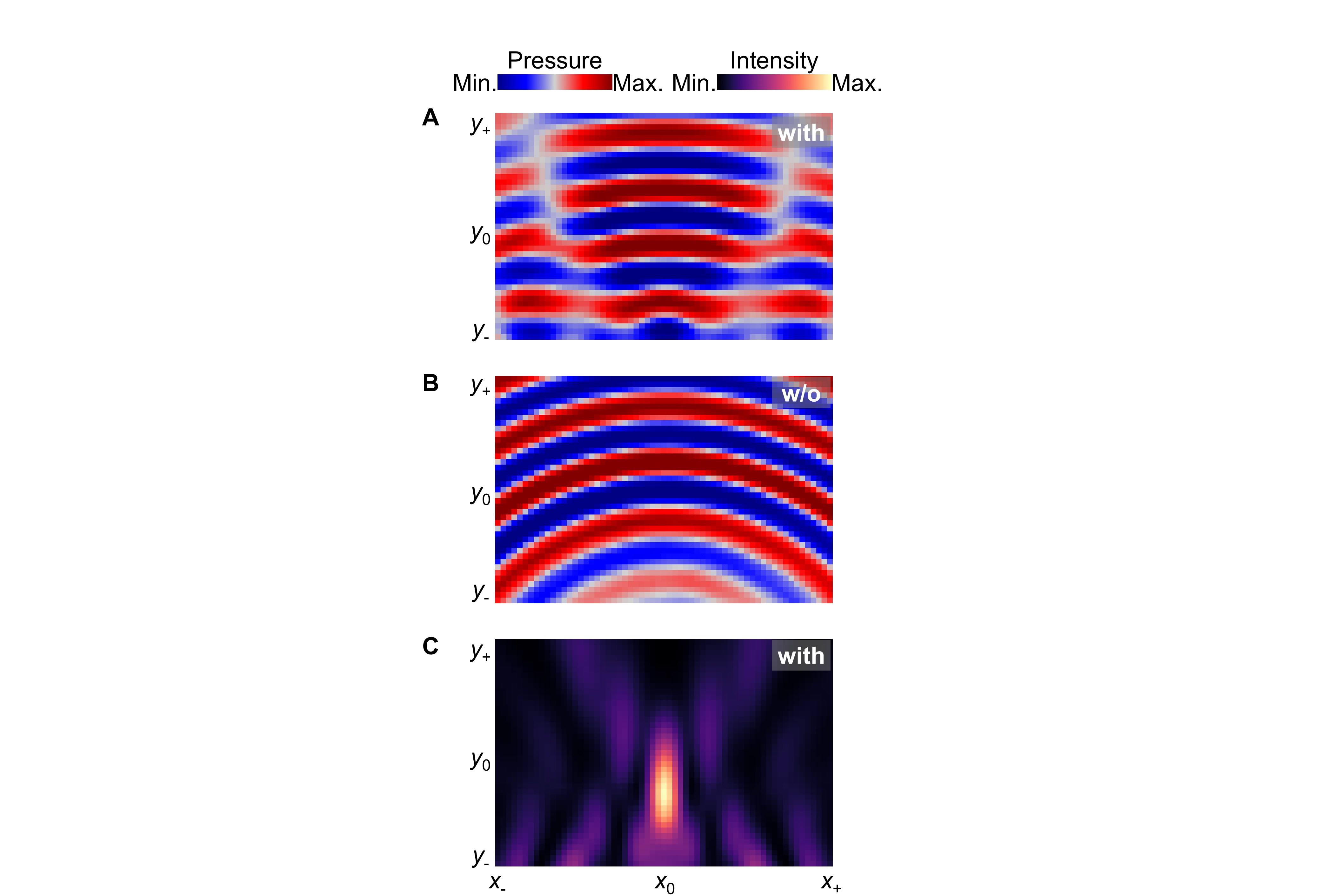}
\end{adjustbox}
\caption{\textbf{Experimental collimation and focusing with individual WAMs.}
\textbf{(A)} Measured transmitted pressure field for cylindrical-to-plane conversion through \WAMone{}.
\textbf{(B)} Cylindrical pressure field without a WAM at the same observation position.
\textbf{(C)} Measured sound intensity for plane-wave focusing through the reversed \WAMone{}, represented by squared pressure.
The source centre was $15\,\mathrm{cm}$ from the WAM position in \textbf{A, B} and $20\lambda$ away in \textbf{C}.
The three panels use the same scan region.
The transmitted face is at $y=0$, with $x_0=0$, $y_0=3\lambda$, $x_{\pm}=x_0\pm3\lambda$, and $y_{\pm}=y_0\pm2\lambda$.}
\label{fig:s8}
\end{figure}

Measurements of individual WAMs resolve the collimation and focusing operations used in the reciprocal focusing link in Fig.~3.
Figure~\ref{fig:s8}A shows cylindrical-to-plane wave conversion by a transmitting \WAMone{}.
The transmitted wavefronts are planar across the central region, whereas the reference field without a WAM retains the curvature of the cylindrical source wave (Fig.~\ref{fig:s8}B).
The reversed \WAMone{} produces a localized focus under plane-wave incidence (Fig.~\ref{fig:s8}C), confirming the complementary focusing function.

For Fig.~\ref{fig:s8}A, B, the transducer centre was $15\,\mathrm{cm}$ upstream of the WAM position.
For the plane-wave focusing test in Fig.~\ref{fig:s8}C, the source centre was moved to $20\lambda$ from the reversed WAM.
The source, WAM and scan region shared the symmetry axis $x_0=0$.
All three tests used the same $6\lambda\times4\lambda$ scan region, whose nearest boundary was $10\,\mathrm{cm}$ from the transmitted face at $y=0$.

\clearpage
\subsection*{Effect of layer spacing}

\begin{figure}[!htbp]
\centering
\begin{adjustbox}{max width=\linewidth,max height=.70\textheight}
\includegraphics{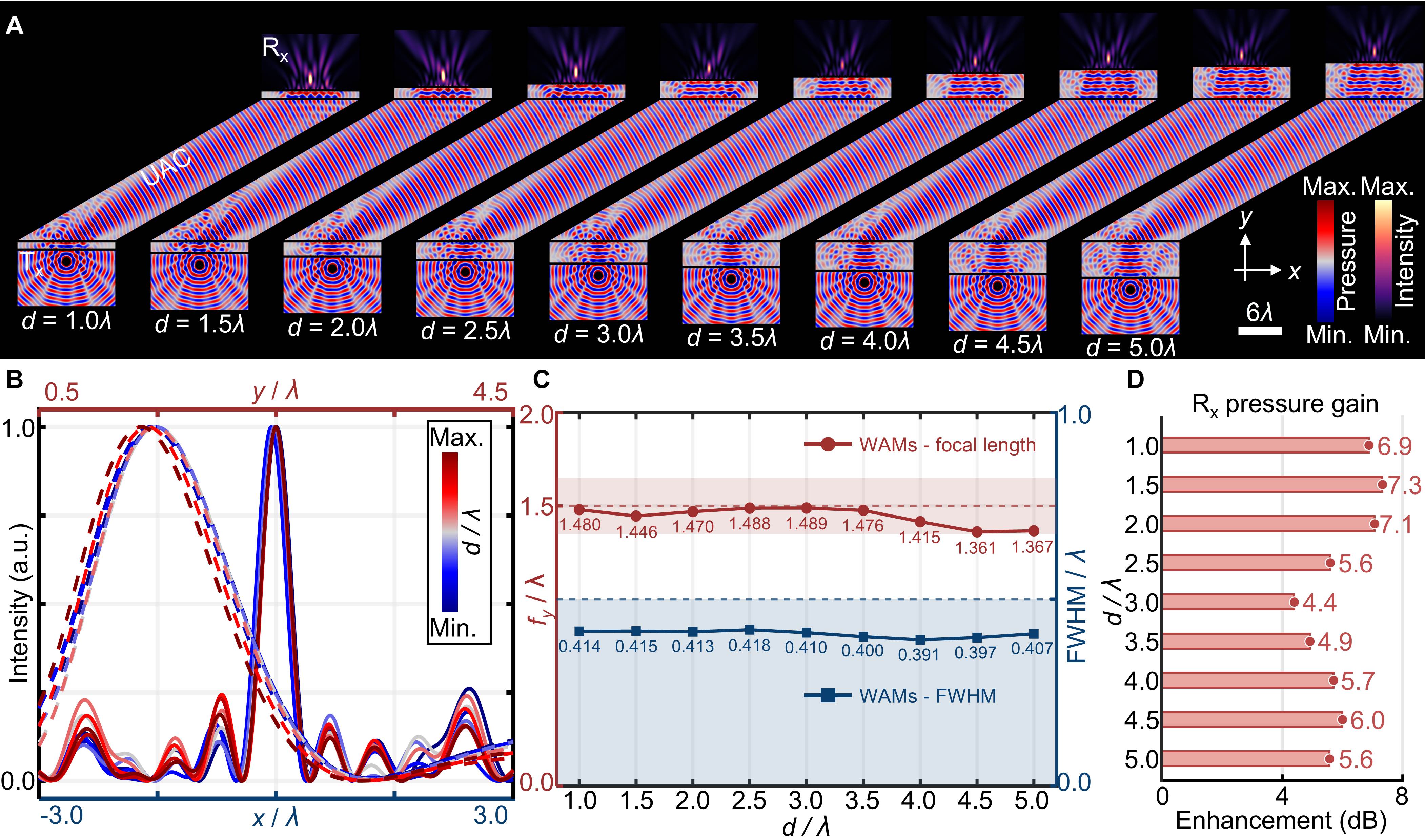}
\end{adjustbox}
\caption{\textbf{Effect of layer spacing on directional routing and reception.}
\textbf{(A)} Simulated fields for equal changes in the gaps between WAMs at \Tx{} and \Rx{}.
The \WAMtwo{} modules bordering the UAC and the channel length remain fixed.
Pressure is shown in the source and UAC regions; sound intensity in the receiving region is represented by normalized squared pressure.
\textbf{(B)} Transverse (solid) and axial (dashed) profiles of squared pressure, each normalized to its own peak.
Colours denote $d/\lambda$.
\textbf{(C)} Focal distance from the outer receiving exit face and transverse FWHM.
Dashed lines mark $1.5\lambda$ and $0.5\lambda$, respectively.
Shading indicates the focal-distance band $1.5\lambda\pm0.15\lambda$ and widths below $0.5\lambda$.
\textbf{(D)} Receiving gain relative to the reference link, evaluated from pressure amplitudes integrated over observation lines of equal length $0.5\lambda$.}
\label{fig:s9}
\end{figure}

Figure~\ref{fig:s9}A evaluates how the gaps between cascaded WAMs affect directional routing and reception.
The spacing $d$ at \Tx{} and \Rx{} was varied equally from $1.0\lambda$ to $5.0\lambda$ in steps of $0.5\lambda$.
The two \WAMtwo{} modules bordering the UAC remained fixed to preserve the channel length.
The outer \WAMone{} modules were displaced to set each gap, and the source moved with the transmitting \WAMone{} to maintain a constant separation.

A localized focus persists at all nine spacings (Fig.~\ref{fig:s9}B).
The focal distance was measured from the exit face of the outer receiving WAM to the focus in water, and the full width at half maximum (FWHM) was extracted from the transverse squared pressure profile through that focus.
The focal distances range from $1.36$ to $1.49\lambda$, with FWHM values from $0.39$ to $0.42\lambda$ (Fig.~\ref{fig:s9}C).
For this sweep, the receiving gain compares the integrated pressure amplitudes $\int_{\Gamma}|p|\,\mathrm d\ell$ over observation lines of equal length $0.5\lambda$.
The gains range from 4.40 to $7.33\,\mathrm{dB}$ relative to the reference link (Fig.~\ref{fig:s9}D).
The routed link therefore maintains enhanced reception and a focal width below $0.5\lambda$ across the tested spacing range.

\clearpage
\subsection*{Spatial selectivity of the routed link}

\begin{figure}[!htbp]
\centering
\begin{adjustbox}{max width=\linewidth,max height=.58\textheight}
\includegraphics{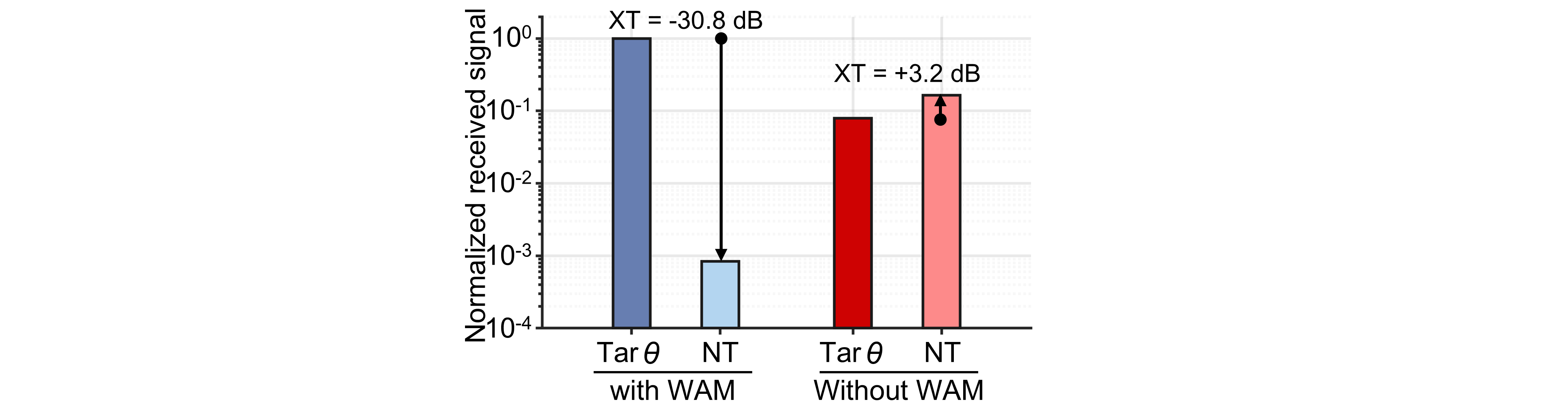}
\end{adjustbox}
\caption{\textbf{Spatial selectivity of the ideal routed link.}
Mean squared pressure along the target (Tar$\theta$) and non-target (NT) observation lines for the configurations in Fig.~5A, B.
All bars are normalized to the shaped link target response.
Crosstalk is calculated from the ratio of non-target to target response within each link condition, giving $-30.8\,\mathrm{dB}$ for the shaped link and $+3.2\,\mathrm{dB}$ for the reference link.}
\label{fig:s10}
\end{figure}

Figure~\ref{fig:s10} quantifies spatial selectivity for the ideal routed link in Fig.~5A, B.
The target observation line was centred laterally on the receiving WAM and placed $\lambda/5$ before the receiving \WAMtwo{} on the channel side.
The non-target line was aligned with the centre of the transmitting WAM at the same height as the target line.
Both lines had length $L=0.4\,\mathrm m$, equal to half the receiving \WAMtwo{} length.
The non-target response in the shaped link was $8.41\times10^{-4}$ of the target response, corresponding to crosstalk of $-30.8\,\mathrm{dB}$.
The reference link gave $+3.2\,\mathrm{dB}$ on the same observation lines.
These aperture responses show that the cascaded WAMs favour reception along the prescribed oblique path and suppress the response along the direct path.

\clearpage
\pdfbookmark[1]{Note S4. Decoding thresholds and acoustic margin of the reciprocal focusing link}{bookmark:note:s4}
\section*{Supplementary Note 4. Decoding thresholds and acoustic margin of the reciprocal focusing link}
\phantomsection
\label{note:s4}

\begin{figure}[!htbp]
\centering
\begin{adjustbox}{max width=\linewidth,max height=.70\textheight}
\includegraphics{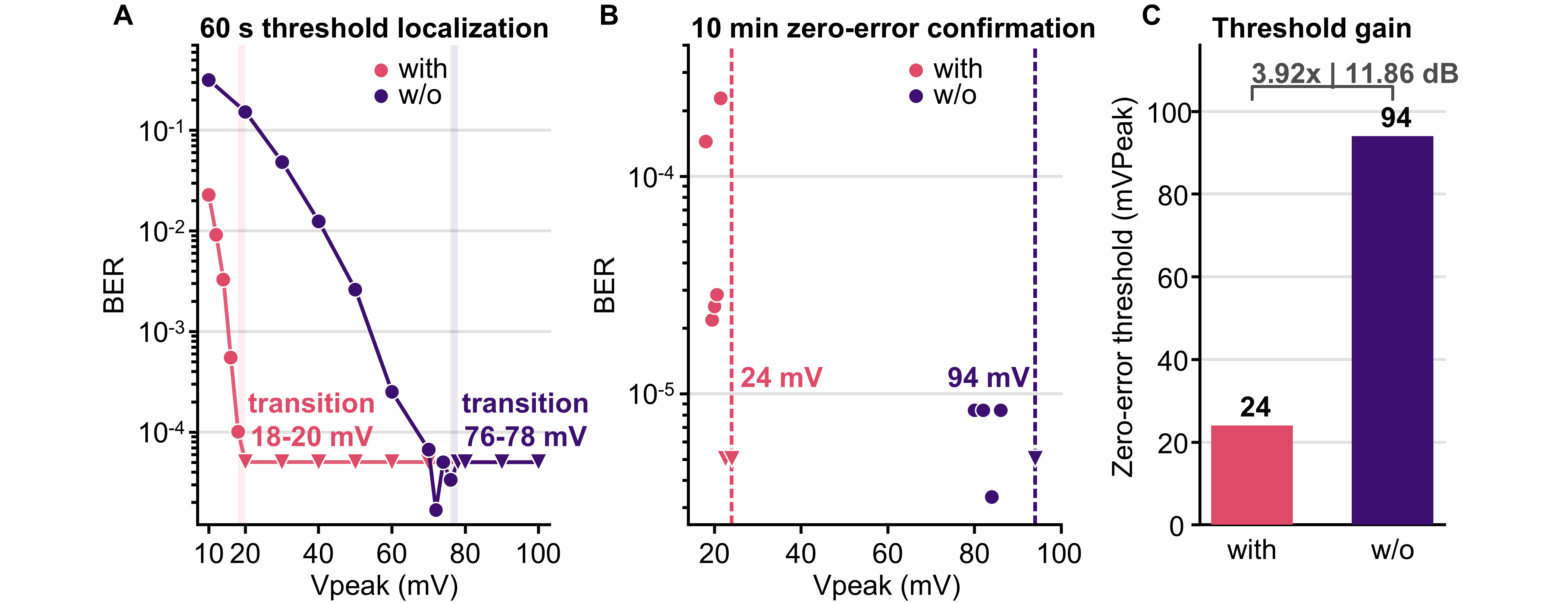}
\end{adjustbox}
\caption{\textbf{Decoding thresholds of the reciprocal focusing link.}
\textbf{(A)} Initial screening measurements near the decoding transition.
\textbf{(B)} Nominal $10\,\mathrm{min}$ confirmation records containing 594,880 payload bits each.
\textbf{(C)} Selected peak generator settings of 24 and $94\,\mathrm{mV}$ for the shaped and reference links, respectively.
Downward triangles indicate one-sided 95\% BER upper bounds for records with zero observed errors.}
\label{fig:s11}
\end{figure}

A source drive sweep quantified how the reception enhancement in Fig.~3 reduced the excitation required for decoding.
The signal-generator voltage was varied using the ASK format described in Supplementary Note~6.
Initial $60\,\mathrm{s}$ records identified the decoding transition, followed by nominal $10\,\mathrm{min}$ records at the selected settings (Fig.~\ref{fig:s11}A, B).
The screening and confirmation records contained 59,488 and 594,880 payload bits, respectively; these counts excluded framing bits and acquisition intervals outside the payload.
For a confirmation record with zero observed errors, the one-sided 95\% BER upper bound is $p_{95}=5.04\times10^{-6}$, calculated as described in Supplementary Note~6.

The selected generator settings were $24\,\mathrm{mV}_{\mathrm{Peak}}$ for the shaped link and $94\,\mathrm{mV}_{\mathrm{Peak}}$ for the reference link.
Each yielded one confirmation record with zero observed errors (Fig.~\ref{fig:s11}).
Two records from the shaped link at $22\,\mathrm{mV}$ contained 136 and zero errors, respectively, motivating the selection of $24\,\mathrm{mV}$.
The reference link requires a drive voltage 3.92 times that of the shaped link, corresponding to $11.86\,\mathrm{dB}$ at the generator output.

The acoustic margin was determined separately from measurements of the source response at the two selected drive settings.
Continuous $15\,\mathrm{kHz}$ signals measured over the same $5\,\mathrm{m}$ path without WAMs gave root-mean-square (RMS) amplitudes of 0.00149132 and 0.00568853, respectively, with unchanged amplifier and receiver gains.
The ratio of the measured amplitudes at the drive settings selected for the reference and shaped links gives an acoustic-margin improvement of $11.63\,\mathrm{dB}$.
Thus, reciprocal focusing reduced the source excitation required to meet the tested decoding criterion.

\clearpage

\pdfbookmark[1]{Note S5. Wireless acoustic control of an underwater vehicle}{bookmark:note:s5}
\section*{Supplementary Note 5. Wireless acoustic control of an underwater vehicle}
\phantomsection
\label{note:s5}

\begin{figure}[!htbp]
\centering
\begin{adjustbox}{max width=\linewidth,max height=.75\textheight}
\includegraphics{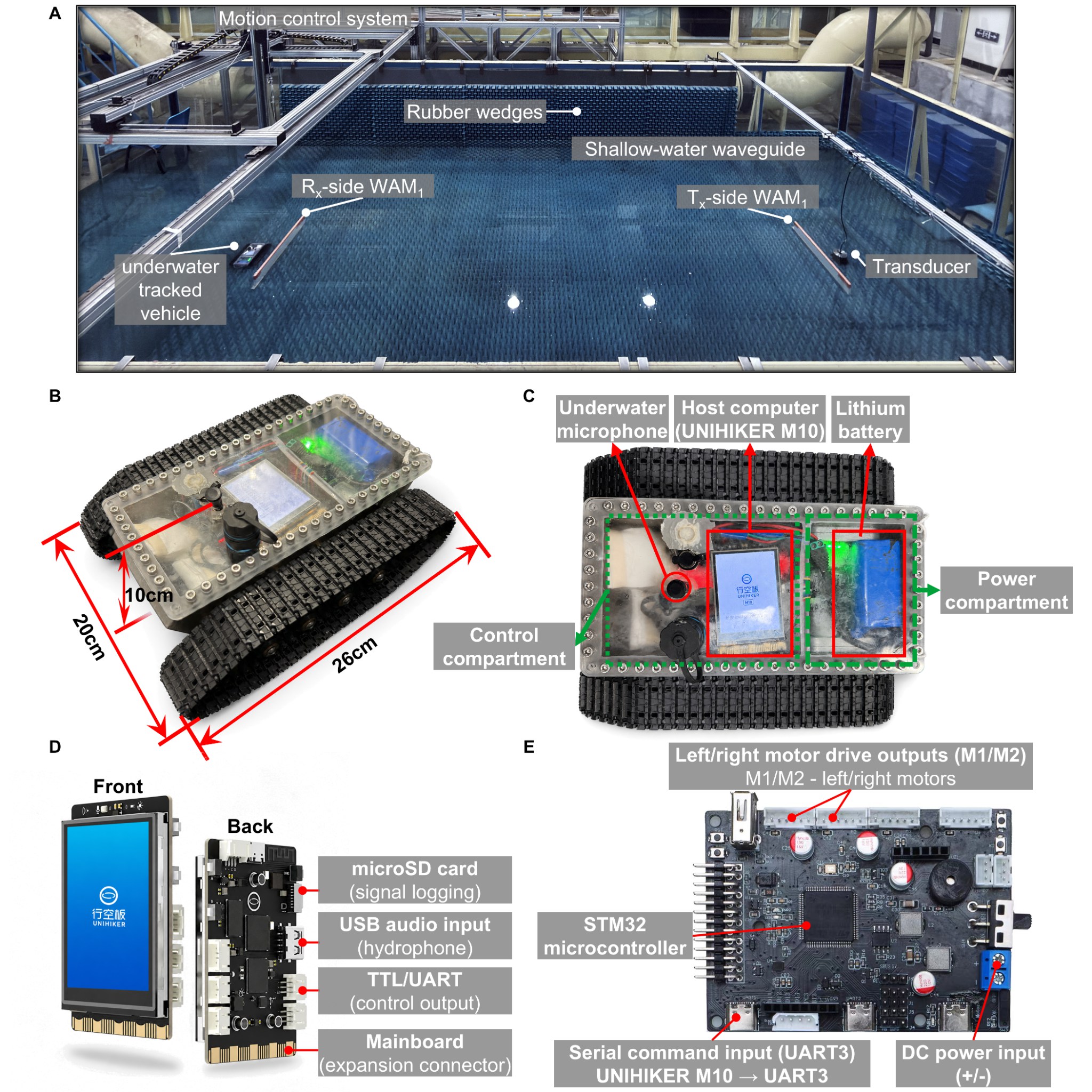}
\end{adjustbox}
\caption{\textbf{Experimental arrangement and hardware for wireless acoustic control.}
\textbf{(A)} Shallow-water waveguide containing the transmitting transducer, twin \WAMone{} modules and the receiving vehicle.
\textbf{(B)} Underwater tracked vehicle measuring $26\times20\times10\,\mathrm{cm}$.
\textbf{(C)} Hydrophone, UNIHIKER M10 computer and lithium battery housed in the onboard control and power compartments.
\textbf{(D)} Front and back views of the M10, including its USB audio input, microSD slot and serial control interface.
\textbf{(E)} STM32 motor controller with UART3 input, M1/M2 motor outputs and DC power input.}
\label{fig:s12}
\end{figure}

The experiment in Fig.~4A, B used onboard tone detection to translate enhanced acoustic reception into wireless acoustic control of an underwater vehicle.
Figure~\ref{fig:s12}A, B shows the tracked vehicle positioned behind the receiving \WAMone{} in the shallow-water waveguide.
The vehicle measured $26\times20\times10\,\mathrm{cm}$ and carried a hydrophone, a UNIHIKER M10 computer running Linux, an STM32 motor controller and a lithium battery.
Figure~\ref{fig:s12}C-E shows the onboard components and their connections.
A USB audio interface delivered the hydrophone signal to the M10, which sent serial commands to the STM32 through UART3.
The controller's M1 and M2 outputs drove the two track motors.

A continuous $15\,\mathrm{kHz}$ tone triggered forward motion.
The onboard Python program processed successive, non-overlapping blocks of 2400 samples acquired at $48\,\mathrm{kHz}$.
Each block spanned $0.05\,\mathrm{s}$ and was multiplied by a Hann window before computing the real-input FFT.
The decision amplitude $A_{15}$ was the maximum unnormalized FFT magnitude within $15\,\mathrm{kHz}\pm120\,\mathrm{Hz}$.
The threshold was fixed at $\tau=8$ on this FFT scale.
When $A_{15}\geq\tau$, a stationary vehicle moved forward for $5\,\mathrm{s}$ and then stopped.
Detections during motion left the motion interval unchanged.

\begin{figure}[!htbp]
\centering
\begin{adjustbox}{max width=\linewidth,max height=.60\textheight}
\begin{overpic}[width=\linewidth]{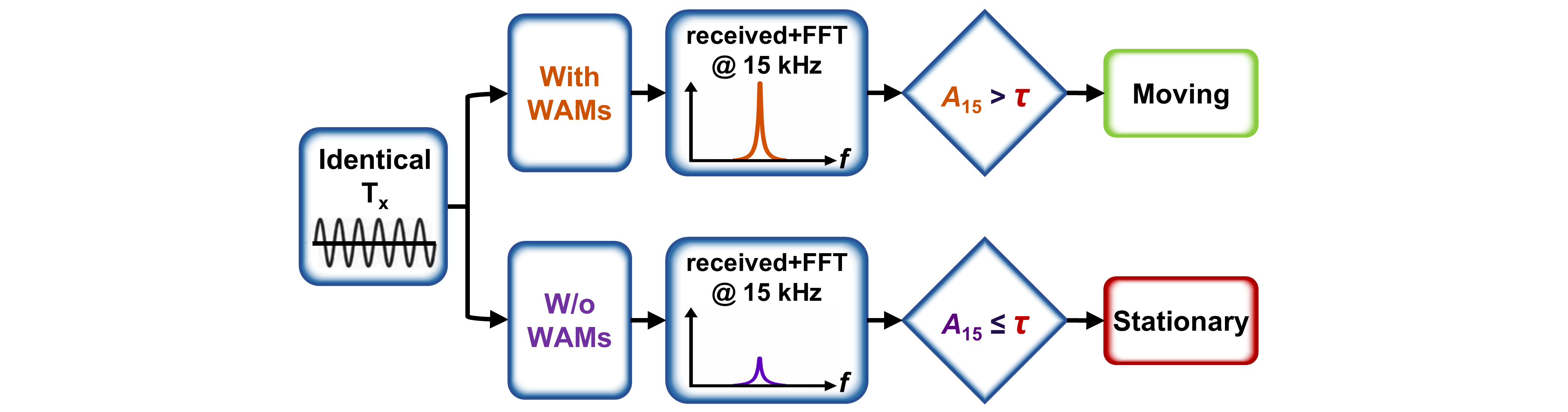}
\put(63.02,19.31){\color{white}\rule{1.24\unitlength}{1.50\unitlength}}
\put(63.64,20.06){\makebox(0,0){\color[rgb]{0.18,0.07,0.32}\fontsize{8.8}{9}\selectfont$\boldsymbol{\geq}$}}
\put(63.02,4.78){\color{white}\rule{1.24\unitlength}{1.67\unitlength}}
\put(63.64,5.61){\makebox(0,0){\color[rgb]{0.18,0.07,0.32}\fontsize{8.8}{9}\selectfont$\boldsymbol{<}$}}
\end{overpic}
\end{adjustbox}
\caption{\textbf{Onboard detection for wireless acoustic control.}
The onboard processor extracts the peak spectral amplitude $A_{15}$ near $15\,\mathrm{kHz}$ and compares it with the fixed threshold $\tau$.
Under identical source excitation, the signal in the shaped link exceeds the threshold and triggers motion, whereas the signal in the reference link remains below it.
Threshold crossing while the vehicle is stationary initiates forward motion for $5\,\mathrm{s}$.}
\label{fig:s13}
\end{figure}

Figure~\ref{fig:s13} summarizes the tone-detection and vehicle-control sequence.
The shaped and reference links were tested with the same carrier frequency, source excitation, initial vehicle position and onboard detection settings.
The shaped link exceeded the detection threshold and triggered motion; the reference link remained below the threshold, leaving the vehicle stationary (Fig.~4A, B).
Movies~S1 and~S2 show the corresponding vehicle responses under this fixed decision rule.

\clearpage
\pdfbookmark[1]{Note S6. 4K video transmission and robustness under bubble perturbations}{bookmark:note:s6}
\section*{Supplementary Note 6. 4K video transmission and robustness under bubble perturbations}
\phantomsection
\label{note:s6}

\subsection*{Encoding, transmission and offline recovery}

The video experiments in Fig.~4 transmitted nine frames from a 4K source video as separate files for offline recovery (Fig.~\ref{fig:s14}A).
The payload comprised nine RGB888 frames of $3840\times2160$ pixels, selected at source indices 1, 17, 33, 49, 65, 80, 96, 112 and 128.
MATLAB \texttt{VideoWriter} encoded each frame using the \texttt{Motion JPEG AVI} profile with quality set to 20.
The AVI metadata specified a playback rate of 1.6875 frames per second.
Together, the nine files contained 33,587,760 payload bits.

Four-level ASK mapped $00$, $01$, $10$ and $11$ to carrier amplitudes of 0.0, 0.4, 0.7 and 1.0, respectively, normalized to the maximum carrier amplitude.
Each $2\,\mathrm{ms}$ symbol carried two bits on a $15\,\mathrm{kHz}$ carrier, giving an uncoded acoustic bit rate of $1\,\mathrm{kbit\,s^{-1}}$ without forward error correction.
The shaped and reference links used the same $5\,\mathrm{m}$ UAC, source excitation and receiver processing.
For each symbol, the receiver calculated the RMS amplitude over its latter half and assigned the result to the nearest level centre estimated from the known preamble.
Timing was initialized from the preamble and refined offline against the known transmitted symbols.
The same timing and decision procedures were applied to both links.
The detected bits were regrouped into bytes to compare transmitted and received files and reconstruct the images.

\subsection*{File recovery and image quality}

BER was evaluated over the payload, excluding synchronization and framing bits.
Byte-for-byte agreement between the transmitted and received files defined exact file recovery.
For a record of $N$ bits with zero observed errors, the one-sided 95\% binomial upper limit satisfies $(1-p_{95})^N=0.05$.
The corresponding BER bound is $p_{95}=1-0.05^{1/N}\simeq3/N$.
Bounds were evaluated for each file and for the combined payload.

For the reference link, Windows WPF \texttt{MediaPlayer} exported images from the reconstructed AVI files using the installed media software for decoding and error recovery.
PSNR and SSIM were evaluated against the original RGB888 frames at their original dimensions using 8-bit channel values.
PSNR was calculated from the mean squared error across all pixels and channels.
SSIM \cite{Wang2004StructuralSimilarity} used an $11\times11$ uniform window, reflected boundaries and local population moments.
The stabilizing constants were $C_1=(0.01\times255)^2$ and $C_2=(0.03\times255)^2$.
SSIM was averaged over pixels and channels, and both metrics were then averaged over the nine frames.

\begin{figure}[!htbp]
\centering
\begin{adjustbox}{max width=\linewidth,max height=.72\textheight}
\begin{overpic}[width=\linewidth]{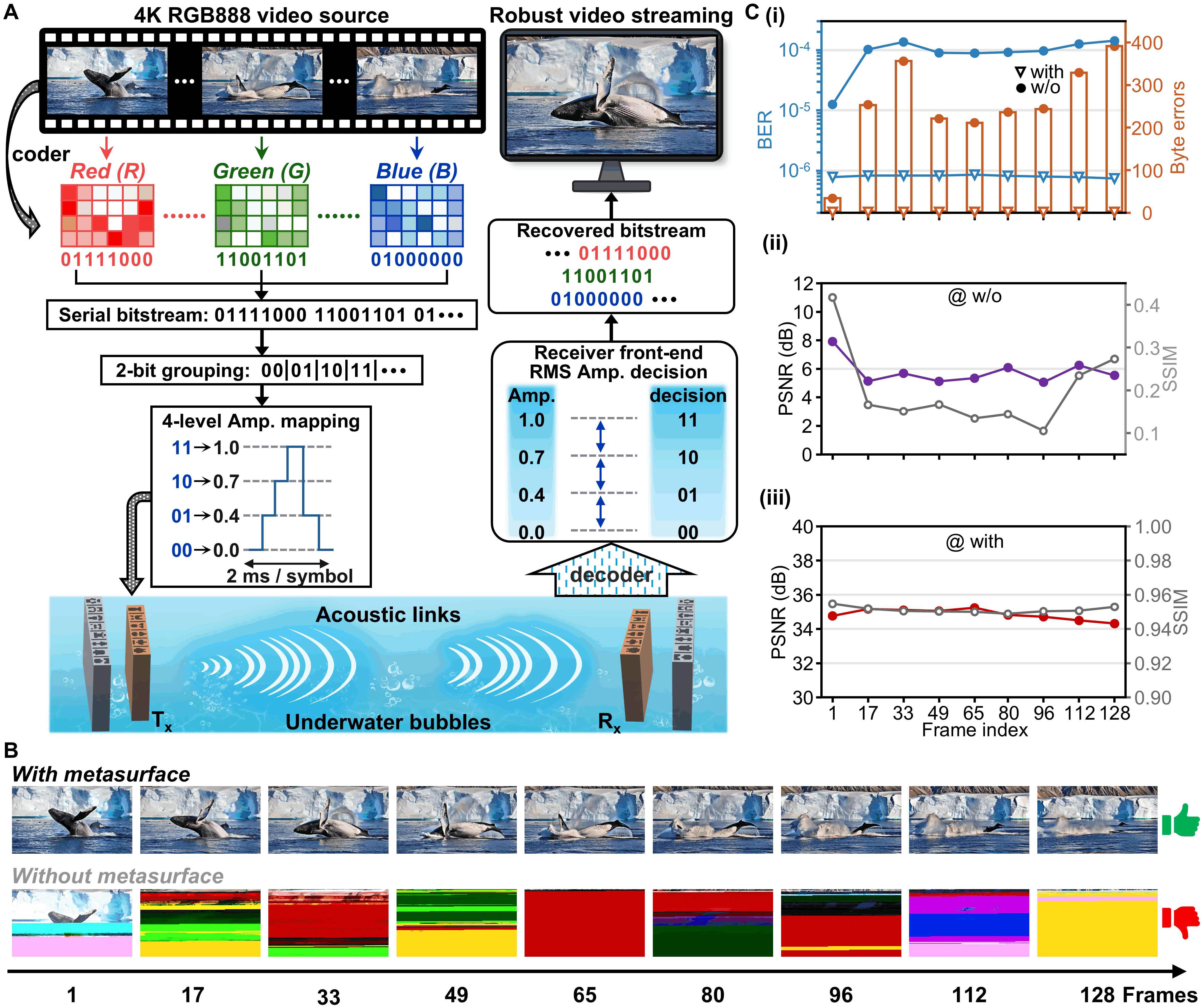}
\put(40.00,81.15){\color{white}\rule{21.25\unitlength}{2.42\unitlength}}
\put(50.95,82.32){\makebox(0,0){\fontsize{9}{10}\selectfont\bfseries Video-frame recovery}}
\end{overpic}
\end{adjustbox}
\caption{\textbf{4K video transmission and recovery through the reciprocal focusing link.}
\textbf{(A)} Frame encoding, four-level ASK modulation, RMS amplitude detection and offline AVI file reconstruction.
The four amplitude levels are normalized to the maximum carrier amplitude.
\textbf{(B)} Images recovered from source frames 1, 17, 33, 49, 65, 80, 96, 112 and 128.
The upper and lower rows show results from the shaped and reference links, respectively.
\textbf{(C)} BER and erroneous-byte counts for each file (i), and PSNR and SSIM for the reference (ii) and shaped (iii) links.
Downward triangles denote one-sided 95\% BER upper bounds for records with zero observed errors.
PSNR and SSIM use the original RGB888 frames as references and include Motion-JPEG compression loss.
These tests used no bubble injection.
The source video for the whale frames was acquired free of charge from Pixabay.}
\label{fig:s14}
\end{figure}

Figure~\ref{fig:s14}B, C compares the reconstructed images and communication metrics for the two links without bubble injection.
The shaped link recovered all nine AVI files byte for byte, with no observed bit or byte errors.
The combined payload gives a one-sided 95\% BER upper bound of approximately $8.93\times10^{-8}$.
The reference link produced 3,307 bit errors across 2,274 erroneous bytes, corresponding to a BER of $9.846\times10^{-5}$.
Errors affected all nine files.
The mean PSNR and SSIM were $34.85\,\mathrm{dB}$ and 0.951 for the shaped link, compared with $5.80\,\mathrm{dB}$ and 0.199 for the reference link.
The finite PSNR for the shaped link reflects Motion-JPEG compression before transmission.
Movie~S3 compares the recovered frame sequences.

\clearpage

\clearpage
\subsection*{Image recovery under bubble perturbations}

\begin{figure}[!htbp]
\centering
\begin{adjustbox}{max width=\linewidth,max height=.74\textheight}
\includegraphics[trim=114bp 0bp 112bp 3bp,clip,height=.60\textheight,keepaspectratio]{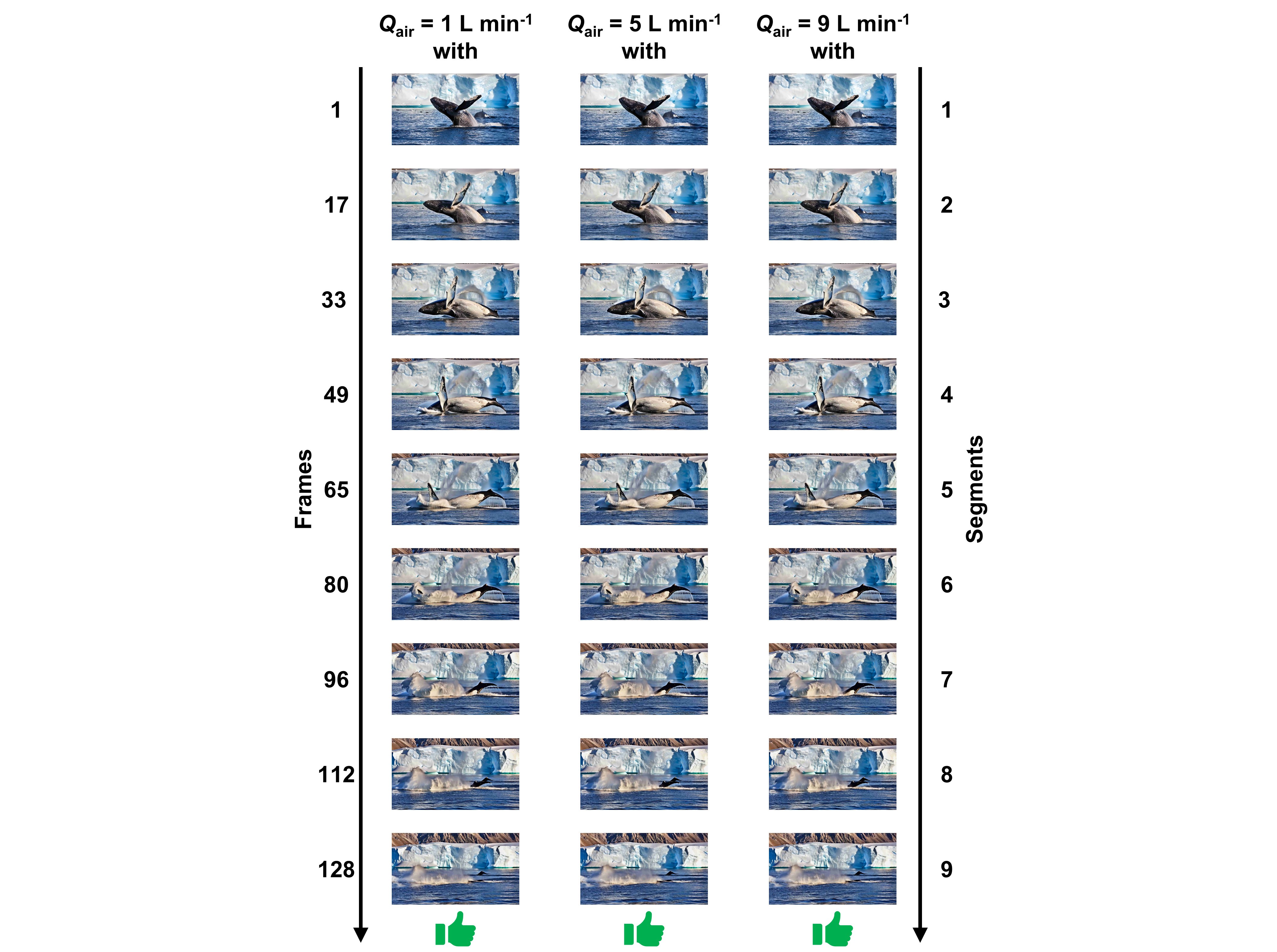}
\end{adjustbox}
\caption{\textbf{4K image recovery under controlled bubble perturbations.}
The three columns show all nine frames reconstructed through the reciprocal focusing link at airflow rates of approximately $1$, $5$ and $9\,\mathrm{L\,min^{-1}}$, from left to right.
Source excitation and communication settings were identical across the three conditions.
Labels on the left identify the source frame indices; labels on the right give the order of the nine transmitted files.
Green symbols indicate successful image reconstruction.
The first and fifth transmitted frames are also shown in Fig.~4E.}
\label{fig:s15}
\end{figure}

The bubble experiments evaluated image recovery under controlled disturbances within the UAC (Fig.~4C-E).
Air was injected midway between the twin \WAMone{} modules at airflow rates of approximately $1$, $5$ and $9\,\mathrm{L\,min^{-1}}$.
All nine files were transmitted at each airflow rate with the same encoding, source excitation and recovery procedures.
Performance was assessed by successful image reconstruction.
The reference link used no WAMs or bubble injection.
All nine frames were reconstructed at each airflow rate (Fig.~\ref{fig:s15}).
These complete sequences extend the representative frames in Fig.~4E and demonstrate image recovery under the tested bubble perturbations.

\clearpage
\pdfbookmark[1]{Note S7. Directional routing for point-to-point image transmission}{bookmark:note:s7}
\section*{Supplementary Note 7. Directional routing for point-to-point image transmission}
\phantomsection
\label{note:s7}

\subsection*{Experimental arrangement and field measurements}

\begin{figure}[!htbp]
\centering
\begin{adjustbox}{max width=\linewidth,max height=.60\textheight}
\includegraphics{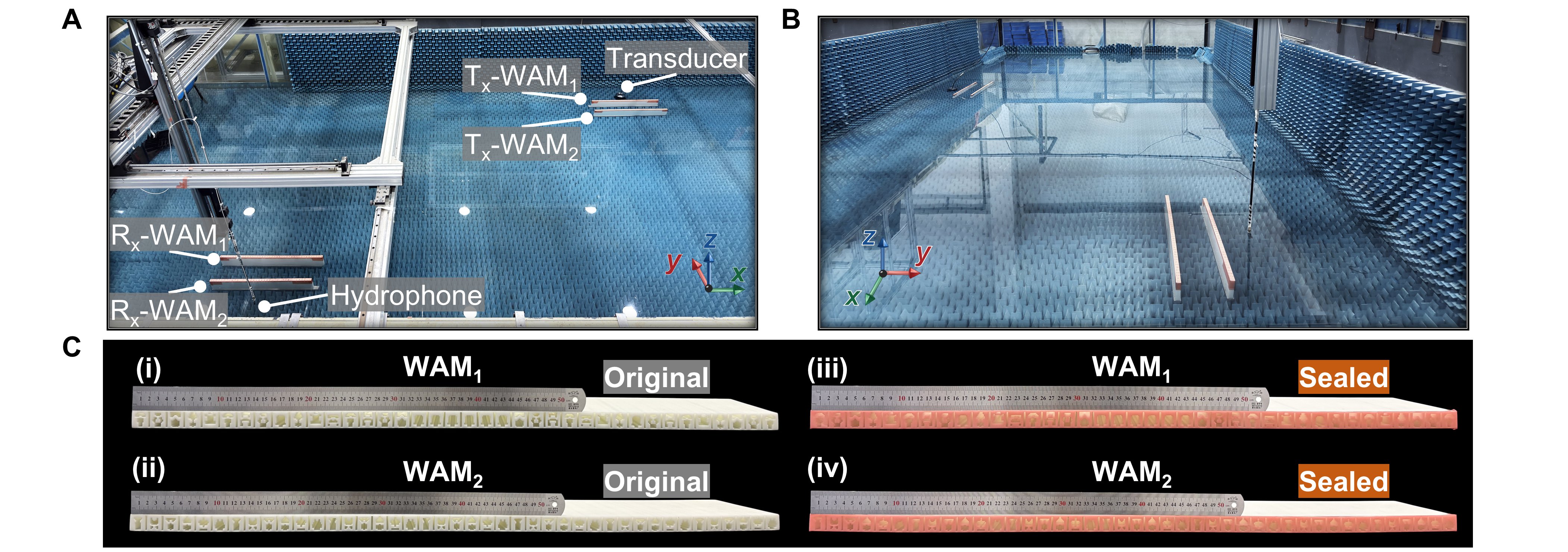}
\end{adjustbox}
\caption{\textbf{Experimental arrangement and WAMs for directional point-to-point communication.}
\textbf{(A and B)} Two views of the four-module arrangement in the shallow-water waveguide, with \WAMone{} and \WAMtwo{} at each end of the oblique path.
\textbf{(C)} Fabricated \WAMone{} (i) and \WAMtwo{} (ii), and their sealed counterparts (iii,iv).
Rulers provide a physical scale.
The corresponding field measurements and image transmission results are presented in Fig.~5C-H.}
\label{fig:s16}
\end{figure}

Figure~\ref{fig:s16}A, B shows the four-module arrangement used for directional point-to-point communication in Fig.~5.
Two sets of twin WAMs place cascaded \WAMone{} and \WAMtwo{} modules at the transmitting and receiving ends of the oblique path.
The transmitting assembly collimates and redirects the source field; the receiving assembly redirects the arriving field and focuses it near the hydrophone.
Figure~\ref{fig:s16}C shows the fabricated structures before and after sealing with the PET tape specified in Methods.

The receiving field at $15\,\mathrm{kHz}$ was scanned over a $30\,\mathrm{cm}\times30\,\mathrm{cm}$ region on a $31\times31$ grid with $1\,\mathrm{cm}$ spacing.
Figure~5C, D compares the measured sound intensity maps for the shaped and reference links, both normalized to the peak value of the shaped link.
The shaped link concentrates the field near the designed receiving position, whereas the reference field is broadly distributed.
At the designed receiving position, the pressure amplitude was 2.73 times the reference value, corresponding to a pressure-level gain of $8.73\,\mathrm{dB}$.
The focal fraction was calculated as the summed squared pressure within the fixed 25-point window divided by the sum over all 961 scan points.
It increased from $3.18\%$ without WAMs to $8.64\%$ with WAMs.
The measured maximum was slightly displaced from the designed receiving position.
The transverse profile in Fig.~5E shows a localized pressure peak, while the orthogonal profile in panel F shows enhanced reception over the surrounding region.

\subsection*{Image encoding and recovery}

The communication test transmitted two $300\times300$ binary logo images, each containing 90,000 payload bits (Fig.~5G).
Pixels were serialized from top to bottom within each column and from left to right across columns, then restored in the same order after decoding.
Both links used a signal-generator setting of $0.4\,\mathrm{V}_{\rm Peak}$.
On-off keying (OOK) represented bit 1 by a $0.8\,\mathrm{ms}$ sinusoidal burst at $15\,\mathrm{kHz}$ and bit 0 by silence within a $4\,\mathrm{ms}$ bit interval.
BER was calculated over the payload, excluding framing and synchronization bits.

Received signals were sampled at $48\,\mathrm{kHz}$ and decoded offline using the same procedure for both links.
Correlation with the known transmitted frame provided coarse alignment, after which the preamble and synchronization symbols within each block refined the timing.
The decision statistic was the magnitude of the complex amplitude at $15\,\mathrm{kHz}$ evaluated over a 38-sample window within each burst.
For each block, the threshold was set midway between the median amplitudes of the known 0 and 1 synchronization symbols.
Interpolation between block thresholds provided local decision thresholds across the payload.

Figure~5G compares the target and recovered logos for the two links.
The shaped link recovered each 90,000-bit image with zero observed errors, corresponding to a one-sided $95\%$ binomial BER upper bound of $3.33\times10^{-5}$ per image.
The reference link produced 9,168 errors for TJU and 5,988 for UNIME, corresponding to BERs of $10.19\%$ and $6.65\%$, respectively.
These BERs refer to each complete image.

Figure~5H compares the central row (row 150) of the target and recovered images.
The displayed pixel values are 1 for blue and 0 for white.
This display convention differs from the raw OOK polarity; the same conversion is applied to the target and decoded images, preserving error locations and counts.
Mismatches are identified by comparing the target and recovered pixels at each column.
Both images recovered through the shaped link match all 300 target pixels in this row.
The reference link contains 28 mismatched pixels for TJU and 14 for UNIME, marked by red ticks.
These row profiles locate the decoding errors that contribute to the image corruption in Fig.~5G.

\subsection*{Decoding thresholds}

\begin{figure}[!htbp]
\centering
\begin{adjustbox}{max width=\linewidth,max height=.70\textheight}
\includegraphics{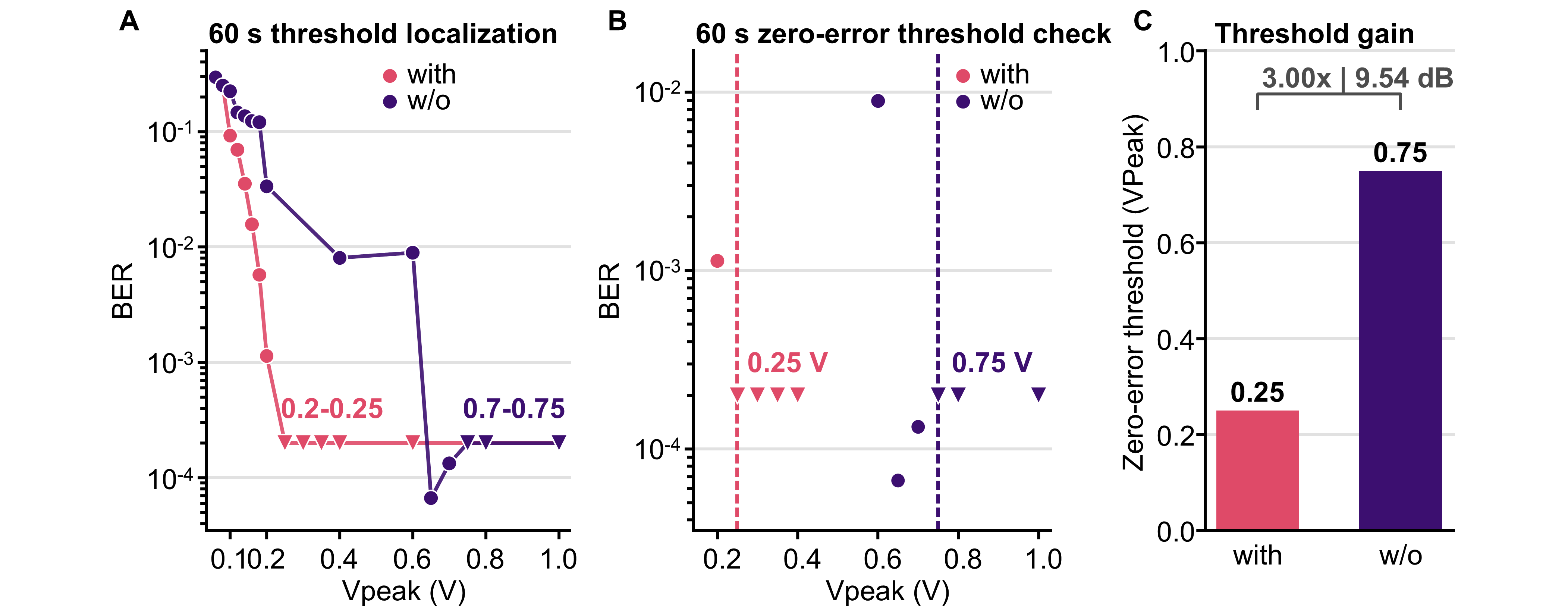}
\end{adjustbox}
\caption{\textbf{Decoding thresholds of the routed link.}
\textbf{(A)} BER as a function of the peak drive voltage at the signal-generator output, measured with $60\,\mathrm{s}$ records containing 15,000 PRBS payload bits.
\textbf{(B)} Measurements near the transition to zero observed errors.
\textbf{(C)} Lowest tested settings with zero observed errors: $0.25\,\mathrm{V}$ with WAMs and $0.75\,\mathrm{V}$ without WAMs.
The threefold voltage ratio gives a drive voltage margin of $9.54\,\mathrm{dB}$.
Each point represents one record.
Downward triangles denote zero observed errors at the approximate one-sided $95\%$ BER upper bound of $3/N=2.00\times10^{-4}$ for $N=15{,}000$ payload bits.}
\label{fig:s17}
\end{figure}

A separate drive sweep measured the decoding threshold using a 15,000-bit pseudorandom binary sequence (PRBS) with the same OOK format and decoding procedure.
Each drive setting was tested with one $60\,\mathrm{s}$ payload record.
Figure~\ref{fig:s17}A, B plots BER against peak generator voltage from $0.06$ to $1.00\,\mathrm{V}$, with finer steps near the transition to zero observed errors.
The lowest tested settings with zero observed errors were $0.25\,\mathrm{V}_{\rm Peak}$ for the shaped link and $0.75\,\mathrm{V}_{\rm Peak}$ for the reference link.
Their threefold ratio gives a drive voltage margin of $9.54\,\mathrm{dB}$ (Fig.~\ref{fig:s17}C).
Records with zero observed errors are plotted at the approximate one-sided $95\%$ BER upper bound of $2.00\times10^{-4}$ for 15,000 bits.
Directional routing therefore supported image recovery at a lower tested source drive.

\clearpage
\pdfbookmark[1]{Note S8. Extension of channel shaping to split reception}{bookmark:note:s8}
\section*{Supplementary Note 8. Extension of channel shaping to split reception}
\phantomsection
\label{note:s8}

\begin{figure}[!htbp]
\centering
\begin{adjustbox}{max width=\linewidth,max height=.69\textheight}
\includegraphics{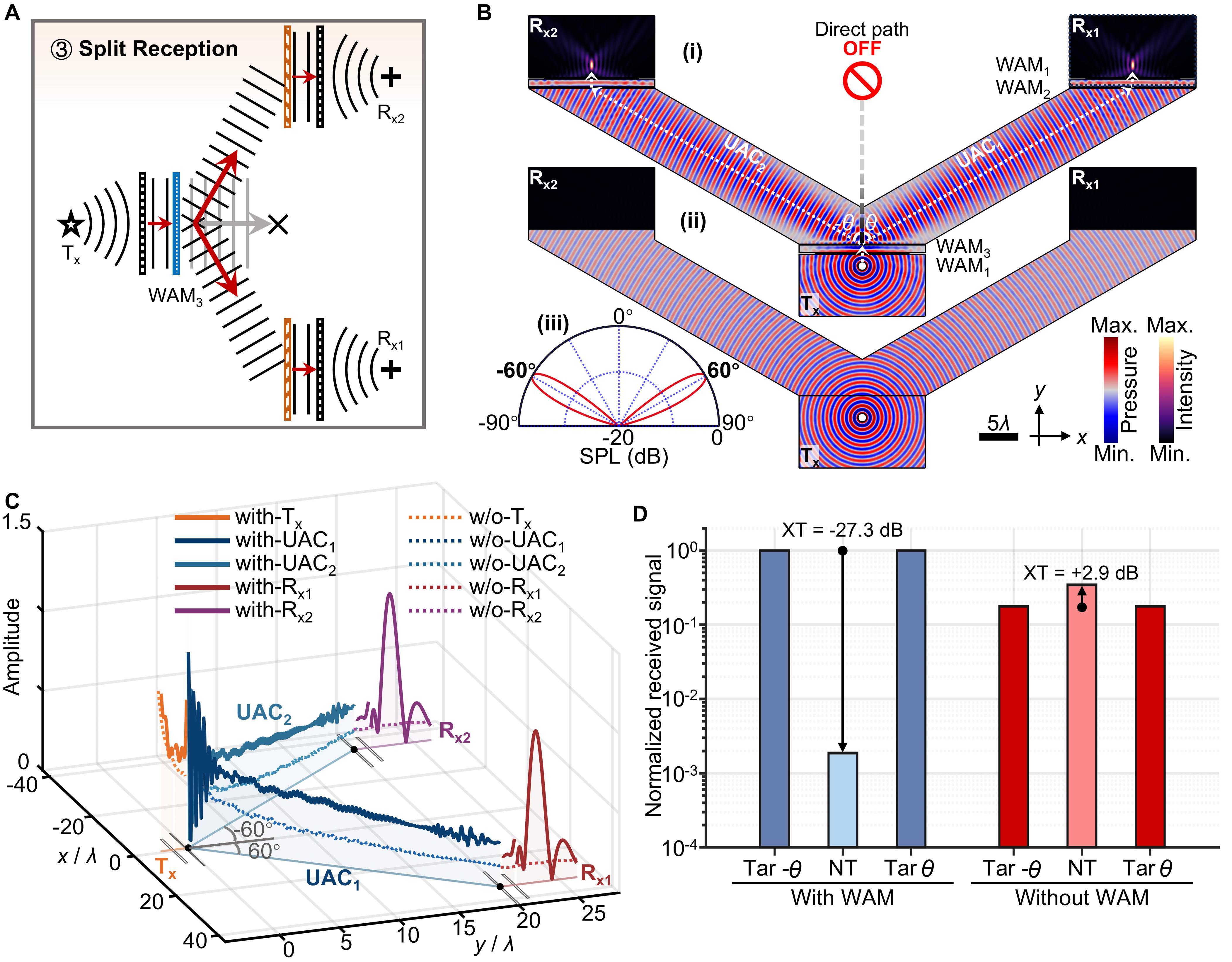}
\end{adjustbox}
\caption{\textbf{End-to-end channel shaping for split reception.}
\textbf{(A)} Configuration combining source collimation, two outgoing branches and focusing at two receivers.
\textbf{(B)} Simulated fields of the ideal membrane model for the shaped link (i) and reference link (ii), and angular SPL of the split field (iii).
Pressure is shown in the source and UAC regions; sound intensity in the receiving regions is represented by normalized squared pressure.
The target angles are $\pm60^\circ$.
\textbf{(C)} Pressure amplitude profiles in the source region, propagation branches and receiving regions.
\textbf{(D)} Mean squared pressure at the two target apertures and the central non-target aperture.
The responses use the mean target response with WAMs as a common normalization reference.
Crosstalk is calculated relative to the mean target response within each link condition.}
\label{fig:s18}
\end{figure}

The twin-WAM architecture extends directional routing from the point-to-point link in Fig.~5 to simultaneous reception at two spatially separated receivers.
In the configuration shown in Fig.~\ref{fig:s18}A, \WAMone{} collimates the source field and \WAMthree{} divides it into branches at $-60^\circ$ and $+60^\circ$.
At each receiving end, \WAMtwo{} redirects the branch and \WAMone{} focuses it onto the corresponding receiver.
The ideal membrane model produces two symmetric radiation lobes and localized reception at both targets (Fig.~\ref{fig:s18}B, C).
The target responses are approximately equal, with a ratio of $1{:}1$.

For two targets, the crosstalk definition in Supplementary Note~3 uses the mean target response, $\overline{M}_{\mathrm{Tar}}=(M_{\mathrm{Tar},1}+M_{\mathrm{Tar},2})/2$, as its denominator.
The non-target response is $1.88\times10^{-3}$ of this mean, yielding $\mathrm{XT}=-27.3\,\mathrm{dB}$, compared with $+2.9\,\mathrm{dB}$ for the reference link (Fig.~\ref{fig:s18}D).
Thus, prescribed splitting of the transmitted field allows the collimation and focusing modules to serve two receivers.

\subsection*{Interface impedance for symmetric splitting}
\label{sec:methods_symmetric_split}

Symmetric splitting divides a normally incident wave into two transmitted plane waves at $-\theta$ and $+\theta$ that interfere along the surface.
Conservation of total normal acoustic power determines their common pressure coefficient $b_{\mathrm{eq}}$:
\begin{equation}
2b_{\mathrm{eq}}^2\cos\theta=1.
\label{eq:methods_symmetric_power}
\end{equation}
The tangential wavenumber, auxiliary-field decay constant and impedance period are
\begin{equation}
k_{\parallel}=k\sin\theta,
\qquad
\alpha=k\sqrt{4\sin^2\theta-1},
\qquad
\Lambda=\frac{2\pi}{k_{\parallel}}=\frac{\lambda}{\sin\theta}.
\label{eq:methods_symmetric_wavenumbers}
\end{equation}
We define $c_m(x)=\cos(mk_{\parallel}x)$ for integer $m$.
An auxiliary field compensates for the local power variations produced by interference between the transmitted waves.
This field is evanescent for $\theta>30^\circ$.
Its pressure and normal particle velocity are denoted by $p_e$ and $v_{e,y}$.
Each auxiliary pressure component in region I is proportional to $e^{\pm2ik_{\parallel}x-\alpha y}$.
With the adopted harmonic convention and normal velocity defined as positive into the WAM,
\begin{equation}
q_e=-v_{e,y}=+i\frac{\alpha}{kZ_0}p_e
\qquad (y=0).
\label{eq:methods_evanescent_velocity}
\end{equation}
The auxiliary velocity $q_e$ therefore contributes a positive imaginary term to the incident-side boundary velocity.
The relative phase between the transmitted and incident propagating fields is $\pi/2$.
The auxiliary amplitude coefficient is $\gamma=b_{\mathrm{eq}}^2\cos\theta=1/2$.
The resulting boundary fields satisfy local power balance:
\begin{subequations}
\label{eq:methods_symmetric_traces}
\begin{align}
\frac{p_1}{P_0}
&=1+2\gamma c_2(x)
=1+c_2(x),
\label{eq:methods_symmetric_p1}\\
\frac{q_1}{P_0/Z_0}
&=1+i\frac{2\alpha\gamma}{k}c_2(x)
=1+i\frac{\alpha}{k}c_2(x),
\label{eq:methods_symmetric_q1}\\
\frac{p_2}{iP_0}
&=b_{\mathrm{eq}}e^{+ik_{\parallel}x}
+b_{\mathrm{eq}}e^{-ik_{\parallel}x}
=2b_{\mathrm{eq}}c_1(x),
\label{eq:methods_symmetric_p2}\\
q_2
&=-i\frac{2P_0b_{\mathrm{eq}}\cos\theta}{Z_0}
c_1(x).
\label{eq:methods_symmetric_q2}
\end{align}
\end{subequations}
The two auxiliary components redistribute power along the boundary and decay away from the surface.
Substitution into Eq.~\eqref{eq:methods_general_X} yields the symmetric-splitting impedances
\begin{subequations}
\label{eq:methods_symmetric_X}
\begin{align}
X_{11}^{(\mathrm{ss})}(x)&=0,
\label{eq:methods_symmetric_X11}\\
X_{12}^{(\mathrm{ss})}(x)=X_{21}^{(\mathrm{ss})}(x)
&=2b_{\mathrm{eq}}Z_0c_1(x),
\label{eq:methods_symmetric_X12}\\
X_{22}^{(\mathrm{ss})}(x)
&=\frac{\alpha Z_0}{k\cos\theta}c_2(x).
\label{eq:methods_symmetric_X22}
\end{align}
\end{subequations}
The superscript $\mathrm{ss}$ denotes symmetric splitting.
The design angle $\theta=60^\circ$ gives $b_{\mathrm{eq}}=1$ and $\alpha/k=\sqrt{2}$.
The normalized entries are $X_{11}/Z_0=0$, $X_{12}/Z_0=2c_1(x)$, and $X_{22}/Z_0=2\sqrt{2}c_2(x)$.

\begin{figure}[!htbp]
\centering
\begin{adjustbox}{max width=\linewidth,max height=.70\textheight}
\includegraphics{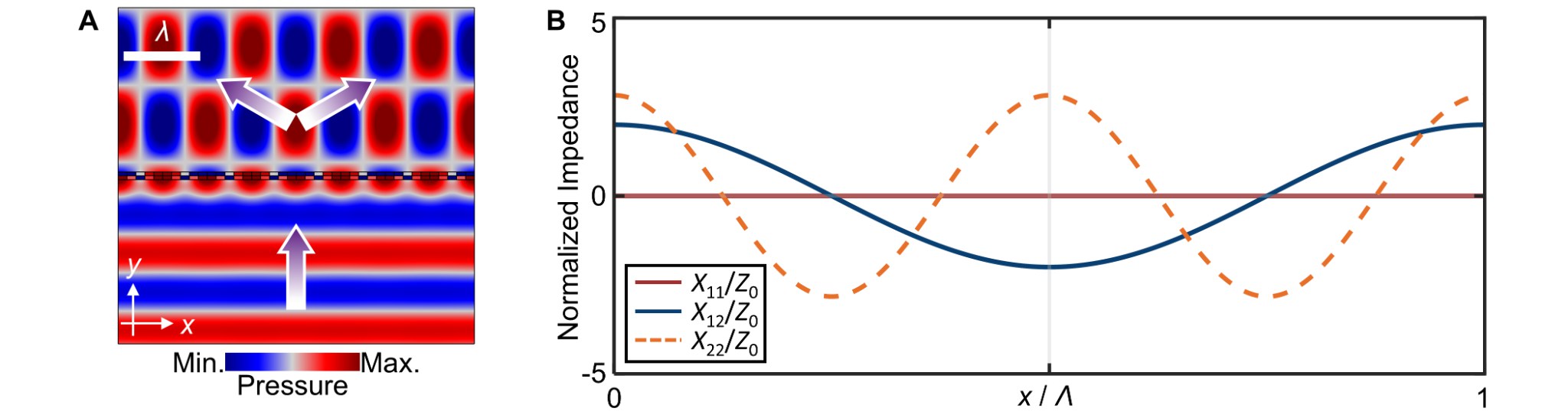}
\end{adjustbox}
\caption{\textbf{Symmetric splitting and interface impedances.}
\textbf{(A)} Pressure field under normal incidence.
\textbf{(B)} Normalized interface impedances over one period.
The two transmitted propagating orders have equal prescribed normal power.}
\label{fig:s19}
\end{figure}

Figure~\ref{fig:s19} shows the pressure field and impedance profiles for symmetric splitting.
The two transmitted beams are symmetric about the surface normal and carry equal prescribed normal power.

The membrane model represented the splitting aperture by 14 periods of 10 UCs each, with a membrane spacing of $0.005\,\mathrm m$.
Equation~\eqref{eq:methods_membrane_X} gives the corresponding three-membrane representation.
At $X_{12}=0$, the equivalent surface matrix remains finite but the middle membrane impedance diverges.
The third and eighth evaluation positions in each period were therefore shifted from $\Lambda/4$ and $3\Lambda/4$ by $-0.02d_c$ and $+0.02d_c$, respectively.
The UCs retained a uniform geometric spacing and width $d_c=\Lambda/10$.
Within each period, the sampled surface impedances and membrane loads were averaged with their mirror-reversed counterparts; the resulting period was then repeated across the aperture.
All resulting membrane impedances were finite and were used without clipping.

\subsection*{Optimization of symmetric and asymmetric splitting supercells}

Symmetric and asymmetric splitting structures were designed using the binary topology optimization, material properties and genetic algorithm settings specified for the reciprocal focusing and routing WAMs in Supplementary Note~2.
The symmetric supercell followed an ABAB arrangement over $D_2=2\Lambda$, with A and B varied independently.
The asymmetric supercell contained six independently encoded UCs over $D_3=\Lambda$.
Both structures had a thickness of $20\,\mathrm{mm}$ along the propagation direction.
Their transverse UC widths were $\Lambda/2=57.74\,\mathrm{mm}$ for symmetric splitting and $\Lambda/6=19.25\,\mathrm{mm}$ for asymmetric splitting.
The supercell models used lateral periodic boundaries and water regions extending $3\lambda$ from each face, terminated by PMLs of thickness $\lambda$.
Transmitted power fractions were evaluated using Eq.~\eqref{eq:diffraction_power}.

For symmetric splitting, the target diffraction orders are $q=\pm2$ over $D_2=2\Lambda$, giving the objective
\begin{equation}
 \begin{aligned}
 \mathcal O_{\mathrm s}={}&100|\tfrac12-\eta_{-2}|+100|\tfrac12-\eta_{+2}|\\
 &+50|\eta_{-2}-\eta_{+2}|+50\sum_{q\in\mathcal P_{D_2}\setminus\{-2,+2\}}\eta_q.
 \end{aligned}
 \label{eq:splitting_objective}
\end{equation}
The first two terms target half of the incident power in each beam.
The remaining terms penalize unequal beam powers and leakage into other propagating orders.
For this doubled supercell period, the leakage sum includes $q=0,\pm1$.

\begin{figure}[!htbp]
\centering
\begin{adjustbox}{max width=\linewidth}
\includegraphics{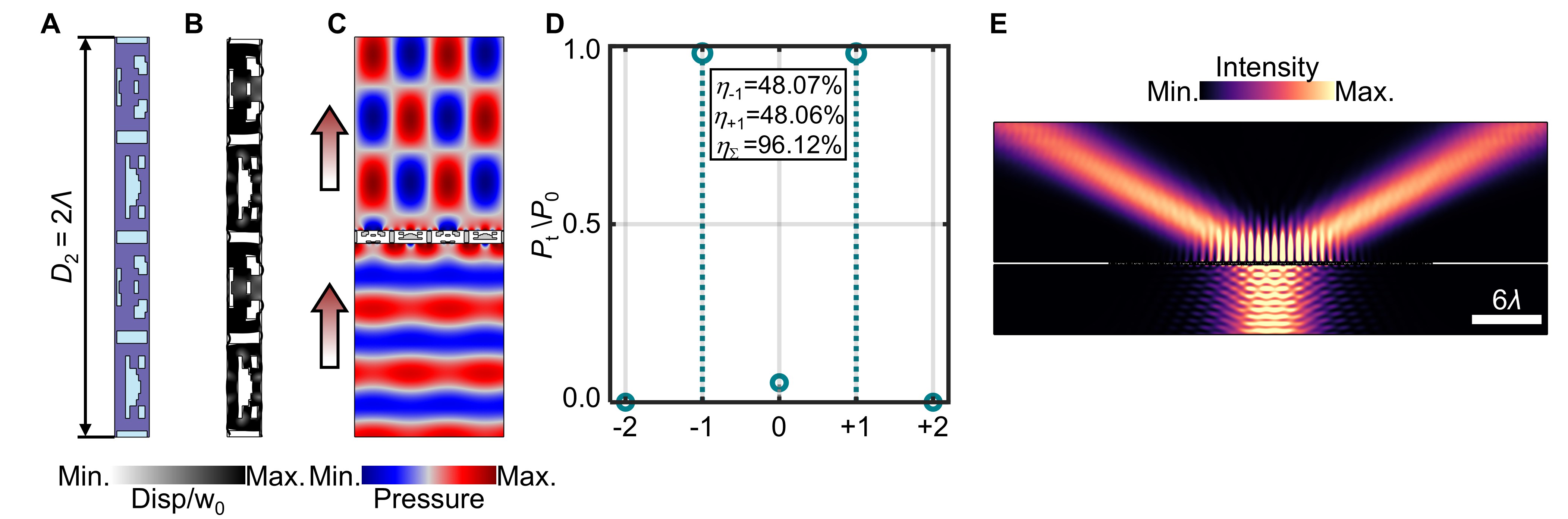}
\end{adjustbox}
\caption{\textbf{Optimized structure for symmetric splitting.}
\textbf{(A)} ABAB material layout over $D_2=2\Lambda$.
\textbf{(B)} Normalized displacement field.
\textbf{(C)} Pressure field under normal incidence.
\textbf{(D)} Transmitted pressure amplitude spectrum.
The beams at $\xi=\pm1$ correspond to orders $q=\pm2$ of the doubled supercell period.
Their efficiencies are $48.07\%$ and $48.06\%$, respectively.
The total efficiency of $96.12\%$ is calculated before rounding.
\textbf{(E)} Sound intensity of the assembled WAM, represented by normalized squared pressure.}
\label{fig:s20}
\end{figure}

Figure~\ref{fig:s20}A-C shows the optimized symmetric supercell and its displacement and pressure fields.
The transmitted spectrum in Fig.~\ref{fig:s20}D uses $\xi=k_x/(k\sin60^\circ)=q/2$, so the target orders $q=\pm2$ appear at $\xi=\pm1$.
The vertical axis reports the pressure amplitude ratio $|P_q|/|P_0|$, with an ideal value of 1.00 for each beam.
The two target efficiencies are $48.07\%$ and $48.06\%$, giving a total of $96.12\%$ before rounding.
The finite WAM assembled from this supercell retains symmetric splitting (Fig.~\ref{fig:s20}E).

\begin{figure}[!htbp]
\centering
\begin{adjustbox}{max width=\linewidth}
\includegraphics{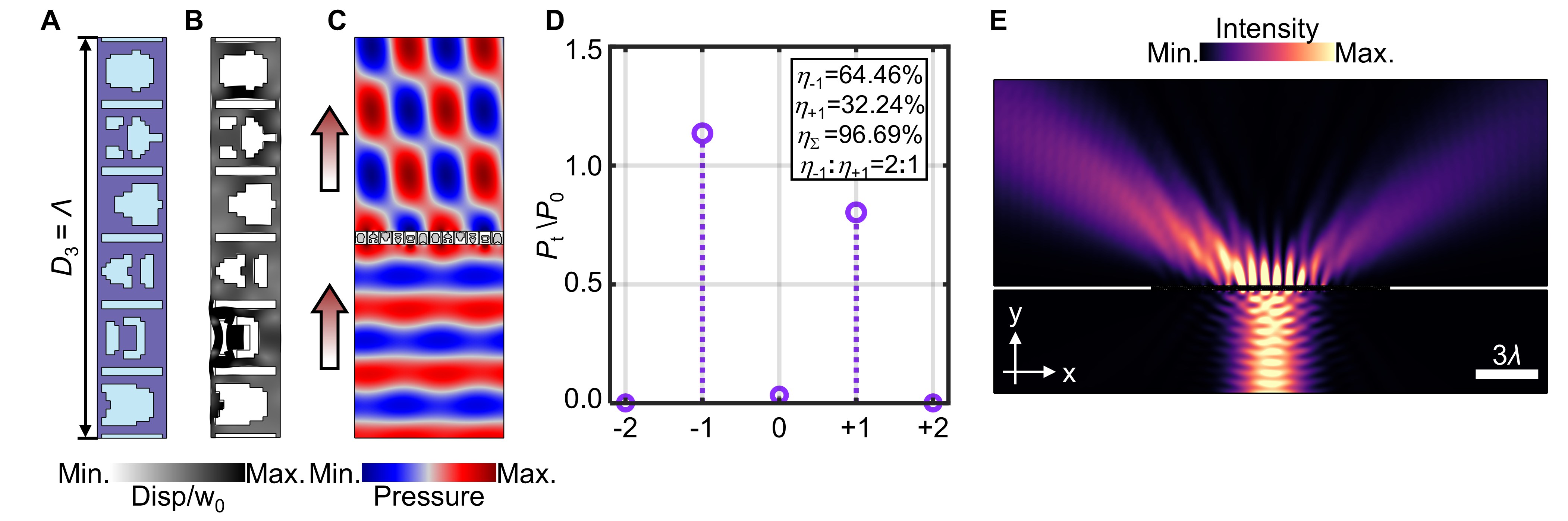}
\end{adjustbox}
\caption{\textbf{Optimized structure for asymmetric splitting.}
\textbf{(A)} Material layout over $D_3=\Lambda$.
\textbf{(B)} Normalized displacement field.
\textbf{(C)} Pressure field under normal incidence.
\textbf{(D)} Transmitted pressure amplitude spectrum with $\xi=q$.
The target orders $q=-1$ and $q=+1$ have efficiencies of $64.46\%$ and $32.24\%$, respectively, giving an approximately $2:1$ power ratio.
The total efficiency of $96.69\%$ is calculated before rounding.
\textbf{(E)} Sound intensity of the assembled WAM, represented by normalized squared pressure.}
\label{fig:s21}
\end{figure}

\clearpage
For asymmetric splitting, the supercell of six UCs spans $D_3=\Lambda$, and the target beams correspond to $q=\xi=\pm1$.
The search started from six binary UC layouts and used the same genetic algorithm settings.
The total target efficiency is $\eta_\Sigma=\eta_{-1}+\eta_{+1}$.
The fractions $r_\pm=\eta_{\pm1}/\eta_\Sigma$ specify the division of this target power between the two beams.
\Needspace{5\baselineskip}
The objective for asymmetric splitting is
\begin{equation}
 \begin{aligned}
 \mathcal O_{\mathrm a}={}&100|r_- -\tfrac23|+100|r_+ -\tfrac13|+100|1-\eta_\Sigma|\\
 &+50\sum_{q\in\mathcal P_{D_3}\setminus\{-1,+1\}}\eta_q.
 \end{aligned}
 \label{eq:asymmetric_objective}
\end{equation}
The first two terms target a $2:1$ power ratio.
The remaining terms promote high combined efficiency and suppress the zeroth diffraction order.
When the total target power was zero, both fractions were assigned zero.
Figure~\ref{fig:s21}A-C shows the optimized structure and its displacement and pressure fields.
The spectrum in Fig.~\ref{fig:s21}D was extracted from the complex pressure along a line $2\lambda$ beyond the transmission face.
The ideal pressure coefficients of the beams at negative and positive angles are $\sqrt{4/3}$ and $\sqrt{2/3}$, respectively.
The optimized beams at negative and positive angles carry $64.46\%$ and $32.24\%$ of the incident power, respectively.
Their total efficiency is $96.69\%$ before rounding, with an approximately $2:1$ power ratio.
Because the two transmission angles have equal cosines, this power division gives a pressure amplitude ratio of approximately $\sqrt2:1$.
The assembled finite WAM produces two outgoing beams of different amplitudes, consistent with the prescribed unequal power division (Fig.~\ref{fig:s21}E).

\clearpage
\subsection*{Complete links with optimized splitting WAMs}

\begin{figure}[!htbp]
\centering
\begin{adjustbox}{max width=\linewidth,max height=.55\textheight}
\includegraphics{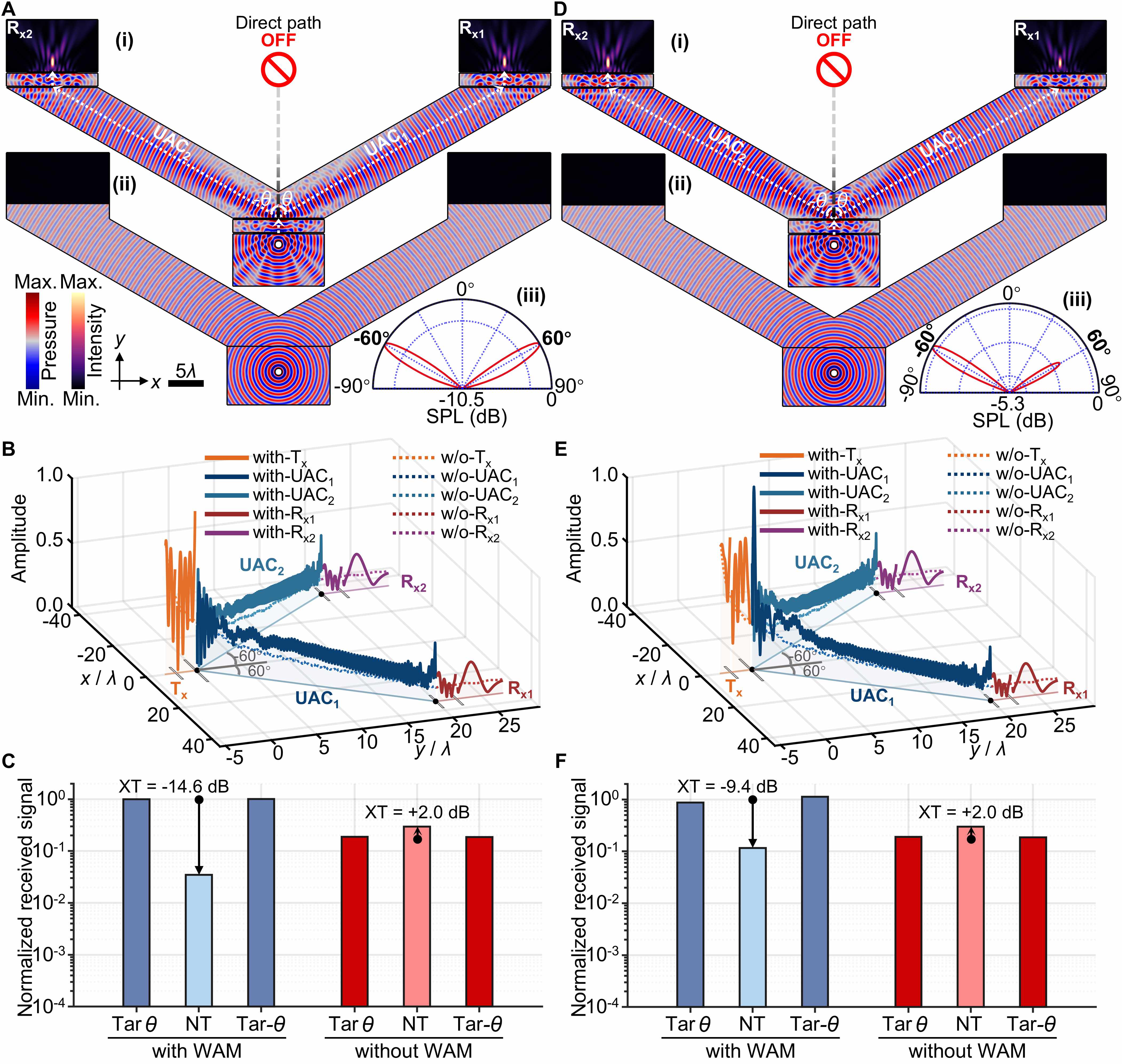}
\end{adjustbox}
\caption{\textbf{Split reception with the optimized symmetric and asymmetric WAMs.}
\textbf{(A to C)} Symmetric splitting.
\textbf{(D to F)} Asymmetric splitting.
\textbf{(A and D)} Simulated fields for the shaped links (i) and reference links (ii), and the corresponding angular SPL distributions (iii).
Pressure is shown in the source and UAC regions; sound intensity in the receiving regions is represented by normalized squared pressure.
\textbf{(B and E)} Pressure amplitude profiles with WAMs (solid) and without WAMs (dotted).
\textbf{(C and F)} Mean squared pressure along the observation lines at the two targets and the central non-target position, normalized to the mean target response with WAMs.
Crosstalk is referenced to the mean target response within each link condition.}
\label{fig:s22}
\end{figure}

Figure~\ref{fig:s22} compares complete links incorporating the optimized symmetric and asymmetric splitting WAMs.
In both configurations, the transmitted field follows two oblique paths and forms a localized focus at each receiver.
Each target observation line was centred laterally on its receiving WAM and positioned $\lambda/5$ from the receiving \WAMtwo{} on the channel side.
The central non-target line was aligned with the transmitting WAM centre at the same height as the target lines.
All observation lines had length $L=0.4\,\mathrm m$, equal to half the receiving \WAMtwo{} length.
The aperture responses $M_j$ were evaluated under identical excitation.
The crosstalk was $-14.6\,\mathrm{dB}$ for symmetric splitting and $-9.4\,\mathrm{dB}$ for asymmetric splitting, compared with $+2.0\,\mathrm{dB}$ for the reference link.
Both designs combine prescribed power division at the transmitter with focusing at two receivers while suppressing the response along the direct path.
The simulations therefore extend end-to-end channel shaping to two receivers with prescribed power division.

